\documentclass[aps,prl,reprint,amsmath,superscriptaddress,amssymb,nofootinbib,notitlepage]{revtex4-2}
\usepackage[T1]{fontenc}
\usepackage{graphicx,amsthm,mathtools,microtype}
\usepackage{xcolor,tikz}
\usetikzlibrary{arrows.meta,positioning,calc}
\definecolor{ink}{HTML}{193654}
\definecolor{teal}{HTML}{00756B}
\definecolor{rust}{HTML}{A24327}
\definecolor{violet}{HTML}{594581}
\definecolor{prlblue}{HTML}{2E3092}
\usepackage[colorlinks=true,allcolors=prlblue,hypertexnames=false]{hyperref}
\newcommand{\ket}[1]{\lvert #1\rangle}
\newcommand{\tr}{\operatorname{Tr}}
\newcommand{\prj}[1]{\lvert #1\rangle\!\langle #1\rvert}
\newcommand{\EE}{\mathbb E}
\newcommand{\op}{\operatorname}
\newcommand{\ER}{E_{\mathrm{R}}^{\infty}}
\newcommand{\SEP}{\mathrm{SEP}}
\newcommand{\GHZ}{\mathrm{GHZ}}
\newcommand{\topic}[1]{\par\smallskip\noindent\emph{#1.}---\ignorespaces}
\newtheoremstyle{letter}{5pt}{5pt}{\normalfont}{}{\bfseries}{.}{.4em}
  {\thmname{#1}\thmnumber{ #2}\thmnote{ (#3)}}
\theoremstyle{letter}
\newtheorem{boxtheorem}{Theorem}
\newtheorem{prop}{Proposition}
\allowdisplaybreaks[2]
\newcommand{\Rec}{\mathbf{A}}
\newcommand{\specP}{\mathsf{P}}
\newcommand{\specG}{\mathsf{G}}
\newcommand{\papertitle}{Relative Entropy of Entanglement as a Broadcast Cost}
\hypersetup{pdftitle={Relative Entropy of Entanglement as a Broadcast Cost},pdfauthor={Ziao Tang, Chengkai Zhu, Xin Wang}}
\begin{document}
\title{\papertitle}

\author{Ziao Tang}
\affiliation{Thrust of Artificial Intelligence, Information Hub,\\
The Hong Kong University of Science and Technology (Guangzhou), Guangzhou 511453, China}

\author{Chengkai Zhu}
\affiliation{QudeLeap Research, Guangzhou 510220, China}

\author{Xin Wang}
\email{felixxinwang@hkust-gz.edu.cn}
\affiliation{Thrust of Artificial Intelligence, Information Hub,\\
The Hong Kong University of Science and Technology (Guangzhou), Guangzhou 511453, China}

\begin{abstract}
Quantum networks can distribute entanglement before users choose a task. How many bits must a central station then send to prepare a requested joint state if receivers communicate freely? With a common Greenberger--Horne--Zeilinger (GHZ) source, we prove that one broadcast per block matches the optimal interactive rate. For any pure or mixed target, this rate equals the regularized relative entropy of entanglement of the receivers' marginal. With unrestricted GHZ supply, we determine the exact fidelity exponent and show that one broadcast attains at least $1-1/e$ of the optimal interactive squared fidelity at every block length and message budget. For independent GHZ sources and pure targets, the cost separates into total correlation between connected groups and entanglement within each group.
\end{abstract}
\maketitle

\topic{Introduction}
Quantum networks connect distant processors for tasks ranging from teleportation to distributed computation. A network can distribute entanglement in advance~\cite{network}, while its quantum links are available. If users choose a task after the links close, they must convert stored entanglement into the required state by local operations and classical communication (LOCC)~\cite{locc}.

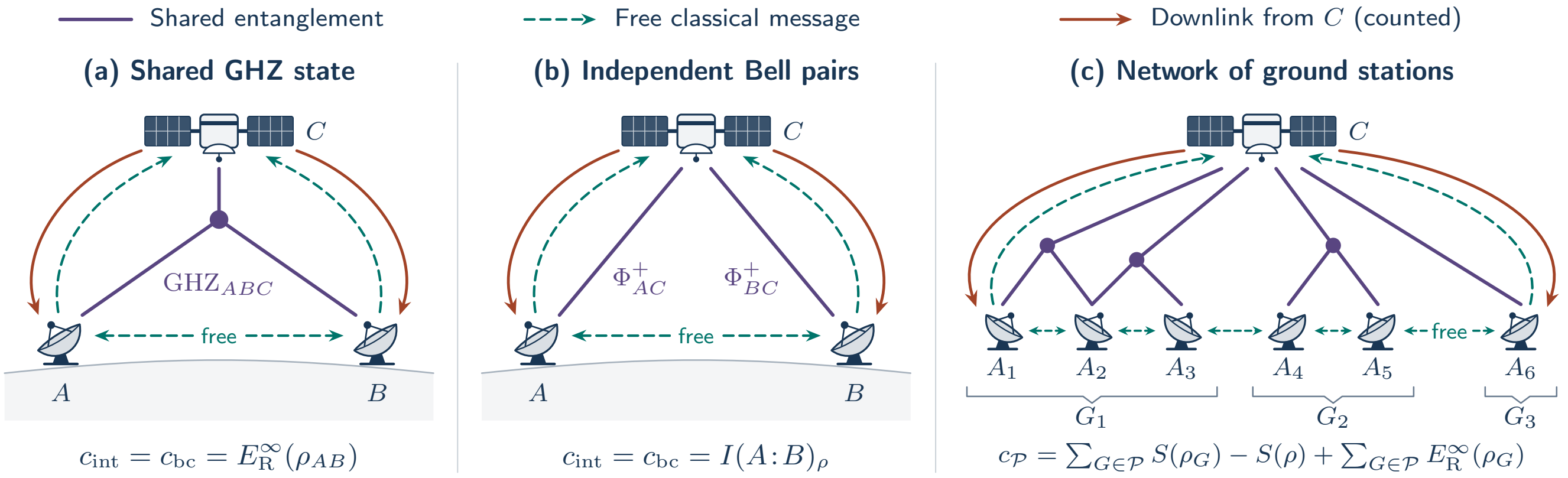
\begin{figure*}[t]
\centering
\begin{tikzpicture}[x=1mm,y=1mm,font=\sffamily\footnotesize,text=ink,
  line join=round,line cap=round,inner sep=0pt,
  heading/.style={font=\sffamily\bfseries\small},
  result/.style={font=\small},
  resource/.style={violet,line width=1.1pt},
  down/.style={rust,line width=.9pt,-{Stealth[length=1.8mm,width=1.45mm]}},
  report/.style={teal,line width=.8pt,dash pattern=on 1.1mm off .68mm,
    -{Stealth[length=1.65mm,width=1.3mm]}},
  pics/satellite/.style={code={
    \draw[ink,line width=1.2pt] (-5.1,0)--(5.1,0);
    \foreach \side in {-1,1}{
      \begin{scope}[xscale=\side]
      \filldraw[draw=ink,fill=ink!86,rounded corners=.22mm,line width=.35pt]
        (3.2,-1.65) rectangle (8.3,1.65);
      \foreach \j in {4.48,5.75,7.02}
        \draw[white!80!ink,line width=.25pt] (\j,-1.6)--(\j,1.6);
      \draw[white!80!ink,line width=.25pt] (3.25,0)--(8.25,0);
      \end{scope}}
    \filldraw[ink,fill=ink!6,rounded corners=.45mm,line width=.6pt]
       (-2.1,-1.85) rectangle (2.1,1.85);
    \fill[ink] (-2.1,.66) rectangle (2.1,1.12);
    \filldraw[ink,fill=white,line width=.5pt] (-1.76,-2.47)
       .. controls (-1.3,-1.13) and (1.3,-1.13) .. (1.76,-2.47)--cycle;
    \draw[ink,line width=.45pt] (0,-2.46)--(0,-3.12);
    \fill[ink] (0,-3.16) circle (.34);
  }},
  pics/station/.style={code={
    \fill[ink] (-.42,1.35)--(.42,1.35)--(.95,-.15)--(-.95,-.15)--cycle;
    \draw[ink,line width=.83pt] (-1.85,-.12)--(1.85,-.12);
    \begin{scope}[shift={(0,2.5)},rotate=-32]
      \filldraw[draw=ink,fill=ink!16,line width=.6pt] (-2.75,.42)
        .. controls (-1.7,-2.16) and (1.7,-2.16) .. (2.75,.42)
        .. controls (1.2,.9) and (-1.2,.9) .. cycle;
      \draw[ink,line width=.42pt] (-2.75,.42)..controls (-1.2,-.06) and (1.2,-.06)..(2.75,.42);
      \draw[ink,line width=.5pt] (-1.51,.26)--(0,2.05)--(1.51,.26);
      \fill[ink] (0,2.05) circle (.43);
    \end{scope}
  }}]
\begin{scope}[yshift=47.3mm]
  \draw[resource] (8,0)--(16,0);
  \node[anchor=west] at (18,0) {Shared entanglement};
  \draw[report] (60,0)--(68,0);
  \node[anchor=west] at (70,0) {Free classical message};
  \draw[down] (120,0)--(128,0);
  \node[anchor=west] at (130,0) {Downlink from $C$ (counted)};
\end{scope}
\foreach \x in {52.5,106}{
  \draw[ink!22,line width=.4pt] (\x,42.4)--(\x,-3.4);}
\foreach \x/\headingtext/\panel in {25.8/{(a) Shared GHZ state}/1,79.2/{(b) Independent Bell pairs}/2}{
  \begin{scope}[xshift=\x mm]
    \node[heading] at (0,41.3) {\headingtext};
    \pic at (0,34.8) {satellite};
    \node[anchor=west] at (9.65,34.8) {$C$};
    \fill[ink!5] (-24,2.4)--(-24,7.7) to[bend left=6] (24,7.7)--(24,2.4)--cycle;
    \draw[ink!38,line width=.5pt] (-24,7.7) to[bend left=6] (24,7.7);
    \foreach \s/\who in {-1/A,1/B}{
      \begin{scope}[xscale=\s]
        \pic[xscale=-1] at (17.7,8.85) {station};
        \draw[down] (8.7,32.6) .. controls (17.7,29.4) and (22.6,21) .. (20.2,14.2);
        \draw[report] (18,14.55) .. controls (19,21.2) and (14.8,27.4) .. (5.2,32);
      \end{scope}
      \node at (17.7*\s,5.55) {$\who$};
    }
    \draw[report,{Stealth[length=1.65mm,width=1.3mm]}-{Stealth[length=1.65mm,width=1.3mm]}]
      (-13.95,11.9)--(13.95,11.9);
    \node[teal,font=\sffamily\scriptsize,fill=white,inner xsep=.8mm] at (0,11.9) {free};
    \ifnum\panel=1
      \draw[resource] (0,30.6)--(0,24.9);
      \foreach \s in {-1,1}
        \draw[resource] (0,24.9)--(15.3*\s,14.2);
      \fill[violet] (0,24.9) circle (1.04);
      \node[violet] at (0,17.65) {$\mathrm{GHZ}_{ABC}$};
      \node[result] at (0,-1.7) {$c_{\rm int}=c_{\rm bc}=\ER(\rho_{AB})$};
    \else
      \foreach \s/\pair in {-1/AC,1/BC}{
        \draw[resource] (1.65*\s,30.6)--(15.3*\s,14.2);
        \node[violet] at (6.25*\s,18.35) {$\Phi^+_{\pair}$};}
      \node[result] at (0,-1.7) {$c_{\rm int}=c_{\rm bc}=I(A\!:\!B)_\rho$};
    \fi
  \end{scope}
}
\begin{scope}[xshift=142.5mm]
  \node[heading] at (0,41.3) {(c) Network of ground stations};
  \pic at (0,34.8) {satellite};
  \node[anchor=west] at (9.65,34.8) {$C$};
  \foreach \s in {-1,1}{
    \begin{scope}[xscale=\s]
      \draw[down] (8.7,32.6) .. controls (23,31) and (35.2,24.4) .. (31.95,15.1);
      \draw[report] (30.05,15.45) .. controls (32.1,23.7) and (20,29.4) .. (5.2,32);
    \end{scope}}
  \foreach \u/\v in {-26.1/-21.9,-16.1/-11.9,-6.1/.1,5.9/10.1,15.9/26.1}{
    \draw[teal,line width=.7pt,dash pattern=on .7mm off .48mm,
          {Stealth[length=1.12mm,width=1mm]}-{Stealth[length=1.12mm,width=1mm]}]
      (\u,12.45)--(\v,12.45);}
  \node[teal,font=\sffamily\scriptsize,fill=white,inner xsep=.35mm] at (21,12.45) {free};
  \foreach \x/\y/\i/\j/\u in {-24/22/-29/-19/-4.5,-14/20.4/-19/-9/-1.6,8/22/3/13/1.6}{
    \draw[resource] (\u,30.6)--(\x,\y);
    \draw[resource] (\i,15.4)--(\x,\y)--(\j,15.4);
    \fill[violet] (\x,\y) circle (.86);}
  \draw[resource] (4.5,30.6)--(29,15.4);
  \foreach \x/\index/\sign in {-29/1/1,-19/2/1,-9/3/1,3/4/-1,13/5/-1,29/6/-1}{
    \pic[scale=.86,xscale=\sign] at (\x,10.5) {station};
    \node at (\x,8.25) {$A_{\index}$};}
  \foreach \x/\w/\name in {-19/14/1,8/9/2,29/4/3}{
    \begin{scope}[xshift=\x mm]
      \draw[ink!65,line width=.48pt] (-\w,6.15)--(-\w,5.1)--(-1,5.1)--(0,4.35)--(1,5.1)--(\w,5.1)--(\w,6.15);
      \node at (0,2.75) {$G_{\name}$};
    \end{scope}}
  \node[font=\footnotesize] at (0,-1.7)
    {$c_{\mathcal P}=\sum_{G\in\mathcal P}S(\rho_G)-S(\rho)+\sum_{G\in\mathcal P}\ER(\rho_G)$};
\end{scope}
\end{tikzpicture}
\caption{Downlink cost for Charlie (satellite $C$) in bits per copy with adjustable supplies. The target has ground-station marginal $\rho$. One broadcast matches the optimal interactive rate for any target in (a) and for pure targets in (b) and (c). Panel (c) shows representative messages. The shared station $A_2$ joins two GHZ sources in $G_1$, giving $\mathcal P=\{G_1,G_2,G_3\}$ in Theorem~\ref{th:network}.}
\label{fig:operation}
\end{figure*}

Consider a satellite serving several ground stations (Fig.~\ref{fig:operation}). The stations can exchange messages and report measurement outcomes freely, but the satellite has a limited downlink. How many bits must it send per copy of the desired joint state, including its own share?

For two parties, one-way communication suffices for pure-state conversion~\cite{lp}, and the communication per copy can vanish in entanglement dilution~\cite{bbps,lo,hw,hl}. Treating the ground stations as one party would allow joint quantum operations across distant sites. With separate laboratories, extra rounds can improve conversion and distillation~\cite{rounds,randomparty}.

Earlier work on Bell links studied the distribution of specific states from a hub~\cite{hub} and the cost of preparing the receivers' marginal alone~\cite{wak}. For a pure target shared with the satellite, state splitting over two independent Bell links achieves a rate equal to the receivers' mutual information~\cite{cheng}. Can the satellite lower this rate by replying as reports arrive? How does the minimum change when several stations share one source?

We prove that with adjustable source rates, one broadcast per block matches the optimal interactive rate. With a common Greenberger--Horne--Zeilinger (GHZ) source [Fig.~\ref{fig:operation}(a)], the cost for any pure or mixed target equals the regularized relative entropy of entanglement of the ground stations' marginal. Below this threshold we determine the fidelity exponent with unrestricted GHZ supply.

For pure targets, the mutual information rate on two Bell links is optimal even with feedback. With independent GHZ sources, the cost separates into total correlation between connected groups and entanglement within groups [Fig.~\ref{fig:operation}(b),(c)].

\topic{Communication from a common source}
The central station, Charlie, holds $C$ of a finite-dimensional target $\Psi_{\Rec C}$. The $n\ge2$ receivers hold $\Rec=A_1\cdots A_n$ in separate laboratories. Write $\rho=\tr_C\Psi$ and $\Rec=AB$ for two receivers. We identify pure states with their projectors. A mixed target specifies no external reference.

The only shared input is
\[
 \ket{\GHZ_K}_{X_0 X_1\cdots X_n}=\frac{1}{\sqrt K}\sum_{j=1}^K\ket j_{X_0}\bigotimes_{i=1}^n\ket j_{X_i}.
\]
Charlie holds $X_0$ and receiver $i$ holds $X_i$. The parties use finite-round trace-preserving LOCC with uncorrelated local ancillas. Each laboratory can act jointly on all its registers.

All messages sent by receivers are free. In an \emph{interactive} protocol Charlie may reply repeatedly. In a \emph{broadcast} protocol he may send one common message at a prescribed stage. We charge $\log M$ bits if Charlie has at most $M$ possible outgoing records, counting observable choices of recipients, timing and termination. Logarithms are base two. Group $m$ copies by laboratory, $\Rec^m=A_1^m\cdots A_n^m$. Let
\[
 F_m(K,M)=\sup_\Lambda F\bigl(\Lambda(\GHZ_K),\Psi_{\Rec C}^{\otimes m}\bigr)
\]
be the optimal squared fidelity over interactive protocols. Here $F(\xi,\tau)=\|\sqrt\xi\sqrt\tau\|_1^2$ and $\Lambda(\GHZ_K)$ is the unconditional output. Write $F_m^{\rm int}=F_m$ and denote the broadcast optimum by $F_m^{\rm bc}$.

For reliable preparation set $K_m=2^{\lfloor mR\rfloor}$ and $M_m=2^{\lfloor mc\rfloor}$. For $\nu\in\{\mathrm{int},\mathrm{bc}\}$, the cost $c_\nu$ is the infimum of $c\ge0$ giving $F_m^\nu(K_m,M_m)\to1$ at some fixed finite rate $R$ of qubit GHZ states per copy. For the fidelity exponent we optimize the supply separately at each $m$. Write $F_m^\nu(\infty,M)$ for the supremum over finite $K$.

Tracing out $X_0$ leaves the receivers a common random label. As long as Charlie is silent, their state remains fully separable. Let $\SEP_\ell$ denote the states separable across $A_1^\ell:\cdots:A_n^\ell$. Minimizing over these states gives the regularized relative entropy of entanglement~\cite{vp}
\[
 \ER(\rho)=\lim_{\ell\to\infty}\frac1\ell
 \min_{\sigma\in\SEP_\ell}D(\rho^{\otimes\ell}\Vert\sigma).
\]
Here $D(\rho\Vert\sigma)=\tr\rho(\log\rho-\log\sigma)$ for $\op{supp}\rho\subseteq\op{supp}\sigma$ and $+\infty$ otherwise. Replacing $D$ by the sandwiched R\'enyi divergence~\cite{liyao}
\begin{equation}
 \widetilde D_\alpha(\rho\Vert\sigma)
 =\frac{2\alpha}{\alpha-1}\log
 \bigl\|\sigma^{(1-\alpha)/(2\alpha)}\sqrt\rho\bigr\|_{2\alpha}
 \label{eq:sandwich}
\end{equation}
defines $\widetilde E_{\rm R,\alpha}^\infty$ for $1/2\le\alpha<1$. The norm is the Schatten $2\alpha$-norm, so $\widetilde D_{1/2}=-\log F$. Subadditivity gives both limits.

\begin{boxtheorem}[Common GHZ source]\label{th:general}
For any target state $\Psi_{\Rec C}$, set $\rho=\tr_C\Psi$. Suppose receiver messages are free.

\smallskip\noindent\textbf{(i) Broadcast cost.} Optimizing over finite $R$ gives
\begin{equation}
 c_{\rm int}=c_{\rm bc}=\ER(\rho)\eqqcolon c_{\rm rel}.
 \label{eq:general}
\end{equation}
For $c>c_{\rm rel}$, parallel reports to Charlie and one broadcast achieve $1-F_m^{\rm bc}(K_m,M_m)\le 2^{-\Omega(m)}$ for some finite~$R$.

\smallskip\noindent\textbf{(ii) Fidelity exponent.} With unrestricted GHZ supply, for every $c\ge0$ and either protocol $\nu\in\{\mathrm{int},\mathrm{bc}\}$,
\begin{align}
 E_\infty(c)&:=\lim_{m\to\infty}-\frac1m\log F_m^\nu(\infty,M_m)\nonumber\\
 &=\sup_{1/2\le\alpha<1}
 \frac{1-\alpha}{\alpha}\left[\widetilde E_{\rm R,\alpha}^\infty(\rho)-c\right].
 \label{eq:allrates}
\end{align}
The exponent is positive exactly when $c<c_{\rm rel}$.
\end{boxtheorem} 


Consider two GHZ states and a triangle of Bell pairs, one per edge. Their Schmidt spectra agree across every cut~\cite{bprst,lpsw,gu}. With Charlie's help, Alice and Bob can obtain two Bell pairs from either target~\cite{liwang}. Tracing out Charlie leaves only shared randomness in the first case and one Bell pair in the second. The costs are therefore zero and one bit per copy.

To prepare the triangle, assign a GHZ state to each edge. The opposite party measures in the $X$ basis and reports the sign. Only the $AB$ sign uses Charlie's downlink.

\topic{From a transcript to a single position}
Separability suffices for silent preparation. For any $\xi\in\SEP_m$ the parties can silently prepare a purification of $\xi$ with Charlie holding the purifying register. A receiver adjusts the weights of the GHZ label to those of a pure product decomposition. Each receiver coherently prepares its factor, measures its label in a Fourier basis and reports the outcome to Charlie. He removes the resulting phase~\cite{sm}. Uhlmann's theorem~\cite{uhl} then gives
\begin{equation}
 F_m(\infty,1)=\max_{\xi\in\SEP_m}F(\rho^{\otimes m},\xi).
 \label{eq:silentmain}
\end{equation}
For a mixed target, Charlie holds the extra register of a target purification and discards that register at the end.

Let the receivers guess Charlie's outgoing record uniformly while he processes their reports silently. Each matching branch reproduces its original output with weight $1/M$. The other branches add a positive operator. Tracing out Charlie relates the actual receiver state $\tau$ to the simulated state $\xi$ by
\begin{equation}
 \tau\le M\xi,\qquad \xi\in\SEP_m .
 \label{eq:dommain}
\end{equation}

The same inequality suggests a broadcast. For $M>1$, write $\xi=\tau/M+(1-1/M)\omega$. From a silent purification of $\xi$, Charlie can realize this decomposition by a local isometry and a flag measurement. On success, with probability $1/M$, he obtains a purification of $\tau$ with squared overlap $F(\rho^{\otimes m},\tau)$ with the purified target.

Run $M$ independent trials. Charlie broadcasts the first successful position and everyone keeps that position. If all trials fail he announces position 1, so failure uses no extra message. Let $B_m(M)$ be the maximum of $F(\rho^{\otimes m},\tau)$ over the states in Eq.~\eqref{eq:dommain}. Success has probability $a_M=1-(1-1/M)^M$. This protocol and monotonicity under tracing out Charlie give
\begin{equation}
 a_M B_m(M)\le F_m^{\rm bc}(\infty,M)
 \le F_m^{\rm int}(\infty,M)\le B_m(M).
 \label{eq:positions}
\end{equation}
The bounds coincide for $M=1$. Since $a_M\ge1-1/e$, the two fidelities have the same exponent.

Li and Yao~\cite{liyao} determined the exponent for a fixed tensor-power reference in Eq.~\eqref{eq:dommain}. Here $\xi$ can correlate all copies within a laboratory. Concatenating finite blocks with different references gives convex combinations of exponent functions. A minimax exchange then yields Eq.~\eqref{eq:allrates}~\cite{sm}.

\topic{Fidelity below threshold}
A binary test makes the threshold visible. If it accepts $\rho^{\otimes m}$ with probability $1-\epsilon$ and every $\xi\in\SEP_m$ with probability at most $\beta$, Eq.~\eqref{eq:dommain} gives
\[
 \sqrt{F_m(K,M)}\le\sqrt{M\beta}+\sqrt\epsilon .
\]
For $c<a<\ER(\rho)$ the generalized quantum Stein's lemma~\cite{lami,hy} gives tests with $\beta\le2^{-ma}$ and $\epsilon\to0$. For the triangle, projection onto the $m$ Bell pairs on $AB$ already gives $F_m(K,M)\le M2^{-m}$.

For exponential decay, purify $\rho$ to $\varphi$ and $\tau$ to a vector attaining the fidelity with $\varphi^{\otimes m}$. Project its purifying register onto the target's typical subspace, losing at most $2^{-\Omega(m)}$ in overlap. The rank bound and Eq.~\eqref{eq:dommain} give a product expansion with squared sum of coefficient moduli at most $M2^{m(S(\rho)+\delta)}$, where $S$ denotes von Neumann entropy.

Suppose the overlap decayed subexponentially along a subsequence. The filter $(1-q)I+q\varphi$ on each copy preserves the target component and suppresses orthogonal components. For fixed small $q>0$ the normalized output has vanishing mean rejection probability in the test $\{\varphi,I-\varphi\}$.

Filtering and normalization add at most $O(q)m+o(m)$ to the logarithm of the squared coefficient sum. Replacing one copy at a time by $\varphi$ changes the relative entropy of entanglement by $o(m)$ in total. Sending $q,\delta$ to zero gives $\ER(\varphi)\le S(\rho)+c$. Yet $\gamma\le\gamma_{\Rec}\otimes I$ for fully separable $\gamma$ implies $\ER(\varphi)\ge S(\rho)+\ER(\rho)$, a contradiction below threshold~\cite{sm}.

For the triangle, each missing bit halves the optimal fidelity with unrestricted supply. The symmetric three-qubit $W$ state behaves differently. Its silent exponent is $0.19648$ bits per copy. At that communication rate the exponent is still $0.01165$, and the threshold is $0.25163$. The excitation counts that dominate the silent overlap are atypical under the target~\cite{sm}.

\topic{Reliable preparation at a finite GHZ rate}
The trials in Eq.~\eqref{eq:positions} can consume exponentially many GHZ states. For a linear supply, use columns of registers, one register per receiver in each column. Charlie broadcasts which columns to keep~\cite{split,sm}.

Fix a separable $\sigma$ whose support contains that of $\rho$. For sufficiently large $b$, the state
\begin{equation}
 \omega_b=\sigma+(\sigma-\rho)/b
 \label{eq:blank}
\end{equation}
compensates for the marked columns. Assign $\rho$ to a mark and $\omega_b$ to a blank. Marking with probability $1/(1+b)$ gives mean $\sigma$. The Holevo information $\chi$ of this binary ensemble, expressed per mark, is
\begin{align}
 C_b&=(1+b)\chi=D(\rho\Vert\sigma)+bD(\omega_b\Vert\sigma)\nonumber\\
    &=D(\rho\Vert\sigma)+O_{\rho,\sigma}(1/b).
 \label{eq:rate}
\end{align}
The first variation of $D(\cdot\Vert\sigma)$ vanishes at $\sigma$ along traceless perturbations. Thus the blank costs only $O(1/b)$ per mark.

Take $N=\lceil(1+b)m\rceil$ columns. For $c>C_b$, we can increase the marking probability slightly, adjusting the blank to keep the mean fixed. Then fewer than $m$ marks occur with exponentially small probability, while $\log M_m$ exceeds $N$ times the new Holevo information by a linear margin. Quantum soft covering~\cite{cg,sm} gives a list of $M_m$ masks whose average state is exponentially close to $\sigma^{\otimes N}$ in trace norm. We can replace every deficient mask at exponentially small additional cost.

From the reference, Charlie uses a local isometry to approximate a purification of the list average in which he holds the mask index and purifies each column. He reads and broadcasts the index. Everyone keeps the first $m$ marks. Even entangled blanks need no separate preparation.

For $R>(1+b)S(\sigma)$ a uniform mixture of $K_m$ pure product states approximates the reference exponentially well~\cite{sm}. The uniform weights let all receivers send their Fourier outcomes to Charlie in parallel.

Finally, choose a finite $\ell$ and $\sigma\in\SEP_\ell$ with $c_\ell=D(\rho^{\otimes\ell}\Vert\sigma)/\ell<c$. Such a choice exists for every $c>\ER(\rho)$. Apply Eq.~\eqref{eq:rate} to blocks and choose $b$ so that $C_b/\ell<c$. One index selects $\lceil m/\ell\rceil$ blocks. For fixed $\ell,\sigma$, a GHZ rate of order $1/(c-c_\ell)$ suffices as $c\downarrow c_\ell$. If this block attains $\ER(\rho)$, the saving from interaction at large fixed $R$ is at most $O(1/R)$ bits per copy~\cite{sm}. Antisymmetric states illustrate the benefit of optimizing over blocks~\cite{vw,sm}.

\topic{Independent sources}
Give Charlie one Bell pair with Alice and one with Bob [Fig.~\ref{fig:operation}(b)]. He can create a GHZ state by measuring the parity of his two qubits and telling Bob whether to flip. Even with unlimited Bell pairs the optimal squared fidelity for $m$ triples is $\min(1,M/2^m)$ (Proposition~\ref{pr:star} in Ref.~\cite{sm}).

The cost depends on source connectivity~\cite{div,svw,yang}. Each independent GHZ source serves Charlie and a nonempty receiver subset. The subsets cover all receivers. A singleton gives a Bell link~\cite{links}. A shared receiver can fuse labels by reporting their parity freely. If only Charlie is shared, this report counts.

Join receivers sharing a source. The connected components $G$ form a partition $\mathcal P$ [Fig.~\ref{fig:operation}(c)]. Even free messages can correlate different groups.

\begin{boxtheorem}[Cost across and within groups]\label{th:network}
Let $\Psi_{\Rec C}$ be pure, $\rho=\tr_C\Psi$, and $\rho_G$ its marginal on group $G$. With free receiver messages and adjustable finite rates for the independent sources, interaction and one broadcast have the same infimum communication rate
\begin{equation}
 c_{\mathcal P}=
 \underbrace{\sum_{G\in\mathcal P}S(\rho_G)-S(\rho)}_{\text{total correlation}}
 +\underbrace{\sum_{G\in\mathcal P}\ER(\rho_G)}_{\text{entanglement}} .
 \label{eq:network}
\end{equation}
Separability within $G$ is across its individual receivers. Below $c_{\mathcal P}$ the fidelity tends to zero even with unrestricted source supplies.
\end{boxtheorem}

Each group can silently purify a separable reference with Charlie. The relative entropy to the product of these references splits into the two terms in Eq.~\eqref{eq:network} after optimization and regularization. Charlie uses a single mask to select the same columns in every group.

To recover the product structure, guess Charlie's record and condition on the receiver history $t$, including the guess. If $p_t$ and $\tau_t$ are the probability and receiver state of the corresponding true branch, then
\[
 p_t\tau_t\le Mq_t\bigotimes_G\sigma_{tG},\qquad\sum_t q_t\le1 .
\]
Here $q_t$ is the simulated probability before checking the guess. Fixing the history fixes the local maps. The simulated state remains a product across groups and separable within each group.

For exact preparation, purity gives $\tau_t=\rho^{\otimes m}$ on every branch of positive probability. The mean relative entropy to the product references is at most $\sum_t p_t\log(Mq_t/p_t)\le\log M$. Expanding the logarithm of a product yields the two costs in Eq.~\eqref{eq:network}.

For approximate preparation we apply a Stein test in each group. Inside its typical subspace we discard the directions where the branch reference has large eigenvalues. Their small rank bounds the lost target weight uniformly in $t$. A joint typical projector then accounts for the total correlation. Purity lets us average the resulting fidelity bounds over histories~\cite{sm}.

With independent Bell links, two GHZ states and the triangle both cost two bits per copy. At one bit per copy and even $m$, their optimal squared fidelities are $2^{-m}$ and $2^{-m/2}$, respectively. The budget covers $m$ parities or $m/2$ swaps. Adding a common GHZ supply can reverse this ordering~\cite{sm}.

\topic{Graph states at fixed supply}
Place a qubit at each vertex of a graph $G=(V,E)$, one vertex per laboratory. Applying controlled-$Z$ along each edge to $\ket+^{\otimes |V|}$ gives $\ket G$. A vertex cover meets every edge. The cut rank is the binary rank of the adjacency submatrix across the cut~\cite{hein,schatzki}.

\begin{boxtheorem}[Exact graph-state fidelity]\label{th:graph}
Suppose $G$ has a vertex cover of size $r$ and a cut of rank $r$. Set $s=1$ if Charlie has a neighbor and $s=0$ otherwise. With only $\GHZ_K$ and at most $M$ outgoing records from Charlie, the optimal squared fidelity for $m$ copies of $\ket G$ satisfies
\begin{equation}
 F_m^{\rm bc}(K,M)=F_m(K,M)
 =\min\!\left\{1,\frac{K}{2^{mr}},\frac{M}{2^{m(r-s)}}\right\}.
 \label{eq:graph}
\end{equation}
for all integers $m,K,M\ge1$. Perfect preparation requires at least $r$ qubit GHZ states and $c_{\rm rel}=r-s$ bits per copy. One broadcast attains both minima simultaneously.
\end{boxtheorem}

This covers all forests and even cycles. On a four-site path with Charlie at an interior vertex, $F_1=\min\{1,K/4,M/2\}$. One bit raises fidelity from $1/2$ to one for $K=4$ but leaves it at $1/2$ for $K=2$.

The specified cut gives $D=2^{mr}$ equal Schmidt weights, bounding fidelity by $K/D$. Maximizing the overlap over Charlie's local vector gives $\tr(\rho^{\otimes m}\xi)\le1/D$ for every separable $\xi$. Since $\rho^{\otimes m}$ has rank $d=2^{ms}$, Cauchy--Schwarz in Eq.~\eqref{eq:silentmain} bounds the silent fidelity by $d/D$. Guessing the record gives the bound $Md/D$.

The cover yields $D$ orthogonal product terms in $d$ rows indexed by Charlie's state. Retain $\min(D,K,dM)$ terms in at most $M$ columns. Charlie measures the column index in a Fourier basis and broadcasts the outcome for phase correction. The retained fraction gives Eq.~\eqref{eq:graph}~\cite{sm}.

\topic{Discussion}
With adjustable source rates, one broadcast per block matches the optimal interactive downlink rate. For a common GHZ source, this rate equals the Stein exponent for testing the receivers' marginal against fully separable states. For independent sources and pure targets, it splits into entanglement within groups and total correlation across groups. On two Bell links it reduces to mutual information, the randomness cost of erasing correlations~\cite{gpw}.

These results allow the supply to depend on the target. If the satellite must fix it before the request arrives, can interaction save bits? Theorem~\ref{th:graph} rules this out for the graph states it covers. Even with unrestricted GHZ supply, it remains open whether the $1-1/e$ guarantee from Eq.~\eqref{eq:positions} is sharp and when reliability holds at $c=c_{\rm rel}$.

A separate challenge is to extend Theorem~\ref{th:network} to mixed targets. On two Bell links, dephasing a GHZ target preserves the receivers' marginal but lowers the cost from one bit to zero. Alice can send a fair bit to Bob and Charlie for free. A converse must bound the cost when only the average over protocol branches needs to approach the target.

\topic{Data and code availability}Plot formulas and coordinates are in the Supplemental Material. Our \href{https://github.com/QuAIR/Relative-Entropy-of-Entanglement-BC}{Lean formalization} of the main results builds on Lean-QIT~\cite{leanqit}.
\topic{AI use disclosure}OpenAI Codex assisted with derivations, numerical checks, figures and writing.
\par


\clearpage
\onecolumngrid
\setlength{\abovedisplayskip}{7pt plus 2pt minus 2pt}
\setlength{\belowdisplayskip}{7pt plus 2pt minus 2pt}

\setcounter{page}{1}
\renewcommand{\thepage}{S\arabic{page}}
\setcounter{equation}{0}
\renewcommand{\theequation}{S\arabic{equation}}
\setcounter{figure}{0}
\renewcommand{\thefigure}{S\arabic{figure}}
\setcounter{boxtheorem}{0}
\renewcommand{\theboxtheorem}{S\arabic{boxtheorem}}
\renewcommand{\theprop}{S\arabic{prop}}
\setcounter{secnumdepth}{2}
\begin{center}
{\large\bfseries Supplemental Material}\\[4pt]
{\large\papertitle}
\end{center}
\noindent The cost in Table~\ref{tab:costs} depends on the sources that supply the receivers with common labels. Section~\ref{sec:general} relates a silent protocol to a separable receiver state and derives the unrestricted fidelity exponent in Secs.~\ref{sec:universal} and~\ref{sec:positive}. Section~\ref{app:cover} gives the covering estimate that makes reliable preparation possible at a finite GHZ rate.

Sections~\ref{sec:network} and~\ref{sec:wyner} treat independent sources and the savings from a limited common supply. Sections~\ref{app:graph}--\ref{app:many} determine the fidelity for a class of graph states and identify a spectral obstruction for Dicke states. Section~\ref{app:finite} gives finite protocols and a way to remove independent phase flips without a message from Charlie.
\renewcommand{\thetable}{S\arabic{table}}
\begin{table}[h]
\caption{Communication from Charlie for different entanglement supplies. Each cost is an infimum rate for vanishing error. The Bell-link rates are adjustable. The last row compares fidelities at fixed block length and fixed budgets.}\label{tab:costs}
\renewcommand{\arraystretch}{1.17}\begin{ruledtabular}
\begin{tabular}{@{}p{.265\linewidth}p{.235\linewidth}p{.423\linewidth}@{}}
Supply & Target & One broadcast versus interaction\\ \hline
Common GHZ, adjustable & Pure or mixed & Same threshold [Eq.~\eqref{eq:general}]. With unrestricted supply, same exponent [Eq.~\eqref{eq:allrates}]\\
Independent GHZ sources at adjustable rates & Pure & Same rate, total correlation across groups plus entanglement within groups [Eq.~\eqref{eq:network}], strong converse\\
Bell links plus $T$ GHZ states per copy & \raggedright Pure tripartite qubit stabilizer & Same rate $e+[g+e-T]_+$ and same fidelity exponent [Eqs.~\eqref{eq:hybrid} and~\eqref{eq:lossmain}]\\
Bell links plus $T$ GHZ states per copy & Purified classical pair & Same rate $f_P(T)$. Unit saving up to the common label entropy $H(J)$, zero rate from $C_{\rm W}(P)$ [Eqs.~\eqref{eq:common} and~\eqref{eq:unit}]\\
Common $\GHZ_K$ alone & Graph with equal cut rank and cover size & Same exact fidelity. Separate limits from Schmidt rank and outgoing messages [Eq.~\eqref{eq:graph}]
\end{tabular}
\end{ruledtabular}
\end{table}

\section{Communication from a common GHZ source}\label{sec:general}
Write $\Rec=A_1\cdots A_n$ and $\rho_{\Rec}=\tr_C\Psi_{\Rec C}$. The converse will depend only on this marginal. For achievability we can therefore treat a mixed target by choosing a purification $\ket{\Phi}_{\Rec CE}$ and assigning $E$ to Charlie. This choice leaves $\rho_{\Rec}$ unchanged, and discarding $E^m$ at the end can only increase fidelity with the prescribed output. The task specifies no external reference.

\paragraph{Two classes of protocols.}
For $m$ copies let $K_m=2^{\lfloor mR\rfloor}$ and $M_m=2^{\lfloor mc\rfloor}$. The interactive optimum $F_m^{\mathrm{int}}=F_m$ allows Charlie to respond throughout the protocol. The broadcast optimum $F_m^{\mathrm{bc}}$ allows him at most one common message at a prescribed stage. Both classes allow free feedback and communication among receivers. For $\nu\in\{\mathrm{int},\mathrm{bc}\}$ define
\[
 c_\nu(\Psi)=\inf\{c\ge0:\exists\,R\in[0,\infty),\
 \lim_{m\to\infty}F_m^\nu(K_m,M_m)=1\}.
\]
The GHZ rate $R$ may depend on $c$ but not on $m$. Only Charlie's outgoing messages are restricted.

\subsection{Silent preparation and transcript guessing}
All systems and classical records are finite. First take a pure target $\Psi_{\Rec C}$. When Charlie sends nothing, he can defer his operations until the receivers have finished. Their initial state is a uniform mixture of common labels. Every receiver protocol preserves its full separability.

For the reverse direction, take a separable state with a pure product decomposition of length at most $K$. Pad the probability vector $(p_j)$ with zeros. One receiver measures the GHZ label with diagonal Kraus entries $\sqrt{p_{j+a}}$ on label $j$ for outcome $a$ modulo $K$. The receiver announces $a$ and all parties shift their labels by $a$. The normalized amplitudes are now $\sqrt{p_j}$.

Each receiver prepares its local factor coherently controlled by $j$, measures the label in the Fourier basis and reports the outcome to Charlie. He cancels the phases and holds the purification register. By Uhlmann's theorem a local isometry on his register gives a squared overlap with the target tensored with a fixed ancilla equal to the marginal fidelity. Discarding the ancilla preserves this lower bound.

For a mixed target, apply the same construction to its purification at Charlie and trace out the extra system. Every separable state here admits a finite product decomposition. Optimizing over $K$ and using monotonicity under tracing out Charlie for the converse gives
\begin{equation}
 F_m(\infty,1)=\max_{\xi\in\SEP_m} F(\rho_{\Rec}^{\otimes m},\xi).
 \label{eq:silent}
\end{equation}
Here $\SEP_m=\SEP(A_1^m:\cdots:A_n^m)$, so every product in a decomposition has the form $\bigotimes_i\xi^{(i)}_{A_i^m}$.

\paragraph{Accounting for Charlie's messages.}
The cost is $\log M$ for an alphabet of $M$ completed outgoing records. This worst-case count includes every observable choice of timing, recipient, silence and termination. A label of $\lceil\log M\rceil$ bits identifies the record once the protocol ends. During the protocol Charlie's later symbols can depend on new reports.

The same threshold holds for a schedule of binary transmissions chosen before the protocol. With $b_m$ outgoing slots at prescribed times and for prescribed recipients, at most $2^{b_m}$ records can occur if Charlie has no other signaling channel. The converse in Theorem~\ref{th:general} applies. For achievability, schedule $\lceil\log M\rceil$ consecutive slots after the receiver reports and send the index to a designated receiver who relays it freely.

\paragraph{Guessing the outgoing record.}
Fix a protocol tree and pad unused rounds with null symbols. One receiver draws a uniform guess from an alphabet padded to $M$ values and shares it with the other receivers. They substitute its symbols for Charlie's messages in their decision rules. Charlie runs his instruments on the actual incoming reports and sends nothing. Use arbitrary trace-preserving continuations for inconsistent histories.

Each leaf of the original tree has a unique matching guess. Along that branch the simulation reproduces every local map and contributes the original subnormalized output with weight $1/M$. Thus the actual output $\Omega$ and the silent output $\widetilde\Omega$ satisfy $\widetilde\Omega=\Omega/M+\Delta$ with $\Delta\ge0$. Sandwich this inequality by the square root of the target. Operator monotonicity of the square root, followed by tracing and squaring, gives for pure and mixed targets
\[
 F_m(K,M)\le M F_m(K,1).
\]
Tracing out Charlie instead gives a bound on the receiver state $\tau=\tr_{C^m}\Omega$. With $\xi=\tr_{C^m}\widetilde\Omega$, we have
\begin{equation}
 \tau_{\Rec^m}\le M\xi_{\Rec^m},\qquad \xi_{\Rec^m}\in\SEP_m .
 \label{eq:dom}
\end{equation}

\paragraph{Inputs with a separable receiver marginal.}
The simulation works for any input. To obtain separability in Eq.~\eqref{eq:dom}, it suffices that the initial receiver marginal be fully separable. Examples include locally noisy GHZ states, independent Bell links to Charlie and a GHZ source supplemented by an independent resource with a fully separable receiver marginal. Section~\ref{app:finite} treats achievability under independent phase noise.

If several parties face outgoing budgets on a common GHZ source, apply the converse to each party $i$ in turn and allow all other messages for free. The necessary conditions $c_i\ge E_{\mathrm{R}}^\infty(\tr_i\Psi)$ then hold simultaneously.
\paragraph{Two GHZ states versus a triangle of Bell pairs.}
For the comparison in the Letter, let $\Phi^+$ denote the projector onto $(\ket{00}+\ket{11})/\sqrt{2}$. Each party holds two qubits. Its reduced state is $I_4/4$ for either pure target, which fixes all three Schmidt spectra.

Give the parties three GHZ states per copy of either target. To obtain the first target they discard one of the three. For the triangle, label the qubits by their incident edges. The $AB$ marginal is $\Phi^+_{A_B B_A}\otimes (I_{A_C}/2)\otimes(I_{B_C}/2)$. Appending and discarding local factors preserve the relative entropy of entanglement, so the regularized value is one~\cite{vp}.

In fact the bound holds at every block length. Test only the $m$ pairs on edge $AB$ with $(\Phi^+)^{\otimes m}$. The squared overlap of a product vector with this maximally entangled vector is at most $2^{-m}$ by Cauchy--Schwarz. Convexity and Eq.~\eqref{eq:dom} bound the acceptance probability by $M2^{-m}$, hence also the fidelity with the full triangle.
For achievability assign one GHZ state to each edge. The opposite party measures in the $X$ basis and sends the sign to one endpoint for phase correction. Only the $m$ signs for $AB$ cost Charlie any bits. They form a uniform string. Charlie and the receivers agree on $\min(M,2^m)$ strings and Charlie sends the corresponding index whenever the string is on the list. Otherwise he sends the first index. An incorrect correction gives an orthogonal Bell string, so the fidelity is exactly $\min(1,M2^{-m})$. Relabeling gives the same result for any designated sender.
\begin{prop}[Exact fidelity for fusing Bell pairs]\label{pr:star}
Let Charlie share independent Bell pairs with Alice and Bob, with no other shared resource. For all integers $m,M\ge1$, the optimal squared fidelity for preparing $m$ tripartite GHZ states with at most $M$ outgoing transcripts from Charlie and free receiver messages is
\[
 F_{\mathrm{opt}}=\min\{1,M/2^m\}.
\]
This optimum over arbitrary supplies and interactive protocols is attained by one broadcast using $m$ Bell pairs per link.
\end{prop}
\begin{proof}
Each pair of links supplies a random parity at Charlie. A message selects which parity correction the receivers apply. The converse shows that no collective protocol can improve on this strategy.

Defer a silent Charlie's operations. Conditioned on a fine-grained receiver transcript before Charlie acts, the marginal on $AB$ is a product $\alpha\otimes\beta$, since it started as a product and each receiver branch acts locally. Charlie's deferred trace-preserving map leaves this conditional marginal unchanged. Put $d=2^m$. By tracing out Charlie and measuring the receivers in the label basis, the branch fidelity is at most
\[
 d^{-1}\left(\sum_{j=1}^d\sqrt{\alpha_{jj}\beta_{jj}}\right)^2\le d^{-1}.
\]
Average over branches using linearity of the pure-target fidelity, then guess the outgoing transcript. For achievability Charlie applies a controlled NOT from his first half to his second, measures the second in the computational basis and sends the parity to Bob. Bob flips his bit if necessary. For $m$ pairs per link the parity string is uniform on $d$ values. Assign distinct messages to $\min(M,d)$ of them and reuse the first assigned message otherwise. Bob corrects for the assigned parity. Each assigned string gives the exact target. For any unassigned string a nonzero residual bit flip at Bob gives an orthogonal state.
\end{proof}

\subsection{A testing converse below the communication threshold}
The generalized Stein lemma was formulated by Brand\~ao and Plenio~\cite{bp}. Berta et al.~\cite{gap} identified a gap in its original proof. We use the testing formulation proved by Lami~\cite{lami}, see also Hayashi and Yamasaki~\cite{hy}.

Fix $c<a<E_{\mathrm{R}}^{\infty}(\rho)$ and $0<\epsilon<1$. By the generalized quantum Stein lemma~\cite[Theorem~1]{lami}, for all sufficiently large $m$ a test $0\le T_m\le I$ satisfies
\[
 \tr(T_m\rho^{\otimes m})\ge1-\epsilon,\qquad
 \sup_{\xi\in{\rm SEP}(A_1^m:\cdots:A_n^m)}\tr(T_m\xi)\le2^{-ma}.
\]
To check the five hypotheses of Ref.~\cite[Sec.~II]{lami}, group all $m$ registers of each receiver into one laboratory. The free set is the convex hull of a compact set of product projectors, hence convex and closed in finite dimension. It contains all tensor powers of the full-rank product of local maximally mixed states. Tracing out one copy acts locally on each factor. Tensoring two free states preserves their product decompositions after regrouping, and simultaneous copy permutations are local unitaries. These statements allow entanglement between copies inside a laboratory. The test is a mathematical bound and need not be implementable by LOCC. By \eqref{eq:dom}, its acceptance on the actual marginal is at most $M_m2^{-ma}$. Applying the binary measurement to both marginals and using fidelity monotonicity gives
\begin{equation}
 \sqrt{F_m(\infty,M_m)}\le \sqrt{M_m2^{-ma}}+\sqrt{\epsilon}.
 \label{eq:steintest}
\end{equation}
First take $m\to\infty$, then $\epsilon\downarrow0$. This proves the converse even if the GHZ supply has no rate bound. The test can depend on $\epsilon$ but is uniform in the protocol and $K$. A diagonal choice of decreasing $\epsilon$ gives vanishing type-I error.

The testing step also applies to a sequence of targets with receiver marginals $\rho^{(m)}$. If tests $T_m$ accept $\rho^{(m)}$ with probability tending to one and every $\xi\in\SEP_m$ with probability at most $2^{-ma}$, Eq.~\eqref{eq:steintest} forces fidelity to vanish for $c<a$. This implication uses no independence. Testing results for mixed and varying sources~\cite{mix,robust} motivate considering such sequences.

\subsection{One broadcast and the unrestricted fidelity exponent}\label{sec:universal}
We first compare both protocols with an optimization over receiver states [Eq.~\eqref{eq:positions}]. For a fixed product reference this optimization has a known exponent. We recover the full optimization by allowing arbitrary finite blocks and interchanging the optimization over references with that over the R\'enyi order [Eq.~\eqref{eq:allrates}]. Section~\ref{sec:positive} proves strict positivity below Eq.~\eqref{eq:general} directly at the regularized level.

\paragraph{A finite-block comparison.}
Write $\rho_m=\rho^{\otimes m}$ and
\begin{equation}
 B_m(M)=\max_{\tau,\xi}\{F(\rho_m,\tau):\ \tau\text{ a state},\ \xi\in\SEP_m,\ \tau\le M\xi\}.
 \label{eq:envelope}
\end{equation}
The feasible set is compact. The upper bound follows from Eq.~\eqref{eq:dom}. Choose an optimal pair. Purify the target on the receivers and Charlie, enlarging Charlie's space as necessary. Choose a purification $\ket u$ of $\tau$ with squared overlap $B_m(M)$ with that pure target. If $M=1$, necessarily $\tau=\xi$ and silent preparation suffices. For $M>1$ choose any purification $\ket v$ of $(M\xi-\tau)/(M-1)$. The vector
\[
 M^{-1/2}\ket{0}\ket u+\sqrt{1-1/M}\ket{1}\ket v
\]
purifies $\xi$ with the flag at Charlie. A local isometry at Charlie therefore realizes it from the silently prepared purification. Independent parallel preparations of $M$ such systems use a single finite GHZ source by factoring its label. Charlie reads all flags at a prescribed time and announces the first zero, with the same fallback index 1 on an all-one record. The receivers retain the announced position in either case. The unconditional overlap with the pure target is at least $a_MB_m(M)$ by linearity. Discarding the extra purifying registers gives the claimed bound for mixed targets too.

Tensor products preserve feasibility and $M_{m+n}\ge M_m M_n$. Thus $B_m(M_m)$ is supermultiplicative. It is positive by comparison with a maximally mixed reference. Fekete's lemma and Eq.~\eqref{eq:positions} give
\[
 E_\infty(c)=\inf_{m\ge1} -m^{-1}\log B_m(M_m).
\]
For any desired additive precision in this exponent one can fix a sufficiently large block, repeat its broadcast protocol independently and concatenate the position indices into one message. On the bounded remainder use a product state of positive overlap. The common source rate is then finite, but may depend on the precision. Indeed a separable state on total dimension $d^m$ admits at most $d^{2m}$ pure product terms by Carath\'eodory's theorem, and the position construction can use $O(mM_m)$ GHZ bits.

\paragraph{Reduction to a fixed pair.}
For $k\ge1$ and a faithful $\sigma\in\SEP_k$ define on $0\le t\le1$
\[
 f_{k,\sigma}(t)=-\frac{2}{k}\log\|\sigma^{t/2}\sqrt{\rho_k}\|_{2/(1+t)} .
\]
This is zero at $t=0$ and equals $(t/k)\widetilde D_{1/(1+t)}(\rho_k\Vert\sigma)$ for $t>0$. First we show
\begin{equation}
 E_\infty(c)=\inf_{k,\sigma}\ \max_{0\le t\le1}\{f_{k,\sigma}(t)-tc\}.
 \label{eq:pairmin}
\end{equation}
For $N$ repetitions of this pair consider the maximum of $\|\sqrt{\rho_k^{\otimes N}}\sqrt X\|_1^2$ over $0\le X\le2^{Nkc}\sigma^{\otimes N}$, $\tr X\le1$. Its exponent per original copy is the maximum in Eq.~\eqref{eq:pairmin} by Ref.~\cite[Theorem~5]{liyao}. The reference uses purified distance $\epsilon$. Since the target is normalized, the objective is $1-\epsilon^2$, within a factor two of $1-\epsilon$. Including $t=0$ does not change the supremum.

Rounding down the bit budget costs at most another factor two by scaling $X$. The rounded upper operator has trace at least one, so the missing trace can be filled with a multiple of the positive slack. This can only increase the objective by operator monotonicity of the square root on sandwiching by $\sqrt{\rho_k^{\otimes N}}$. The resulting state is feasible for $B_{Nk}(M_{Nk})$, giving the upper bound on $E_\infty(c)$.

Conversely take an optimal pair $(\tau,\xi)$ in $B_k(M_k)$. For $0<\eta<1$ let $\sigma_\eta=(1-\eta)\xi+\eta I/d^k$, with $d$ the receiver dimension per copy. Then $[(1-\eta)\tau]^{\otimes N}\le 2^{Nkc}\sigma_\eta^{\otimes N}$ and its squared fidelity is $[(1-\eta)B_k(M_k)]^N$. The fixed-pair exponent for this reference is at most $-k^{-1}\log[(1-\eta)B_k(M_k)]$. Let $\eta\downarrow0$ and take the infimum over $k$ to obtain Eq.~\eqref{eq:pairmin}.

\paragraph{Optimizing the reference before the order.}
Each $f_{k,\sigma}$ is continuous and concave. Indeed, on the strip $0\le\Re z\le1$ interpolate the matrices $\sigma^{[(1-z)t_0+zt_1]/2}\sqrt{\rho_k}$. Imaginary powers of $\sigma$ are unitary and the reciprocal Schatten index $(1+t)/2$ is affine. The Schatten interpolation inequality therefore gives log convexity of the norm.

To see the inequality directly, at an interior point $\theta$ take a norming dual matrix with singular values $s_j$ and fixed singular vectors. In the trace pairing use its adjoint with the positive singular values replaced by $s_j^{(1-t(z))/(1-t(\theta))}$, where $t(z)=(1-z)t_0+zt_1$. Leave zero singular values zero. The dual norm on each edge is one, including the operator norm at $t=1$. H\"older's inequality and the three-lines lemma give the claim. The case $t_0=t_1$ is immediate.

The uniform closure of the functions $f_{k,\sigma}$ is convex. Tensor products take their block-length weighted average, and repeating the factors in different proportions approximates every weight. Passing to this closure changes neither infimum since evaluation and maximization on a compact interval are continuous in the uniform norm. Sion's minimax theorem~\cite{sion}, with the interval on the maximizing side, now gives
\[
 E_\infty(c)=\max_{0\le t\le1}\left\{\inf_{k,\sigma}f_{k,\sigma}(t)-tc\right\}.
\]
At fixed $t>0$ faithful references suffice by approximation with white noise. The infimum is $t\widetilde E_{\rm R,1/(1+t)}^\infty(\rho)$ by subadditivity. The $t=0$ endpoint is approached since $0\le\inf f_{k,\sigma}(t)\le t\log d$ using the maximally mixed reference. This proves Eq.~\eqref{eq:allrates}.

\subsection{Strict positivity below threshold}\label{sec:positive}
The key step is to turn a bound on a receiver state into a bound on a product expansion of its purification. We first prove an overlap estimate for such expansions and then obtain the required expansion from Eq.~\eqref{eq:dom}.

In this subsection $E_{\rm R}$ denotes the minimum relative entropy to fully separable states on the specified laboratories for a single block. For a vector $v$, let $\|v\|_\pi$ be the minimum sum of coefficient moduli in an expansion into unit product vectors. Each factor includes all copies at one laboratory.

\paragraph{A pure-state estimate.}
For any fixed multipartite unit vector $\ket\varphi$ and $r<\ER(\varphi)$ we claim, uniformly in $v$,
\begin{equation}
 \|v\|_2\le1,\quad \|v\|_\pi^2\le 2^{mr}
 \quad\Longrightarrow\quad |\langle\varphi^{\otimes m}|v\rangle|^2\le 2^{-\Omega(m)} .
 \label{eq:purefilter}
\end{equation}
For a unit vector $w$, Cauchy--Schwarz applied to a product expansion gives $\prj w\le\|w\|_\pi^2\gamma$ for some fully separable state $\gamma$, by weighting the terms proportionally to their coefficient moduli. Hence $E_{\rm R}(w)\le\log\|w\|_\pi^2$ by operator monotonicity of the logarithm, using faithful approximations if necessary.

Let $D$ be the joint dimension of one copy, $P=\prj\varphi$ and $0<q<1$. The matrix-unit expansion of $P$ in a product basis has sum of absolute coefficients at most $D$. Each term is a product of contractions. The filter $H=(1-q)I+qP$ thus satisfies $\|H^{\otimes m}v\|_\pi\le [1+q(D-1)]^m\|v\|_\pi$, even for vectors entangled across copies inside each laboratory. This filter is used only in the proof. Write $f=|\langle\varphi^{\otimes m}|v\rangle|^2>0$, $x=-(\log f)/m$, $Z=\|H^{\otimes m}v\|_2^2\ge f$ and $w=H^{\otimes m}v/\sqrt Z$. Then
\[
 \frac{E_{\rm R}(w)}m\le r+x+2\log[1+q(D-1)].
\]
If $N$ counts rejections on measuring $\{P,I-P\}$ on each copy of $w$, the filter weights cancel in $\EE_w(1-q)^{-2N}=\|v\|_2^2/Z\le1/f$. Hence the mean rejection probability is at most $x/b_q$ for $b_q=-2\log(1-q)$.

For clarity, a continuity estimate with a dimension factor for just one copy suffices. Two states agreeing on the other copies and at trace distance $u$ have $E_{\rm R}$ values differing by at most
\[
 g_D(u)=2u\log D+(1+u)h_2(u/(1+u)).
\]
Indeed the normalized positive and negative parts of their difference also agree on the remaining copies. Each has $E_{\rm R}$ between the value on that common marginal and that value plus $2\log D$, by discarding the copy or appending the maximally mixed product reference and using the entropy triangle inequality. Mixing each original state with the opposite part in proportions $1:u$ produces the same state. Convexity and the bound on the entropy of mixing give the displayed modulus. Explicitly, the average $E_{\rm R}$ exceeds that of the mixture by at most the mixing entropy, by evaluating the components against an optimal reference for the mixture.

Replace one copy at a time by $P$ independently of the others. If its rejection probability is $e$, projecting and normalizing costs at most $\sqrt e$ in trace distance. The remaining marginal changes by at most $e$ since its original value is the unconditioned mixture. The replacement therefore costs at most $\min(1,2\sqrt e)$, including $e=1$. Earlier replacements do not change later rejection probabilities. Concavity and monotonicity of $g_D$ give
\[
 \ER(\varphi)\le\frac{E_{\rm R}(\varphi^{\otimes m})}m
 \le r+x+2\log[1+q(D-1)]+g_D\left(\min\{1,2\sqrt{x/b_q}\}\right).
\]
Fix $q$ small enough that the logarithmic correction is less than half the gap. Then $x$ is bounded away from zero, proving Eq.~\eqref{eq:purefilter}.

\paragraph{Lifting the receiver bound.}
Purify $\rho$ to $\ket\varphi_{\Rec D'}$ with an extra laboratory of dimension at least $d$. Set $s=S(\rho)$. Every fully separable $\gamma$ satisfies $\gamma\le\gamma_{\Rec}\otimes I_{D'}$. Taking logarithms on blocks gives $\ER(\varphi)\ge s+\ER(\rho)$. Fix $\delta>0$ such that $r=s+c+\delta<s+\ER(\rho)$.

For any pair in Eq.~\eqref{eq:envelope} at $M=M_m$, take a purification $w$ of $\tau$ attaining the squared overlap $F(\rho_m,\tau)$ with $\varphi^{\otimes m}$. On the purifying laboratory keep the eigenvalues of $\varphi_{D'}^{\otimes m}$ at least $2^{-m(s+\delta)}$. The corresponding projector $Q$ has rank $d_Q\le2^{m(s+\delta)}$. The target weight outside it is exponentially small by concentration of the finite spectral law. Put $v=(I\otimes Q)w$. Thus
\[
 \sqrt{F(\rho_m,\tau)}\le|\langle\varphi^{\otimes m}|v\rangle|+2^{-\Omega(m)}.
\]
Write $\xi=XX^\dagger$ with columns $\sqrt{p_j}u_j$ for normalized product vectors $u_j$. Regard $v$ as a coefficient matrix $V$ with $d_Q$ columns in a basis of the retained subspace. Then $VV^\dagger\le\tau\le M_mXX^\dagger$. With the Moore--Penrose inverse, $Y=X^+V$ gives $V=XY$ and $YY^\dagger\le M_m I$. Expanding by rows $Y_j$ yields
\[
 \|v\|_\pi^2\le\left(\sum_j\sqrt{p_j}\|Y_j\|_2\right)^2
 \le\tr Y^\dagger Y\le d_Q M_m\le 2^{mr}.
\]
Equation~\eqref{eq:purefilter} proves exponential decay uniformly over all candidates. Above threshold the construction of Sec.~\ref{sec:embed} gives exponent zero. At equality the same follows by continuity since Eq.~\eqref{eq:allrates} is a supremum of affine functions with slopes in $[-1,0]$.

\subsection{Embedding the target in a separable average}\label{sec:embed}
Fix a fully separable state $\sigma$ on the receivers with $\op{supp}\rho\subseteq\op{supp}\sigma$. Work on the support of $\sigma$. For $b>0$ define
\begin{equation}
 \omega_b=\sigma+(\sigma-\rho)/b,\qquad
 C_b=D(\rho\Vert\sigma)+bD(\omega_b\Vert\sigma).
 \label{eq:quantumbalance}
\end{equation}
Assume $\omega_b$ is positive definite on this support, as holds for sufficiently large $b$. Then $\rho+b\omega_b=(1+b)\sigma$ and
\[
 C_b=(1+b)S(\sigma)-S(\rho)-bS(\omega_b).
\]
Here $S$ is the von Neumann entropy. The second term in \eqref{eq:quantumbalance} is the cost of making the unused positions compensate for the selected ones. The state $\omega_b$ may be entangled. It appears only in a comparison of purifications.

\begin{prop}[Communication cost of selecting positions]\label{pr:qcover}
Let $\Psi_{\Rec C}$ be pure with receiver marginal $\rho$. Fix a fully separable $\sigma$ whose support contains that of $\rho$. Choose $b>0$ such that $\omega_b=\sigma+(\sigma-\rho)/b$ is positive definite on the support of $\sigma$. Charlie holds a purification of $\sigma^{\otimes N}$, with $N=\lceil(1+b)m\rceil$.

Charlie applies an instrument and broadcasts an index into a predetermined list of ordered selections of $m$ distinct positions. All receivers keep the indicated positions and discard the rest. Optimizing over instruments and lists, the infimum rate in bits per target copy for faithful asymptotic preparation of $\Psi^{\otimes m}$ is
\[
 C_b=D(\rho\Vert\sigma)+bD(\omega_b\Vert\sigma).
\]

Every $c>C_b$ permits exponentially small infidelity. Starting from a common GHZ source instead, the same guarantee holds if $R>(1+b)S(\sigma)$. This last supply condition is sufficient.
\end{prop}

The receivers need to know which positions to keep. As in convex splitting~\cite{split}, the target occupies part of a larger system. We identify that part by a binary mask and average over a list of masks. Adjusting the blank state keeps the mean at each position equal to $\sigma$. Quantum soft covering~\cite{cg} then controls the error for the whole list. Section~\ref{app:cover} proves the estimate, constructs a purification of the reference from GHZ states and derives the converse for selection from the exact reference.
\begin{proof}[Completion of Theorem~\ref{th:general}]
Suppose $c>E_{\mathrm{R}}^{\infty}(\rho)$. Choose a finite block length $\ell$ and a separable $\sigma$ across $A_1^\ell:\cdots:A_n^\ell$ with $D(\rho^{\otimes \ell}\Vert\sigma)<\ell c$. Apply \eqref{eq:quantumbalance} to this block. On the support of $\sigma$ the relative entropy is smooth in its first argument near $\sigma$ and its linear term vanishes along traceless perturbations. Hence $D(\omega_b\Vert\sigma)=O(b^{-2})$ for fixed $\ell,\sigma$. Choose a finite $b$ with $C_b<\ell c$. Proposition~\ref{pr:qcover} applies at a block rate strictly between $C_b$ and $\ell c$ and any block supply above $(1+b)S(\sigma)$.

Apply the proposition once with $\lceil m/\ell\rceil$ target blocks. A single list index specifies the positions of all retained blocks. Discard excess targets. Both rounded budgets fit for large $m$ by strict slack, with a finite GHZ rate per target. The exponential error bound survives since $\ell$ is fixed.

By Eq.~\eqref{eq:steintest}, protocol inclusion and this construction, respectively, $\ER(\rho)\le c_{\mathrm{int}}\le c_{\mathrm{bc}}\le\ER(\rho)$.

\end{proof}
\paragraph{Parallel reports to Charlie.}
The sufficient supply in Proposition~\ref{pr:qcover} uses an empirical mixture of $K_m$ pure product vectors with equal weights. Thus the cyclic weight adjustment of Sec.~\ref{sec:general} is unnecessary. Label the vectors by $j=0,\ldots,K_m-1$ and write their local factors as $\ket{v_{i,j}}$. Each receiver prepares its factor coherently and measures its label in the Fourier basis without waiting for any other outcome. For outcomes $t_1,\ldots,t_n$ the normalized state is
\[
 K_m^{-1/2}\sum_{j=0}^{K_m-1}
 e^{2\pi i j(t_1+\cdots+t_n)/K_m}\ket j_{X_0}
 \bigotimes_{i=1}^n\ket{v_{i,j}},
\]
with the sign fixed by the Fourier convention. Each receiver reports at most $\lfloor mR\rfloor$ bits directly to Charlie. Only their sum modulo $K_m$ enters his diagonal correction. He then aligns purifications and broadcasts one index. All remaining operations are local. This proves the two-round assertion without receiver-to-receiver messages or shared randomness beyond the GHZ input.

\paragraph{A computable sufficient budget for a given reference.}
Put $\tau=\rho^{\otimes\ell}$, take any separable $\sigma$ of finite divergence from the target in the sense $D(\tau\Vert\sigma)<\infty$, and work on its support. Define
\[
 c_\ell=D(\tau\Vert\sigma)/\ell,\quad
 \lambda=\|\sigma^{-1/2}\tau\sigma^{-1/2}\|_\infty,\qquad
 V=\tr[(\tau-\sigma)^2\sigma^{-1}].
\]
Given $c>c_\ell$, a sufficient choice is
\begin{equation}
 b>\max\left\{\lambda-1,\frac{V}{\ell(c-c_\ell)\ln2}\right\},
 \qquad R>\frac{(1+b)S(\sigma)}{\ell}.
 \label{eq:budget}
\end{equation}
The first inequality on $b$ ensures strict positivity of the blank. For any state $\omega$ on this support, diagonalize $\omega$ and $\sigma$ in bases $\ket i$ and $\ket{j'}$ with eigenvalues $a_i$ and $s_j$, respectively. Apply Jensen's inequality to $\log(a_i/s_j)$ with probabilities $a_i|\langle i|j'\rangle|^2$, omitting zero weights. This gives
\[
 D(\omega\Vert\sigma)\le\log\tr(\omega^2\sigma^{-1}).
\]
For $\omega=\omega_b$ the trace on the right is $1+V/b^2$ because the two linear terms have zero trace. Hence $C_b/\ell\le c_\ell+V/(\ell b\ln2)<c$, and Proposition~\ref{pr:qcover} proves Eq.~\eqref{eq:budget}. This estimate requires no commutativity. Direct evaluation of $C_b$ can give a tighter sufficient budget. For the symmetric $W$ state, use the phase-averaged reference of Sec.~\ref{app:many} at $y=1/3$. Its three eigenvalues are $(4,4,1)/9$, and $\tau$ has eigenvalues $(1,2,0)/3$ in the same basis. Substitution in Eq.~\eqref{eq:quantumbalance} gives $C_4=0.29601557\ldots$.

At fixed $\ell,\sigma$ the sufficient supply scales at most as $O_{\ell,\sigma}(1/\delta)$ for $\delta=c-c_\ell\downarrow0$. If a fixed block attains $\ER(\rho)$, this is an inverse-gap estimate at the true threshold. In general $\ell$, $\lambda$ and $V$ may all depend on the desired accuracy.

\paragraph{Bounding the value of interaction at fixed supply.}
Define $c_\nu(R)$ as in Sec.~\ref{sec:general} with $R$ fixed, taking the infimum of the empty set to be infinite. Choose any block reference as in Eq.~\eqref{eq:budget} with $S(\sigma)>0$, and put $b_R=\ell R/S(\sigma)-1$. For $b_R>\lambda-1$,
\begin{equation}
 \ER(\rho)\le c_{\mathrm{int}}(R)\le c_{\mathrm{bc}}(R)
 \le \frac{C_{b_R}}{\ell}
 \le c_\ell+\frac{V S(\sigma)}{\ell(\ell R-S(\sigma))\ln 2} .
 \label{eq:fixed}
\end{equation}
Indeed, use any $\lambda-1<b<b_R$ to leave strict supply slack, then take $b\uparrow b_R$ by continuity after bounding the infimum. The last inequality follows from the estimate preceding Eq.~\eqref{eq:fixed}. If $c_\ell=\ER(\rho)$, this gives an explicit $O(1/R)$ bound on the saving from interaction. Otherwise the residual reference error $c_\ell-\ER(\rho)$ remains.

A lower bound that avoids evaluating the regularization is also useful. For example, fix a receiver cut and a positive semidefinite operator $B$ with $\|B^{T_{\rm cut}}\|_\infty\le1$, where the transpose acts on one side of the cut. Assume the support of $B$ contains that of $\rho$. Then $\tr(\rho\log B)\le\ER(\rho)$. Indeed every $\xi\in\SEP_m$ stays positive with unit trace under this partial transpose across all copies. Hence $\tr(B^{\otimes m}\xi)\le1$ by multiplicativity of the operator norm. With $\log B$ restricted to its support, measuring in the eigenbasis of $B^{\otimes m}$ and applying the classical relative entropy variational bound gives $D(\rho^{\otimes m}\Vert\xi)\ge m\tr(\rho\log B)$. Thus any such $B$ and any admissible $\sigma$ give a finite calculation bounding the possible saving.

For $W$, Theorem~\ref{th:many} supplies the exact lower bound $A(1/3)=0.25162916\ldots$. With the one-copy reference above, $\lambda=3/2$ and $S(\sigma)=1.392147\ldots$. At $R=7$, $b_R=4.02820\ldots$ gives $C_{b_R}=0.29570811\ldots$ by Eq.~\eqref{eq:quantumbalance}. The upper bounds for $R=3,5,10$ are respectively $0.40539,0.31984,0.28047$ bits per copy, rounded upward.

For the shared-label family in Proposition~\ref{pr:joint}, the proof uses just one broadcast for every $R>H(p)$ and $c>H(J|C)_\omega$. Thus $c_{\mathrm{int}}(R)=c_{\mathrm{bc}}(R)=H(J|C)_\omega$ throughout this open supply range.

\subsection{Joint rates for a coherent shared label}\label{sec:joint}
Let $J$ have distribution $p$ on $d$ labels, and let $\ket{u_j}_C$ be normalized but not necessarily orthogonal. Define
\[
 \ket{\Psi}_{\Rec C}=\sum_{j=0}^{d-1}\sqrt{p_j}
 \bigotimes_{i=1}^n\ket j_{A_i}\otimes\ket{u_j}_C,\quad
 \omega_{JC}=\sum_jp_j\prj j_J\otimes\prj{u_j}_C,\quad
 \Delta_{\Rec}=\sum_jp_j\bigotimes_{i=1}^n\prj j_{A_i}.
\]
The state $\omega_{JC}$ describes a hypothetical label measurement. No receiver performs it in the protocol. Write $S(\tau)=-\tr(\tau\log\tau)$ and $H(p)=-\sum_jp_j\log p_j$, omitting zero weights.

\begin{prop}[GHZ and communication rates for a coherent shared label]\label{pr:joint}
In the pure target, $n\ge2$ receivers coherently share a label $j$ with amplitude $\sqrt{p_j}$ and Charlie holds the corresponding normalized state $\ket{u_j}_C$. Let $\mathcal R(\Psi)$ be the pairs of common GHZ and outgoing bit rates $(R,c)$ for which the squared fidelity tends to one. The interactive and broadcast regions have the same closure,
\begin{equation}
 \overline{\mathcal R(\Psi)}
 =\{(R,c): R\ge H(p),\quad c\ge H(J|C)_\omega\},
 \qquad H(J|C)_\omega=S(\omega_{JC})-S(\omega_C)=H(p)-S(\rho).
 \label{eq:joint}
\end{equation}
If both inequalities are strict, one broadcast achieves exponentially small infidelity. Violating either forces fidelity to vanish even under interaction with the other resource unrestricted.
\end{prop}
The source must support the full label entropy. Charlie pays only for the uncertainty remaining given his quantum record. Orthogonal records reduce the communication threshold to zero, whereas identical records leave it at $H(p)$.

The receiver state is Schmidt correlated~\cite{mc}. The conditional entropy also appears in classical compression with quantum side information at the decoder~\cite{dw}. Here the sender retains the quantum record and the receivers must preserve coherence.

\begin{proof}
\emph{Converse.} The conditional states of $C$ are pure and $\omega_C=\Psi_C$, giving the entropy identity above. Tracing out a second receiver eliminates all off-diagonal label terms, so $S(\rho_{A_1})=H(p)$. This is where $n\ge2$ enters.

For any $\xi\in\SEP_m$, separability across the first receiver versus the rest implies $\xi\le\xi_{A_1^m}\otimes I$ by applying the bound on each product term. Operator monotonicity of the logarithm (with a positive identity regularization and a limit if singular) gives
\[
 D(\rho^{\otimes m}\Vert\xi)
 \ge m[H(p)-S(\rho)] + D(\rho_{A_1}^{\otimes m}\Vert\xi_{A_1^m}).
\]
The choice $\xi=\Delta^{\otimes m}$ attains the first term with the second zero. Theorem~\ref{th:general} therefore gives the communication bound. Across $A_1$ versus all remaining parties including Charlie, the target has Schmidt weights $p$. Every pure LOCC branch refined to include local discards has Schmidt rank at most $K_m$. Its squared overlap is bounded by the sum of the largest $K_m$ weights of $p^{\otimes m}$, by projection onto its local support. For $R<H(p)$ this sum vanishes. Indeed for $R<H(p)-\delta$ it is bounded by the atypical mass plus $2^{-m[H(p)-\delta-R]}$.

\emph{Simultaneous achievability.} Let $Z\ket j=e^{2\pi i j/d}\ket j$ on $A_1$. Uniformly averaging $Z^t\rho Z^{-t}$ over $t=0,\ldots,d-1$ gives $\Delta$. This ensemble has Holevo information $H(p)-S(\rho)$. For any $c$ strictly above this value, quantum soft covering~\cite[Proposition~3]{cg} gives a list of $M_m$ phase strings, with corresponding tensor products $U_s$ of powers of $Z$, such that
\[
 \left\|M_m^{-1}\sum_s U_s\rho^{\otimes m}U_s^\dagger-\Delta^{\otimes m}\right\|_1
 \le 2^{-\Omega(m)} .
\]
For $R>H(p)$ choose $0<\delta<R-H(p)$. Retain strings with $-\log p^{\otimes m}(j^m)\le m[H(p)+\delta]$. There are at most $K_m$ such strings for large $m$, and the excluded probability $\epsilon_m$ is exponentially small by concentration on the finite support. The normalized restriction $\widetilde\Delta_m$ of $\Delta^{\otimes m}$ is at trace distance $\epsilon_m$ from it and has a silent purification using these labels.

By the triangle inequality, $\widetilde\Delta_m$ is exponentially close to the phase average above. A purification of that average is
\[
 \ket{\Gamma}_{L\Rec^m C^m}=\frac1{\sqrt{M_m}}\sum_{s=1}^{M_m}\ket s_L\otimes
 (U_s\otimes I_{C^m})\ket{\Psi}^{\otimes m}.
\]
Charlie holds $L C^m$. By Uhlmann's theorem he can align the silent purification with $\ket{\Gamma}$ up to exponentially small infidelity, enlarging his local workspace if necessary. He reads $L$ and announces $s$. Receiver $A_1$ applies the inverse phase, since $U_s$ acts trivially on the other receivers. This channel sends $\ket{\Gamma}$ exactly to the target, so monotonicity preserves the fidelity bound. Taking the closure gives Eq.~\eqref{eq:joint}.
\end{proof}

The closure qualification matters even for the supply alone. Let $V_J=\operatorname{Var}[-\log p_J]>0$ and $R=H(p)$. For any $b_m\to\infty$ with $b_m=o(\sqrt m)$, the Schmidt bound gives
\[
 F_m(K_m,M)\le
 \Pr\{-\log p^{\otimes m}(J^m)\le \log K_m+b_m\}+2^{-b_m}
 =\tfrac12+o(1).
\]
Indeed, each string outside the event contributes at most $2^{-b_m}/K_m$ to the sum of the largest $K_m$ probabilities. The central limit theorem applies to the information of the independent labels $J^m$. Hence $\limsup_m F_m(K_m,M_m)\le1/2$ for arbitrary message budgets. For comparison, a uniform binary label admits the exact diagonal purification from one GHZ state per copy.

For two equally likely labels with record overlap $v=|\langle u_0|u_1\rangle|$, the spectrum of $\omega_C$ on its support is given by $(1\pm v)/2$ with any zero omitted. The supply threshold stays at one GHZ state while the outgoing threshold varies continuously as $1-h_2((1+v)/2)$. Thus the phase correction becomes more costly as Charlie's record becomes less distinguishable.

For this family, Eq.~\eqref{eq:hybridlabel} below also quantifies the value of shared labels in a network with independent groups.

\paragraph{A strict improvement with two copies.}
Consider a purification of the normalized antisymmetric projector on two $D$-dimensional systems, $D>2$. We recall the symmetry argument of Vollbrecht and Werner~\cite{vw}. A product state has antisymmetric probability at most $1/2$, attained by orthogonal vectors. Measuring the projector gives a relative entropy lower bound of one bit. Averaging an orthogonal product over $U\otimes U$ gives a separable state uniform in each symmetry sector and attains the bound.

On two copies take a maximally entangled pair between the copies inside each laboratory, in product across laboratories. For the two interlaboratory swaps $S_1,S_2$, one has $\langle S_i\rangle=1/D$ and $\langle S_1S_2\rangle=1$. The probability of two antisymmetric outcomes is $(1-1/D)/2$. Independently twirling each copy gives a separable reference uniform on that sector. Thus
\[
 E_{\mathrm{R}}^\infty(\rho)\le \tfrac12\log[2D/(D-1)]<1=E_{\mathrm{R}}(\rho).
\]
The same example shows why we need a block analysis of the silent fidelity. Measuring the antisymmetric projector bounds the one-copy fidelity by $1/2$, attained after twirling. The twirled two-copy reference gives $F_2(\infty,1)\ge(1-1/D)/2>F_1(\infty,1)^2$.

\section{Covering a separable reference}\label{app:cover}
\begin{figure*}[htbp]\centering
\begin{tikzpicture}[x=1mm,y=1mm,text=ink,font=\small\sffamily,align=center,
 down/.style={-{Stealth[length=1.7mm]},ink!70,thick}]
\draw[ink!25] (42,14)--(42,61);
\node[font=\bfseries\sffamily\small] at (0,59) {Any interactive protocol};
\node[font=\bfseries\sffamily\small] at (84,59) {One broadcast};
\node at (0,49) {Guess one of $M_m$ transcripts [Eq.~\eqref{eq:dom}]\\[2pt]
$\tau\le M_m\xi,\quad \xi\in\SEP_m$};
\node at (84,49) {Choose a separable block reference $\sigma$\\[2pt]
$\rho^{\otimes\ell}+b\omega_b=(1+b)\sigma$};
\draw[down] (0,42)--(0,37);
\draw[down] (84,42)--(84,37);
\node at (0,29.5) {Test against separable states [Eq.~\eqref{eq:steintest}]\\[2pt]
$\sqrt{F_m}\le 2^{-m(a-c)/2}+\sqrt{\epsilon_m}$\\[2pt]
$c<a<\ER(\rho),\quad \epsilon_m\to0$};
\node at (84,29.5) {Select marked blocks (Proposition~\ref{pr:qcover})\\[2pt]
$C_b/\ell= D(\rho^{\otimes\ell}\Vert\sigma)/\ell+O(1/b)$\\[2pt]
$C_b/\ell<c,\quad 1-F\le2^{-\Omega(m)}$};
\draw[down] (0,20)--(0,15)--(27,15)--(27,10);
\draw[down] (84,20)--(84,15)--(57,15)--(57,10);
\node[minimum width=94mm,minimum height=11mm,font=\normalsize] at (42,4)
{$\ER(\rho)\le c_{\mathrm{int}}\le c_{\mathrm{bc}}\le\ER(\rho)$};
\end{tikzpicture}
\caption{A common GHZ source with adjustable supply gives matching bounds. Left, the test accepts $\rho^{\otimes m}$ with probability $1-\epsilon_m$ and any separable state with probability at most $2^{-ma}$. Right, for $c>\ER(\rho)$ choose $\ell$ and $\sigma$ first, then increase $b$ at fixed $\ell$. A finite GHZ rate suffices for each such choice.}
\label{fig:costproof}
\end{figure*}
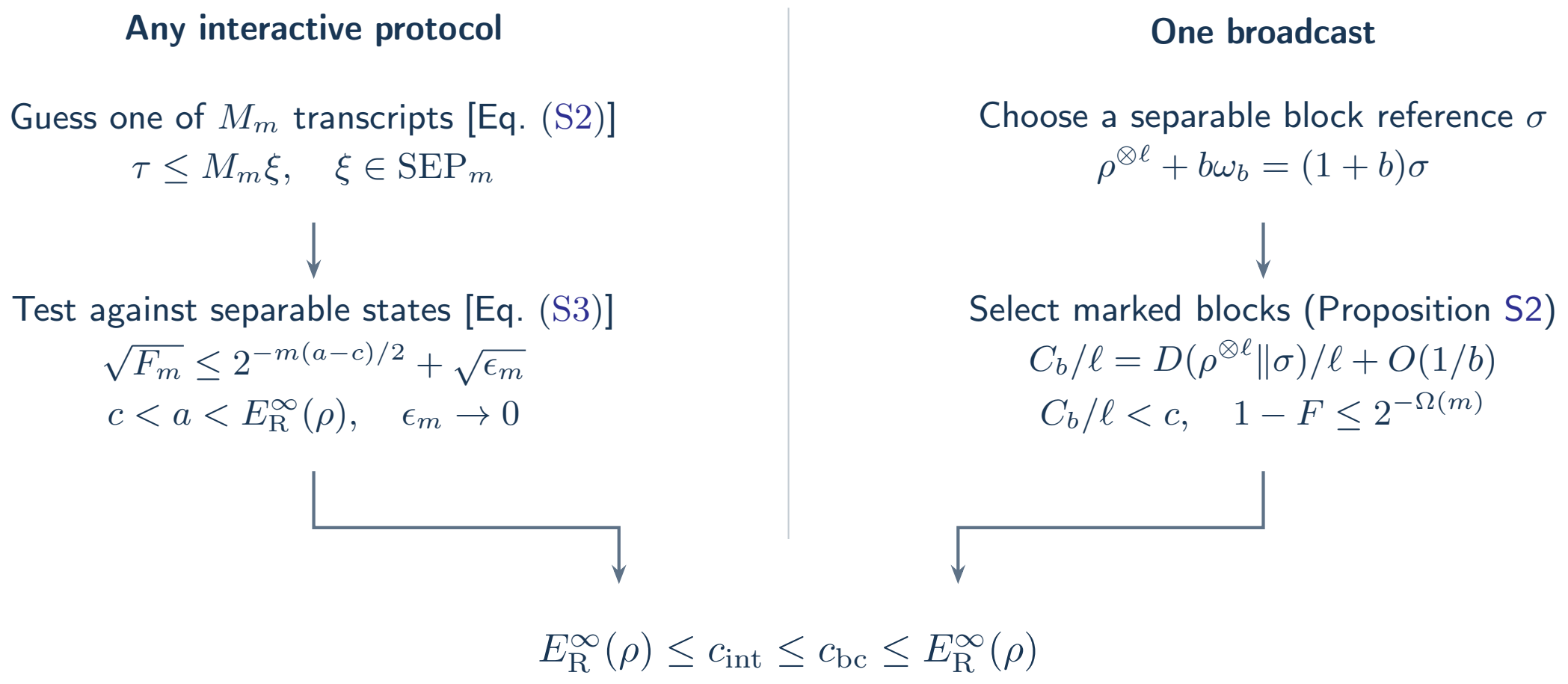

The right side of Fig.~\ref{fig:costproof} uses a list of subsets of the receiver registers. We first bound the number of indices needed to select from the exact reference. We then construct a list at every strictly higher rate and account for the GHZ states needed to prepare the reference.
\begin{proof}[Proof of Proposition~\ref{pr:qcover}]
\emph{Necessity for the specified pool.}
Here a position consists of one register at each receiver. Let $J$ denote the announced index, with probabilities $p_j$ and conditional receiver states $\zeta_j$ before selection. Since Charlie acts locally, $\sum_j p_j\zeta_j=\sigma^{\otimes N}$. After reordering each branch to place its selected positions first, average the reordered states and denote the two marginals by $Y$ and $T$. The entropy bound for a mixture, subadditivity and concavity give
\[
 NS(\sigma)\le H(J)+\sum_j p_j S(\zeta_j)
 \le \log M+S(Y)+S(T).
\]
Reliability gives $\|Y-\rho^{\otimes m}\|_1=o(1)$, so $S(Y)\le mS(\rho)+o(m)$ by entropy continuity. The sum of the one-position marginals is unchanged by any branch permutation. If bars denote one-position averages, $m\bar Y+(N-m)\bar T=N\sigma$. Thus $\bar T\to\omega_b$ and $S(T)\le(N-m)S(\bar T)=bmS(\omega_b)+o(m)$. Rearranging gives the claimed lower bound.

\emph{Choosing the subsets.}
Mark each position independently with probability $\theta$ slightly above $1/(1+b)$. Associate $\rho$ to a mark and $\omega=(\sigma-\theta\rho)/(1-\theta)$ to a blank. The mean state is $\sigma$. By strict positivity and continuity we may choose $\theta$ so that $\omega$ is a state and the Holevo information of this binary ensemble satisfies
\[
 (1+b)\chi=(1+b)\big[S(\sigma)-\theta S(\rho)-(1-\theta)S(\omega)\big]<c.
\]
Draw $M_m$ independent masks. For mask $j$ let $\Omega_j$ be the product of the associated marked and blank states. Since $(\log M_m)/N$ exceeds $\chi$ by a fixed margin, quantum soft covering~\cite[Proposition~3]{cg} gives
\begin{equation}
 \mathbb E\left\|\frac1{M_m}\sum_j\Omega_j-\sigma^{\otimes N}\right\|_1
       \le 2^{-\Omega(m)} ,
 \label{eq:qsoft}
\end{equation}
where we use the trace norm, twice the trace distance in Ref.~\cite{cg}. We give a direct proof of this estimate below.

A binomial tail bound makes the expected fraction of masks with fewer than $m$ marks exponentially small. Replace every such mask by the all-marked mask. This changes the list average in trace norm by at most twice the deficient fraction. Taking the expectation of the sum of the two errors gives a deterministic repaired list whose average $\widehat\Omega$ is exponentially close to $\sigma^{\otimes N}$. Each index now specifies the first $m$ marked positions. Charlie can merge indices that select the same subset after his local processing.

\emph{Recovering the pure output.}
Purify $\widehat\Omega$ by putting the coherent list index at Charlie, the target purification on every mark, and any purification on every blank. If Charlie reads this index and the parties retain the first $m$ marks, every branch gives exactly $\Psi^{\otimes m}$. From the actual purification of $\sigma^{\otimes N}$ Charlie can reach a purification with squared overlap $F(\sigma^{\otimes N},\widehat\Omega)$ with the ideal one by a local isometry. Applying the same readout and selection cannot decrease fidelity. The estimate $\sqrt F\ge1-\|\sigma^{\otimes N}-\widehat\Omega\|_1/2$ proves the error claim for the given reference.

\emph{GHZ cost of the reference.}
Write $\sigma^{\otimes N}$ as an ensemble of pure products across $A_1^N:\cdots:A_n^N$ and let $\xi$ be the empirical mixture of $K_m$ independent draws. Let $\Pi$ project onto the entropy-typical subspace of $\sigma^{\otimes N}$ with rank $r\le2^{N(S(\sigma)+\delta)}$ and omitted mass $e=2^{-\Omega(N)}$ at fixed $\delta>0$. Independence gives
\[
 \mathbb E\|\xi-\sigma^{\otimes N}\|_2^2
 =\big(1-\tr[(\sigma^{\otimes N})^2]\big)/K_m.
\]
On the compressed subspace the trace norm is at most $\sqrt r$ times the Hilbert--Schmidt norm. The gentle measurement bound on both states, with $\mathbb E\tr[(I-\Pi)\xi]=e$, therefore gives
\[
 \mathbb E\|\xi-\sigma^{\otimes N}\|_1\le \sqrt{r/K_m}+4\sqrt e .
\]
Choose $\delta$ small enough to make this exponentially small. The projection is used only in the estimate. The actual mixture consists of unprojected product vectors, so its purification can be prepared silently. Replace the exact marginal by such a mixture in the preceding alignment argument.
\end{proof}
\paragraph{A trace-norm estimate for the random list.}
We prove Eq.~\eqref{eq:qsoft} by cutting off the spectra of two different states. Let $X$ be a random density operator from a finite ensemble, $\Sigma=\mathbb E X$, and $\overline X$ the mean of $M$ independent draws. For $\lambda,\mu>0$, $0<s<1$ and $t>0$ we will use
\[
 \mathbb E\|\overline X-\Sigma\|_1
 \le \sqrt{\frac{\mu}{M\lambda}}
 +2\sqrt{\lambda^s\tr\Sigma^{1-s}}
 +2\mu^{-t}\mathbb E\tr X^{1+t}.
\]
Let $P$ project onto the eigenvalues of $\Sigma$ at least $\lambda$. For each draw let $Y$ be the part of $X$ with eigenvalues at most $\mu$. Then $\tr P\le1/\lambda$ and $\tr Y^2\le\mu$. Independence cancels the cross terms in the variance, so
\[
 \mathbb E\|\overline Y-\mathbb E Y\|_2^2
 =\frac{\mathbb E\tr Y^2-\tr[(\mathbb E Y)^2]}{M}
 \le\frac{\mu}{M}.
\]
Multiplying the deviation on the left by $P$ and applying the Schatten Cauchy--Schwarz inequality gives the first term.

The residual $X-PY=(I-P)X+P(X-Y)$ contributes once for the sample average and once for its expectation. Factor $X=\sqrt X\sqrt X$ to get $\|(I-P)X\|_1^2\le\tr[(I-P)X]$. Its expectation is bounded by $\tr[(I-P)\Sigma]\le\lambda^s\tr\Sigma^{1-s}$. For the other term, $\|P(X-Y)\|_1\le\tr(X-Y)\le\mu^{-t}\tr X^{1+t}$. These estimates and Jensen's inequality prove the bound. The two spectral cutoffs can use different eigenbases.

Take $X=\Omega_j$, $\Sigma=\sigma^{\otimes N}$ and $M=M_m$. Write $H=S(\sigma)$ and $h=\theta S(\rho)+(1-\theta)S(\omega)$, so $\chi=H-h$. Choose $\delta>0$ so that $(\log M_m)/N>\chi+3\delta$ for large $m$. With $\lambda=2^{-N(H+\delta)}$ and $\mu=2^{-N(h-\delta)}$ the first term is at most $2^{-N\delta/2}$. The remaining moments factor as
\begin{align*}
 \lambda^s\tr\Sigma^{1-s}
   &=\left[2^{-s(H+\delta)}\tr\sigma^{1-s}\right]^N,\\
 \mu^{-t}\mathbb E\tr X^{1+t}
   &=\left[2^{t(h-\delta)}\big(\theta\tr\rho^{1+t}
          +(1-\theta)\tr\omega^{1+t}\big)\right]^N.
\end{align*}
The base-two logarithm of each bracket vanishes at zero and has derivative $-\delta$ there. Fixing sufficiently small positive $s$ and $t$ makes both brackets strictly smaller than one. Since $N$ grows linearly with $m$, this proves Eq.~\eqref{eq:qsoft}.
\section{Communication cost for independent sources}\label{sec:network}
\subsection{Source connectivity and the proof of Theorem~\ref{th:network}}
For each nonempty receiver set $e$ in the source family, supply $\lfloor mR_e\rfloor$ independent qubit GHZ states shared by Charlie and the receivers in $e$. The rates form a finite vector that may depend on the desired communication rate. Define the cost as in Sec.~\ref{sec:general} with this new supply.

Join two receivers whenever they share a source. The resulting connected components form $\mathcal P$, and $\rho_G$ denotes the marginal on the laboratories in $G\in\mathcal P$. Two sources that meet only at Charlie can belong to different components. The proof uses this partition twice. Receivers can fuse labels inside each group for free, and conditioning on their reports preserves independence across groups in the silent simulation.

\paragraph{Fusion within groups.}
Within each group, start with one source. Add sources one at a time, each sharing a receiver with those already included, until the sources cover the group. At a shared receiver measure the parity of the old and new bits without reading either. Conditional on the result the old bit is still uniform in coherent superposition. That receiver announces the parity, sites flip the new bit accordingly and local controlled NOTs clear duplicates, including at Charlie. This uses only free messages. Repetition supplies any finite rate of common GHZ states within the group, with one copy of each used source per repetition.

For a block of $\ell$ copies choose fully separable $\sigma_G$ across the laboratories in each $G$ with finite divergence from $\rho_G^{\otimes\ell}$. Set $\sigma=\bigotimes_G\sigma_G$. Then
\begin{equation}
 D(\rho^{\otimes\ell}\Vert\sigma)=
 \ell\left[\sum_G S(\rho_G)-S(\rho)\right]
 +\sum_G D(\rho_G^{\otimes\ell}\Vert\sigma_G).
 \label{eq:productcost}
\end{equation}
Indeed the logarithm of a tensor product is the sum of its local logarithms on the support. Each group can silently prepare a purification of $\sigma_G^{\otimes N}$ using $O(N)$ common GHZ states for fixed $\ell$, by the product ensemble construction of Sec.~\ref{sec:general}. Charlie holds all purifying registers and may act on them jointly. Proposition~\ref{pr:qcover} therefore applies to the full product reference. Choose a common $\ell$ large enough to approach all finitely many regularized entanglement terms, then a fixed blank ratio $b$ and a list rate inside the strict slack. This attains every rate above Eq.~\eqref{eq:network} by one broadcast with exponentially small infidelity. Receiver exchanges during fusion are allowed here.

\paragraph{Conditioning on receiver histories.}
Guess the entire outgoing record as in Sec.~\ref{sec:general}. Index histories $t$ by that record and all receiver outcomes. For every true history of positive probability $p_t$, let $\Omega_t$ be its normalized output and $\tau_t$ its receiver marginal. Then
\begin{equation}
 p_t\tau_t\le M q_t\sigma_t,\qquad
 \sum_tq_t\le1,\qquad \sigma_t=\bigotimes_G\sigma_{tG},\quad
 \sigma_{tG}\in\SEP(A_i^m:i\in G).
 \label{eq:history}
\end{equation}
To see this, fix the guesses and the receiver outcomes, with local default operations for invalid histories. Write $\mathcal A_t$ for the resulting product of local receiver maps and $\xi$ for the input on all laboratories. Before checking the guess, the subnormalized marginal is $q_t\sigma_t=M^{-1}\mathcal A_t(\tr_{X_0}\xi)$, where $X_0$ collects Charlie's input registers. Its trace defines $q_t$. The initial receiver marginal consists of independent classical labels across sources, so conditioning on these fixed maps keeps a product across groups and separability within each. The traces sum to at most one because unused histories can be dropped.

At the fixed history Charlie's actual map is trace nonincreasing. Applying it before tracing out Charlie proves the inequality. Summing references over $t$ would in general lose their product form.

\paragraph{An exact bound without taking a limit.}
If the output is exactly the pure state $\Psi^{\otimes m}$, every branch of positive probability has that output. Hence $\tau_t=\rho_m=\rho^{\otimes m}$ on each such branch. Equation~\eqref{eq:history} then implies
\begin{align}
 \log M &\ge \sum_t p_t D(\rho_m\Vert\sigma_t) \nonumber\\
 &\ge m\left[\sum_G S(\rho_G)-S(\rho)\right]
       +\sum_G E_{\mathrm{R}}(\rho_G^{\otimes m}).
 \label{eq:exactnet}
\end{align}
Indeed $D(\rho_m\Vert\sigma_t)\le\log(Mq_t/p_t)$ by operator monotonicity of the logarithm, with a positive identity regularization before restricting to the support. Average and use $\sum_t p_t\log(q_t/p_t)\le\log\sum_{t:p_t>0}q_t\le0$. The second line follows by expanding the logarithm of the product reference as in Eq.~\eqref{eq:productcost}. Here $E_{\mathrm{R}}$ is the \emph{unregularized} minimum over fully separable states with copies grouped by laboratory.

\paragraph{Strong converse for a pure target.}
For an approximate output the marginals $\tau_t$ can vary with $t$. We construct a separate test for each history with a uniform bound on the probability of rejecting the target.

Let $k=|\mathcal P|$, $s_G=S(\rho_G)$, $e_G=\ER(\rho_G)$ and $s=S(\rho)$. Then Eq.~\eqref{eq:network} gives $c_{\mathcal P}=\sum_G(s_G+e_G)-s$. For $\limsup_m m^{-1}\log M<c_{\mathcal P}$ choose $\delta>0$ so the gap exceeds $(3k+1)\delta$. Within each group the fully separable sets on the grouped copies are convex and compact, contain the maximally mixed state and are stable under discarding copies, tensor products and simultaneous copy permutations. Thus Theorem 1 of Ref.~\cite{lami} applies within each group. We combine the group tests after fixing the history.

For $e_G>\delta$ choose effects $T_G$ with
\[
 \tr(T_G\rho_G^{\otimes m})=1-o(1),\qquad
 \sup_{\sigma_G\in\SEP(A_i^m:i\in G)}\tr T_G\sigma_G\le 2^{-m(e_G-\delta)}.
\] The fixed-error theorem gives this by diagonalization. For error $1/j$ with $j\ge2$, choose an increasing threshold $m_j$ beyond which the exponent is at least $e_G-\delta$ for every group. Use error $1/j$ for $m_j\le m<m_{j+1}$. For $e_G\le\delta$ set $T_G=\mathbb I$.

\paragraph{Removing large eigenvalues from each conditional reference.}
Let $\Pi_G$ project onto eigenvalues of $\rho_G^{\otimes m}$ between $2^{-m(s_G+\delta)}$ and $2^{-m(s_G-\delta)}$. Set $K_G=\Pi_G\sqrt{T_G}$ and $Y_{tG}=K_G\sigma_{tG}K_G^\dagger$. Its trace is at most $2^{-m(e_G-\delta)}$. Remove the spectral projector $H_{tG}$ of $Y_{tG}$ above $2^{-m(s_G+e_G-3\delta)}$. Then
\[
 \operatorname{rank}H_{tG}\le 2^{m(s_G-2\delta)},\qquad
 \tr(H_{tG}\rho_G^{\otimes m})\le 2^{-m\delta}.
\]
The second inequality uses $H_{tG}\le\Pi_G$. No commutation of the Stein test with the typical projector is assumed.

Put $L_t=\bigotimes_G(\mathbb I-H_{tG})K_G$. Write $L_t=D_{3k}\cdots D_1$ in application order, extending each factor by the identity outside its group. Within group $G$ the three positive contractions are $\sqrt{T_G}$, $\Pi_G$ and $\mathbb I-H_{tG}$. Define
\[
 u_m=\max_G\{1-\tr(T_G\rho_G^{\otimes m}),\ 1-\tr(\Pi_G\rho_G^{\otimes m}),\ 2^{-m\delta}\}.
\]
The number of groups is fixed, so $u_m\to0$. For every history and factor, $1-\tr(D_i^2\rho_m)\le u_m$. The gentle measurement bound gives $\|D_i\rho_m D_i-\rho_m\|_1\le2\sqrt{u_m}$ on the \emph{original} state. With $\mathcal D_i(X)=D_iXD_i$, telescope as
\[
 L_t\rho_m L_t^\dagger-\rho_m
 =\sum_{i=1}^{3k}(\mathcal D_{3k}\circ\cdots\circ\mathcal D_{i+1})(\mathcal D_i(\rho_m)-\rho_m),
\]
where the empty composition is the identity. Trace-norm contractivity gives $\sup_t\|L_t\rho_m L_t^\dagger-\rho_m\|_1\le6k\sqrt{u_m}$. This estimate requires neither commuting filters nor a union bound over histories.

\paragraph{Combining the groups.}
The global typical projector $\Pi$ for $\rho_m$ has rank at most $2^{m(s+\delta)}$ and target weight $1-o(1)$. The effect $Q_t=L_t^\dagger\Pi L_t$ therefore accepts $\rho_m$ with probability $1-o(1)$ uniformly, whereas
\[
 \tr Q_t\sigma_t\le\operatorname{rank}(\Pi)\prod_G\|(\mathbb I-H_{tG})Y_{tG}(\mathbb I-H_{tG})\|_\infty
 \le 2^{-m[c_{\mathcal P}-(3k+1)\delta]}.
\]
Let $F_t=F(\Omega_t,\Psi^{\otimes m})$. Tracing out Charlie, then measuring $Q_t$, bounds $\sqrt{F_t}$ by $\sqrt{\tr Q_t\tau_t}+\sqrt{1-\tr Q_t\rho_m}$. Write $\epsilon_m=\sup_{t:p_t>0}(1-\tr Q_t\rho_m)\le 1-\tr(\Pi\rho_m)+6k\sqrt{u_m}=o(1)$.

By Eq.~\eqref{eq:history} we have $\sum_t p_t\tr Q_t\tau_t\le M\sum_tq_t\tr Q_t\sigma_t$. The triangle inequality for the Euclidean norm with weights $p_t$ gives a contribution of at most $\sqrt{\epsilon_m}$ from the rejected target, independently of the number of histories. Purity gives $F=\sum_t p_t F_t$, so
\[
 \sqrt F\le o(1)+\sqrt{M2^{-m[c_{\mathcal P}-(3k+1)\delta]}}\longrightarrow0.
\]
The effects $Q_t$ enter the bound on the conditional fidelities. The protocol itself is independent of them. The final averaging step uses the linearity of squared fidelity with a pure target. In the common-source setting of Theorem~\ref{th:general}, convexity of the separable set lets us average the references before testing, even for a mixed target.

\subsection{A finite supply of additional common GHZ states}
Keep the group sources with adjustable finite rates. Add $L=\lfloor mT\rfloor$ independent qubit GHZ states shared by Charlie and \emph{all} receivers. Denote the infimum reliable outgoing rate by $c_\nu(T;\mathcal P)$, with $\nu\in\{\mathrm{int},\mathrm{bc}\}$. Write $k=|\mathcal P|$. For any pure target,
\begin{equation}
 c_\nu(T;\mathcal P)\ \ge\
 \max\{\ER(\rho),c_{\mathcal P}-(k-1)T\}.
 \label{eq:twocuts}
\end{equation}
Both bounds are strong converses. The first follows from the separability of the initial receiver marginal, as in Sec.~\ref{sec:general}. For the second, replace each additional GHZ state by one common bit per group prepared as above. Charlie measures the $k-1$ parities of the other group bits relative to the first and broadcasts them. Each group flips its bit if needed. Charlie clears duplicate qubits locally, leaving the first bit coherent. The new protocol uses at most $M2^{(k-1)L}$ outgoing records. Even a single original broadcast can now require two rounds. This is why the interactive converse in Theorem~\ref{th:network} is essential.

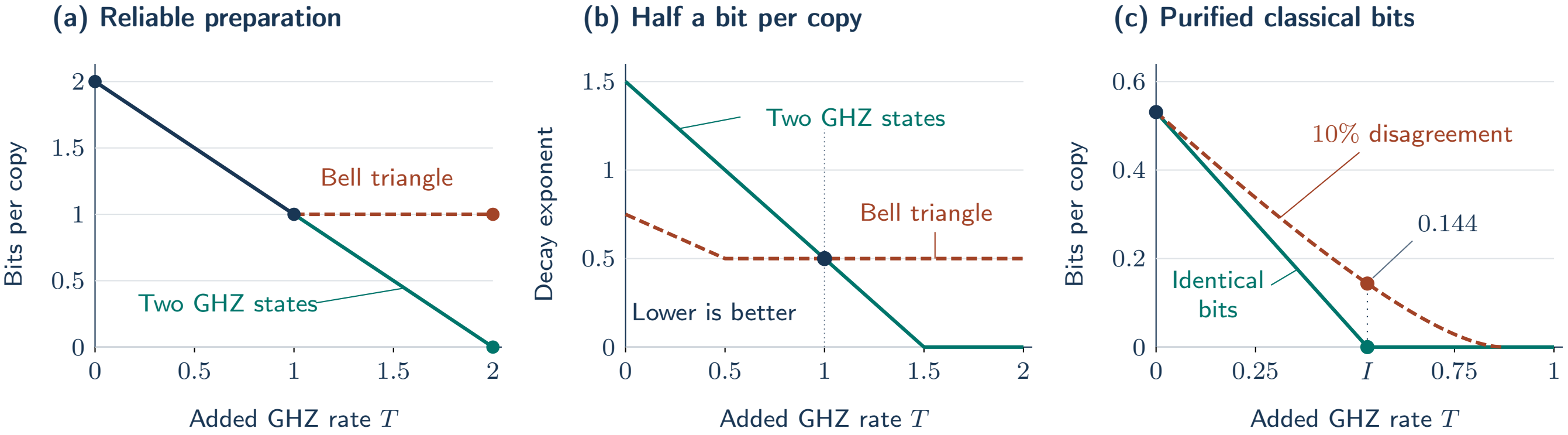
\begin{figure}[htbp]
\centering
\begin{tikzpicture}[x=1mm,y=1mm,font=\footnotesize\sffamily,text=ink,line join=round,
 exact/.style={teal,line width=1.15pt},alt/.style={rust,line width=1.15pt,dash pattern=on 3.4pt off 1.5pt}]
\foreach \u/\t in {0/{(a) Reliable preparation},60/{(b) Half a bit per copy},120/{(c) Purified classical bits}}{
\begin{scope}[xshift=\u mm]
\node[anchor=west,font=\bfseries\sffamily\small] at (-6,37) {\t};
\draw[ink] (0,32)--(0,0)--(46,0);
\node at (22.5,-8) {Added GHZ rate $T$};
\end{scope}}
\foreach \u in {0,60}{
\begin{scope}[xshift=\u mm]
\foreach \x/\v in {0/0,11.25/0.5,22.5/1,33.75/1.5,45/2}
 {\draw (\x,0)--++(0,-.6) node[below] {$\v$};}
\end{scope}}
\foreach \y/\v in {0/0,7.5/0.5,15/1,22.5/1.5,30/2}{
\draw[ink!14] (0,\y)--(45,\y);\node[left] at (0,\y) {$\v$};}
\node[rotate=90] at (-9,15) {Bits per copy};
\draw[ink,line width=1.2pt] (0,30)--(22.5,15);
\draw[exact] (22.5,15)--(45,0);
\draw[alt] (22.5,15)--(45,15);
\foreach \x/\y in {0/30,22.5/15}{\fill[ink] (\x,\y) circle (.75);}
\fill[teal] (45,0) circle (.75);
\fill[rust] (45,15) circle (.75);
\node[rust] at (33,19) {Bell triangle};
\node[teal] at (15,5) {Two GHZ states};
\draw[teal] (25,5)--(35,6.67);
\begin{scope}[xshift=60mm]
\foreach \y/\v in {0/0,10/0.5,20/1,30/1.5}{
\draw[ink!14] (0,\y)--(45,\y);\node[left] at (0,\y) {$\v$};}
\node[rotate=90] at (-9,15) {Decay exponent};
\draw[ink!65,densely dotted] (22.5,0)--(22.5,27);
\draw[exact] (0,30)--(33.75,0)--(45,0);
\draw[alt] (0,15)--(11.25,10)--(45,10);
\fill[ink] (22.5,10) circle (.85);
\node[teal,fill=white,inner sep=1pt] at (26,26) {Two GHZ states};
\draw[teal] (13,26)--(6,24.67);
\node[rust] at (34,15) {Bell triangle};
\draw[rust] (35,13)--(35,10);
\node[ink] at (10,4) {Lower is better};
\end{scope}
\begin{scope}[xshift=120mm]
\foreach \y/\v in {0/0,10/0.2,20/0.4,30/0.6}{
\draw[ink!14] (0,\y)--(45,\y);\node[left] at (0,\y) {$\v$};}
\node[rotate=90] at (-9,15) {Bits per copy};
\foreach \x/\v in {0/0,11.25/0.25,23.8952/{I},33.75/0.75,45/1}{\draw (\x,0)--++(0,-.6) node[below] {$\v$};}
\draw[exact] (0,26.55022)--(23.8952,0)--(45,0);
\draw[alt] (0.000000,26.550220)--%
(0.001127,26.549218)--%
(0.004509,26.546213)--%
(0.010145,26.541203)--%
(0.018036,26.534189)--%
(0.028182,26.525171)--%
(0.040585,26.514148)--%
(0.055246,26.501120)--%
(0.072164,26.486085)--%
(0.091343,26.469045)--%
(0.112783,26.449996)--%
(0.136486,26.428940)--%
(0.162454,26.405874)--%
(0.190688,26.380799)--%
(0.221192,26.353712)--%
(0.253967,26.324612)--%
(0.289016,26.293499)--%
(0.326342,26.260371)--%
(0.365947,26.225226)--%
(0.407835,26.188063)--%
(0.452009,26.148880)--%
(0.498473,26.107676)--%
(0.547230,26.064448)--%
(0.598284,26.019195)--%
(0.651639,25.971914)--%
(0.707300,25.922604)--%
(0.765270,25.871263)--%
(0.825555,25.817887)--%
(0.888160,25.762475)--%
(0.953089,25.705025)--%
(1.020348,25.645532)--%
(1.089943,25.583996)--%
(1.161878,25.520413)--%
(1.236160,25.454780)--%
(1.312796,25.387094)--%
(1.391791,25.317352)--%
(1.473152,25.245552)--%
(1.556885,25.171689)--%
(1.642999,25.095760)--%
(1.731500,25.017763)--%
(1.822396,24.937693)--%
(1.915694,24.855547)--%
(2.011403,24.771321)--%
(2.109531,24.685010)--%
(2.210086,24.596612)--%
(2.313077,24.506123)--%
(2.418513,24.413537)--%
(2.526404,24.318850)--%
(2.636760,24.222059)--%
(2.749589,24.123159)--%
(2.864903,24.022145)--%
(2.982712,23.919013)--%
(3.103026,23.813757)--%
(3.225858,23.706374)--%
(3.351217,23.596857)--%
(3.479116,23.485201)--%
(3.609568,23.371403)--%
(3.742584,23.255455)--%
(3.878177,23.137353)--%
(4.016361,23.017092)--%
(4.157149,22.894664)--%
(4.300554,22.770066)--%
(4.446592,22.643290)--%
(4.595276,22.514332)--%
(4.746622,22.383184)--%
(4.900646,22.249840)--%
(5.057363,22.114295)--%
(5.216789,21.976542)--%
(5.378942,21.836574)--%
(5.543838,21.694384)--%
(5.711496,21.549966)--%
(5.881934,21.403314)--%
(6.055170,21.254419)--%
(6.231224,21.103275)--%
(6.410116,20.949874)--%
(6.591866,20.794211)--%
(6.776494,20.636275)--%
(6.964024,20.476062)--%
(7.154476,20.313562)--%
(7.347874,20.148768)--%
(7.544241,19.981673)--%
(7.743601,19.812268)--%
(7.945980,19.640545)--%
(8.151403,19.466496)--%
(8.359896,19.290114)--%
(8.571486,19.111389)--%
(8.786202,18.930314)--%
(9.004072,18.746880)--%
(9.225126,18.561078)--%
(9.449395,18.372901)--%
(9.676910,18.182339)--%
(9.907704,17.989383)--%
(10.141810,17.794026)--%
(10.379264,17.596258)--%
(10.620102,17.396071)--%
(10.864359,17.193456)--%
(11.112075,16.988404)--%
(11.363289,16.780906)--%
(11.618042,16.570955)--%
(11.876376,16.358540)--%
(12.138335,16.143655)--%
(12.403964,15.926289)--%
(12.673311,15.706436)--%
(12.946423,15.484086)--%
(13.223352,15.259232)--%
(13.504149,15.031866)--%
(13.788869,14.801981)--%
(14.077569,14.569569)--%
(14.370307,14.334623)--%
(14.667143,14.097137)--%
(14.968141,13.857104)--%
(15.273368,13.614519)--%
(15.582891,13.369377)--%
(15.896783,13.121674)--%
(16.215117,12.871405)--%
(16.537974,12.618569)--%
(16.865433,12.363162)--%
(17.197580,12.105184)--%
(17.534505,11.844635)--%
(17.876301,11.581517)--%
(18.223066,11.315833)--%
(18.574903,11.047587)--%
(18.931922,10.776787)--%
(19.294235,10.503440)--%
(19.661963,10.227559)--%
(20.035234,9.949157)--%
(20.414181,9.668251)--%
(20.798945,9.384861)--%
(21.189678,9.099012)--%
(21.586540,8.810733)--%
(21.989699,8.520058)--%
(22.399336,8.227027)--%
(22.815646,7.931686)--%
(23.238834,7.634089)--%
(23.669122,7.334300)--%
(23.895198,7.177952)--%
(24.106749,7.032391)--%
(24.551970,6.728446)--%
(25.005063,6.422564)--%
(25.466330,6.114858)--%
(25.936096,5.805461)--%
(26.414720,5.494525)--%
(26.902592,5.182229)--%
(27.400143,4.868782)--%
(27.907849,4.554429)--%
(28.426241,4.239456)--%
(28.955909,3.924204)--%
(29.497522,3.609076)--%
(30.051834,3.294554)--%
(30.619712,2.981217)--%
(31.202151,2.669770)--%
(31.800320,2.361073)--%
(32.415596,2.056195)--%
(33.049635,1.756480)--%
(33.704466,1.463645)--%
(34.382625,1.179933)--%
(35.087383,0.908357)--%
(35.823117,0.653102)--%
(36.595984,0.420277)--%
(37.415308,0.219438)--%
(38.296928,0.067305)--%
(39.274226,0.000000);
\draw[ink,dotted] (23.8952,0)--(23.8952,7.17795);
\fill[teal] (23.8952,0) circle (.8);
\fill[rust] (23.8952,7.17795) circle (.8);
\fill[ink] (0,26.55022) circle (.8);
\node[rust] at (29,24) {$10\%$ disagreement};
\draw[rust] (23,22)--(14,14.6);
\draw[ink!70] (24.5,7.8)--(29,12);
\node at (33,14) {$0.144$};

\node[teal,align=center] at (7,6) {Identical\\bits};
\draw[teal] (13,7)--(16,8.78);
\end{scope}
\end{tikzpicture}
\caption{Savings from a common GHZ supply in addition to independent Bell links. (a) Each additional GHZ state saves one bit until the cost reaches its minimum. (b) At half a bit per copy, a smaller exponent means a higher asymptotic fidelity. The ordering reverses at $T=1$. (c) At $T=I(X:Y)\simeq0.531$, identical biased bits cost zero. Unbiased bits with $10\%$ disagreement cost $0.144$ bits per copy.}
\label{fig:savings}
\end{figure}
\paragraph{Stabilizer targets.}
For pure targets on $ABC$, replacing independent Bell links by a common source saves $I(A:B)_\rho-\ER(\rho)$ bits per copy. For stabilizer targets we can track this saving one GHZ state at a time.

Add $L=\lfloor mT\rfloor$ GHZ states to adjustable Bell links. Up to local unitaries a pure tripartite qubit stabilizer state factors into GHZ states, Bell pairs and local states~\cite{bfg}. Let $g,e$ count GHZ factors and $AB$ pairs per copy, respectively. Both protocols have rate
\begin{equation}
 c(T)=e+[g+e-T]_+,\qquad [t]_+=\max(t,0).
 \label{eq:hybrid}
\end{equation}
Each added GHZ state can supply a triple directly or replace the two bits for entanglement swapping by one phase bit. Charlie broadcasts all corrections together. The separable input marginal implies $c(T)\ge e$ by the converse of Theorem~\ref{th:general}. Simulating each extra GHZ state with one parity bit gives $c(T)+T\ge I(A:B)=g+2e$. At finite $m$ the exact bit cost is $me+[m(g+e)-L]_+$ (Proposition~\ref{pr:stabilizer}).

\begin{prop}[Exact substitution of GHZ states for bits]\label{pr:stabilizer}
Consider a pure tripartite qubit stabilizer target with $g$ GHZ factors and $e$ Bell pairs on $AB$ in its local normal form. Given independent Bell links $AC,BC$ in sufficient supply and a total of $L$ common qubit GHZ states, the minimum number of bits $\log M$ Charlie must send for $m$ exact copies is the same under interaction and one broadcast,
\[
 me+[m(g+e)-L]_+ .
\]
Each added GHZ state saves one bit until only $me$ bits remain. For $L=\lfloor mT\rfloor$ the common asymptotic threshold is $e+[g+e-T]_+$ bits per copy. Below it the fidelity tends to zero.
\end{prop}
\begin{proof}
By the tripartite stabilizer normal form~\cite{bfg}, local unitaries reduce the problem to separate factors. Pairs touching Charlie are supplied directly. Each GHZ factor contributes one to $I(A:B)$ and zero to $\ER$, while each $AB$ pair contributes two and one, respectively. The remaining local factors in $\rho_{AB}$ and the classical shared bits can be added or discarded by receiver LOCC, leaving $\ER=e$. Equation~\eqref{eq:twocuts} gives the asymptotic converses.

For an exact protocol we can argue at the given block length. The full receiver marginal of the input is separable, so Eq.~\eqref{eq:dom} implies $\log M\ge E_{\mathrm{R}}(\rho_{AB}^{\otimes m})=me$. Simulate the $L$ extra GHZ states at a cost of $L$ parity bits and apply Eq.~\eqref{eq:exactnet} to the two singleton groups. Then $\log M+L\ge m I(A:B)=m(g+2e)$. Taking the larger bound yields the claimed integer cost.

Without extra GHZ states each GHZ factor uses one parity bit and each $AB$ pair uses two bits by entanglement swapping at Charlie. Assign the $L$ states to distinct such factors until all have been covered. A GHZ factor is then available directly. For an $AB$ pair Charlie measures his GHZ qubit in the $X$ basis and sends its sign. Each assignment saves one bit. The measurements use disjoint systems, so Charlie can send all outcomes in one record. At most $m(g+e)$ Bell pairs on each link beyond those needed directly suffice. Taking $L=\lfloor mT\rfloor$ proves the rate formula.
\end{proof}

\paragraph{Equal costs, different fidelities.}
With Bell links alone, two GHZ states and the triangle each cost two bits per copy [Fig.~\ref{fig:savings}(a)]. Give Charlie only one bit per copy. For even $m$ the optimal squared fidelities are
\[
 F_{\mathrm{2GHZ}}=2^{-m},\qquad F_{\mathrm{triangle}}=2^{-m/2}.
\]
The budget covers $m$ of $2m$ parity corrections or $m/2$ of $m$ swaps. Preparing $\ket0$ at each site gives squared overlap $1/2$ per missing factor. The triangle has half as many missing factors and exponentially higher fidelity.

For any such stabilizer target, let $F$ denote the optimal squared fidelity under either protocol with $L=\lfloor mT\rfloor$ added GHZ states and $b=\lfloor mc\rfloor$ bits. Then
\begin{equation}
 \lim_{m\to\infty}\tfrac{-\log F}{m}
 =\max\{0,e-c,g+e-T-c,\tfrac{g+2e-T-c}{2}\}.
 \label{eq:lossmain}
\end{equation}
The slopes reflect the cost of one-bit corrections and two-bit swaps. The last term follows by retaining the probability of each matching GHZ label in a H\"older bound on the Bell overlap [Eqs.~\eqref{eq:hybridloss}--\eqref{eq:blockweight}].

For every integer budget $0\le b<m$, adding common GHZ states reverses the fidelity ordering [Fig.~\ref{fig:savings}(b)]. For $L<m$ the triangle achieves higher fidelity with one broadcast than the two-GHZ target can achieve with arbitrary interaction. At $L=m$ both fidelities equal $2^{b-m}$. For $L>m$ the two-GHZ target has higher fidelity because the triangle still requires the $AB$ phase bit.

\paragraph{Fidelity below the stabilizer threshold.}
Keep the resources and normal form of Proposition~\ref{pr:stabilizer}. Write $x=mg$, $y=me$ and allow $L$ common qubit GHZ states and at most $2^b$ outgoing records, with $L,b$ nonnegative integers. Denote the optimal squared fidelities in this hybrid model by $F_{\rm bc}$ and $F_{\rm int}$. Then
\begin{align}
 H&=\max\left\{0,y-b,x+y-L-b,\frac{x+2y-L-b}{2}\right\},\nonumber\\
 2^{-\lceil H\rceil}&\le F_{\rm bc}\le F_{\rm int}\le 2^{-H}.
 \label{eq:hybridloss}
\end{align}
The bounds coincide when $H$ is integral. For $L=\lfloor mT\rfloor$ and $b=\lfloor mc\rfloor$, division by $m$ gives
\begin{equation}
 \lim_{m\to\infty} -m^{-1}\log F_{\rm int}
 =\lim_{m\to\infty} -m^{-1}\log F_{\rm bc}
 =\lim_{m\to\infty}H/m ,
 \label{eq:stabdecay}
\end{equation}
which is Eq.~\eqref{eq:lossmain}.
The two negative slopes have a direct operational interpretation. For $T<g+e$, the first $|g-T|$ bits per copy pay for one-bit corrections. Up to this rate the exponent has slope $-1$. From $|g-T|$ to $c(T)$ its slope is $-1/2$, since each swap consumes two bits. These intervals follow by comparing the affine terms in Eq.~\eqref{eq:lossmain}. Either interval can be empty. For $T\ge g+e$ only the phase corrections remain and the exponent is $[e-c]_+$. These slopes describe exponential rates. At finite block length the rounding in Eq.~\eqref{eq:hybridloss} matters.

The state-splitting exponents of Li and Li~\cite{lili} concern transferring part of a given state while preserving its correlations with a reference. Here the parties prepare a known target from independent links and a finite common supply. The proof below uses the product structure conditional on receiver histories.

\emph{Converse.} Discard all target factors except the $x$ triples and $y$ receiver pairs. This can only increase fidelity. Put $G=2^x$ and $D=2^y$. A test for the receiver pairs alone, as in Eq.~\eqref{eq:dom}, gives $F_{\rm int}\le 2^b/D$. Simulating the common supply by parity messages leaves only independent links and at most $N=2^{b+L}$ records. We show that the fidelity in this enlarged problem is bounded by both $N/(GD)$ and $\sqrt{N/G}/D$.

Use Eq.~\eqref{eq:history} with singleton groups, tracing out unused factors. In a history of probability $p_t>0$ the normalized receiver output obeys
$\tau_t\le a_t\alpha\otimes\beta$, where $a_t=Nq_t/p_t$ and the local states may depend on $t$. Dephase the two GHZ labels locally. For the matching label $j,j$ let $R_j$ be the corresponding block of $\tau_t$ on the two $D$-dimensional systems and $A_j,B_j$ the local blocks of $\alpha,\beta$. Write $r_j=\tr R_j$, $u_j=\tr A_j$, $v_j=\tr B_j$, and $f_j=\langle\Phi_D|R_j|\Phi_D\rangle$ for the normalized maximally entangled vector. We have $\sum_j r_j\le1$ and $\sum_j u_j=\sum_j v_j=1$. By monotonicity under tracing out Charlie and dephasing, the branch fidelity is at most
\[
 G^{-1}\left(\sum_j\sqrt{f_j}\right)^2 .
\]
The product bound $R_j\le a_t A_j\otimes B_j$ gives $f_j\le a_t\tr(A_j^{\mathsf T} B_j)/D\le a_t u_jv_j/D$ in the Bell basis convention $\ket{\Phi_D}=D^{-1/2}\sum_i\ket{i,i}$ and hence a branch bound $a_t/(GD)$.

A second estimate retains the actual weight $r_j$ of each block, giving
\begin{equation}
 D f_j\le \sqrt{a_t r_j u_j v_j}.
 \label{eq:blockweight}
\end{equation}
For $f_j>0$ set $w=R_j\ket{\Phi_D}/\sqrt{f_j}$. Cauchy--Schwarz gives $ww^\dagger\le R_j$ and $|\langle\Phi_D|w\rangle|^2=f_j$. In eigenbases of $A_j,B_j$ with eigenvalues $\lambda_i,\mu_k$, write $w_{ik}=\sqrt{a_t\lambda_i\mu_k}\,z_{ik}$. Conjugating $ww^\dagger\le a_t A_j\otimes B_j$ by the inverse square root on its support gives $\sum|z_{ik}|^2\le1$, with zero entries off the support. The coefficients of $\ket{\Phi_D}$ in these bases are $U_{ik}/\sqrt D$ for a unitary $U$. Applying H\"older with powers $4,4,2$ to $|w_{ik}|^{1/2}$, $|z_{ik}|^{1/2}$ and $(\lambda_i\mu_k)^{1/4}|U_{ik}|$ gives
\[
 \sqrt{D f_j}\le (a_t r_j)^{1/4}
 \left(\sum_{ik}\sqrt{\lambda_i\mu_k}|U_{ik}|^2\right)^{1/2}
 \le (a_t r_j u_j v_j)^{1/4}.
\]
The last step uses Cauchy--Schwarz and the unit row and column norms of $U$. This proves Eq.~\eqref{eq:blockweight}, including the trivial zero case. Summing fourth roots by H\"older gives $\sum_j(r_j u_jv_j)^{1/4}\le G^{1/4}$. Thus the second branch bound is $\sqrt{a_t/G}/D$. The target is pure, so the original fidelity is the probability-weighted average of the original branch fidelities. Since $\sum_t p_t a_t\le N$ and $\sum_t p_t\sqrt{a_t}\le\sqrt N$, both claimed inequalities follow.

\emph{One broadcast.} First supply $\min(x,L)$ triples directly. Use the remaining common states for $h=\min\{y,[L-x]_+\}$ receiver pairs. There are now $a=[x-L]_++h$ factors costing one bit each (parity or phase) and $d=y-h$ pairs costing two bits each (swapping). Spend the available bits on the former first, then on as many complete swaps as possible. Replace each remaining factor by the all-zero product state, of squared overlap $1/2$ with either target factor. Charlie broadcasts all funded outcomes together. The number of remaining factors is
\[
 [a-b]_++d-\min\{d,\lfloor[b-a]_+/2\rfloor\}
 =\left\lceil\max\{0,a+d-b,(a+2d-b)/2\}\right\rceil.
\]
Substituting $L\le x$, $x<L<x+y$ or $L\ge x+y$ gives $\lceil H\rceil$ in each case. This proves Eq.~\eqref{eq:hybridloss} with only linearly many Bell pairs. Dividing by $m$ removes all rounding errors. With $T=0$, two GHZ states and the Bell triangle have $(g,e)=(2,0)$ and $(0,1)$ respectively. Their exponents are $[2-c]_+$ and $[2-c]_+/2$. At $b=m$ the finite bounds coincide for both when $m$ is even. For odd $m$ they leave a factor $\sqrt{2}$ for the triangle.

\paragraph{A reversal at every block length.}
Fix $m\ge1$ and an integer budget $0\le b<m$. Write $F_2$ and $F_\triangle$ for the optimal squared fidelities of the two-GHZ target and the Bell triangle under either protocol class. As above, both protocols have sufficient independent Bell pairs on each link in addition to $L$ common GHZ states. Equation~\eqref{eq:hybridloss} gives the following comparison without any parity restriction on $m$:
\[
 F_\triangle>F_2\quad(L<m),\qquad
 F_\triangle=F_2=2^{b-m}\quad(L=m),\qquad
 F_\triangle<F_2\quad(L>m).
\]
Indeed, set $u=m-b\ge1$ and $v=m-L$. For the two-GHZ target the exponent in the finite bound is the integer $H_2=[u+v]_+$, hence $F_2=2^{-H_2}$. For the triangle it is $H_\triangle=\max\{u,(u+v)/2\}$, since $v-b\le u$. When $v\ge1$, both $u$ and $\lceil(u+v)/2\rceil$ are at most $u+v-1$. Even the broadcast lower bound for the triangle therefore exceeds the interactive optimum for the two-GHZ target by a factor of at least two. When $v\le0$, the triangle has $F_\triangle=2^{-u}$ exactly, whereas $H_2<u$ for $v<0$. At the boundary $b=m$ the strict comparison for $L>m$ fails because both targets are then attainable perfectly.

For Fig.~\ref{fig:savings}(b), $c=1/2$ gives decay exponents $[3/2-T]_+$ and $\max\{1/2,3/4-T/2\}$, respectively. The crossing at $T=1$ occurs below the reliable rate for both targets. The triangle's exponent has already stopped falling at $T=1/2$.

\paragraph{A continuous family beyond stabilizer states.}
For the coherent shared label in Proposition~\ref{pr:joint}, the same two bounds meet even with nonorthogonal records at Charlie. For every partition and both protocol classes,
\begin{equation}
 c_\nu(T;\mathcal P)=H(J|C)_\omega+(k-1)[H(p)-T]_+ .
 \label{eq:hybridlabel}
\end{equation}
For $k=1$ this is Proposition~\ref{pr:joint} with adjustable internal supply. For $k>1$ tracing out the other groups leaves each group a separable classical label of entropy $H(p)$. Thus $c_{\mathcal P}=kH(p)-S(\rho)$, whereas $\ER(\rho)=H(p)-S(\rho)$ by Proposition~\ref{pr:joint} and Theorem~\ref{th:general}. These give the lower bound.

For $H(p)>0$ choose any rate $H(p)+\delta$ with $\delta>0$ and use Proposition~\ref{pr:joint} on a fraction approaching $\min\{1,T/(H(p)+\delta)\}$ of the copies, rounding down. Use the group protocol on the rest. Fixed positive fractions allow arbitrarily small communication slack and vanishing error, with empty blocks omitted. The two broadcasts can be concatenated into one because both sets of preliminary operations are independent. Sending $\delta$ to zero after the block limit proves the infimum, including $T=H(p)$. A deterministic label costs nothing. The formula quantifies the distinction between the bits needed to align different groups and the phase information that remains necessary even with unlimited shared labels.

\paragraph{Comparison with assisted dilution and state splitting.}
In assisted entanglement dilution with independent links, only the state on $AB$ is specified. Wakakuwa~\cite{wak} obtains twice the regularized c-squashed entanglement as the downward classical communication cost. Fixing a purification at the helper changes the task. For example, the receivers can generate a shared random bit for free, but its coherent GHZ extension requires one bit from Charlie.

In the multipartite state splitting bound of Cheng, Gao and Berta~\cite{cheng}, take a trivial external reference, let the sender retain $C$, and choose the two receiver marginals as the local reference states. The singleton information terms vanish and the joint term is $D(\rho_{AB}\Vert\rho_A\otimes\rho_B)=I(A:B)_\rho$. Thus any positive individual rates with sum strictly above $I(A:B)_\rho$ satisfy their information inequalities. The two classical messages can be concatenated. The sum rate therefore bounds the cost of one broadcast from above.

Our construction controls the Bell supply at a finite rate, and the converse covers arbitrary receiver feedback and interaction. For overlapping sources the additional within-group terms in Eq.~\eqref{eq:network} account for the separability constraint. The next section shows that Eq.~\eqref{eq:twocuts} can be strict even for diagonal receiver marginals.

\section{The cost of a purified classical distribution}\label{sec:wyner}

\paragraph{Imperfectly shared bits.}
A common GHZ state supplies one perfectly shared coherent bit. To quantify its value for imperfectly correlated bits, give the parties two independent Bell links and $L=\lfloor mT\rfloor$ common GHZ states. The target is the following purification of a distribution $P$ on two finite alphabets,
\[
 \ket{\psi_P}=\sum_{x,y}\sqrt{P(x,y)}\ket{x}_A\ket{y}_B\ket{x,y}_C .
\]
For either protocol class the optimal rate is
\begin{equation}
 f_P(T)=\min_{P_{U|XY}:\,I(XY:U)\le T} I(X:Y|U).
 \label{eq:common}
\end{equation}
The common source supplies a coherent index for a list of $U$ sequences. Reading it would destroy the purification. Charlie pays for the correlations left given $U$. Equation~\eqref{eq:common} inverts relaxed Wyner common information~\cite{wyner,relax}. The least $T$ for zero rate is Wyner's $C_{\mathrm W}(P)$, the minimum $I(XY:U)$ making $X,Y$ conditionally independent. Below $f_P(T)$ fidelity decays exponentially.

The saving $I(X:Y)-f_P(T)$ equals $T$ precisely up to $T=H(J)$, where $H$ denotes Shannon entropy and $J$ is the finest label determined by either variable alone~\cite{gk}. Indeed, saving the full $T$ requires $P(u|x,y)=P(u|x)=P(u|y)$ on every supported pair, so $U$ can depend on the data only through $J$. Excess supply can be allocated within label classes (Proposition~\ref{pr:unit}).

Consider two pairs with equal mutual information $I$ [Fig.~\ref{fig:savings}(c)]. Identical biased bits reach zero rate at $T=I$. For unbiased bits disagreeing with probability $p=0.1$, $J$ is constant. Yu's formula~\cite{yu} gives $f_P(I)\simeq0.144$ and $C_{\mathrm W}\simeq0.873$. Appending an independent perfectly shared fair bit gives a single target whose marginal saving drops from one to $1-2p=0.8$ at $T=1$ [Eq.~\eqref{eq:alloc}].

Any other purification is equivalent up to a local isometry. If only the diagonal receiver marginal were required, Alice could sample a pair and report it for free. Such sampling would destroy the coherence required here.

\begin{boxtheorem}[Broadcast cost of purified classical correlations]\label{th:classical}
For the purified target $\psi_P$ with adjustable finite Bell rates on $AC,BC$ and $\lfloor mT\rfloor$ common GHZ states, $T\ge0$, the infimum reliable rate from Charlie under interaction or one broadcast is $f_P(T)$ in Eq.~\eqref{eq:common}. The minimum is attained with a classical auxiliary of size
\begin{equation}
 |\mathcal U|\le d+2,\qquad d=|\mathcal X||\mathcal Y|.
 \label{eq:relaxed}
\end{equation}
If $\limsup_m m^{-1}\log M<f_P(T)$, fidelity decays exponentially even with unlimited Bell pairs. Every rate above $f_P(T)$ is achievable by one broadcast at finite Bell rates. The smallest $T$ for which $f_P(T)=0$ is Wyner's common information $C_{\mathrm{W}}(P)=\min_{X-U-Y}I(XY:U)$. This is a zero-rate threshold. For $T>C_{\mathrm{W}}(P)$ Charlie can remain silent.
\end{boxtheorem}

In classical distributed channel synthesis~\cite{cuff}, an encoder observes a channel input and trades shared randomness for communication to simulate the output. Here the parties start with no sample of $X$ and must generate the joint law coherently.

The chain $X-U-Y$ denotes conditional independence given $U$. For the cardinality bound preserve $d-1$ probabilities, $H(XY|U)$ and $I(X:Y|U)$ in a convex combination of conditional laws. Carath\'eodory's theorem gives Eq.~\eqref{eq:relaxed}, and compactness gives a minimum. At $T=0$ the auxiliary is independent of the pair, so $f_P(0)=I(X:Y)$.

\subsection{Converse with an exponential fidelity bound}
Fix a protocol with squared fidelity $F>0$. Repeat the argument of Eq.~\eqref{eq:history}, retaining every receiver history and the guessed record. Tracing out Charlie before processing leaves a uniform common word of $L$ bits and independent local states from the Bell links. The unnormalized receiver maps on a fixed history factor across $A,B$. Thus, after measuring their final outputs in the specified basis, a history with true probability $p_t>0$ has conditional distribution $P_t$ obeying
\[
 p_tP_t\le Mq_t Q_t,\qquad Q_t=\sum_{j=1}^{2^L}w_{tj}\alpha_{tj}(x^m)\beta_{tj}(y^m),\qquad\sum_tq_t\le1.
\]
Here the $w_{tj}$ are normalized posterior weights on the original common word before checking the guess. No independence across copies is assumed in either factor. Purity gives $F=\sum_t p_t F_t$. The histories with $q_t/p_t>2/F$ contribute at most $F/2$ to this sum. Fix one of the others with $F_t\ge F/2$.

Put $Z=(X,Y)$ and normalize the pointwise minimum of $P_t$ and $P^{\otimes m}$ to a law $R$ on $Z^m$. Its normalizing mass is one minus total variation distance and is at least $1-\sqrt{1-F_t}\ge F/4$ by fidelity monotonicity. Hence
\[
 D(R\Vert P^{\otimes m})\le\log(4/F),\qquad
 D(R\Vert Q_t)\le \log M+\log(8/F^2).
\]
Extend $R$ by the posterior of $J$ given $Z^m$ from the mixture $Q_t$. The divergence is unchanged on extending both distributions with this posterior. Conditional on $J$, the reference factors across the receivers. Expanding the conditional divergence therefore gives $I_R(X^m:Y^m|J)\le D(R\Vert Q_t)$, and $I_R(Z^m:J)\le L$.

Take a uniform independent index $D_0$ in $\{1,\ldots,m\}$ and let $U=(J,Z^{D_0-1},D_0)$, $Z'=Z_{D_0}=(X',Y')$. All information quantities below use the extended $R$. Chain rules give
\begin{align}
 m I(X':Y'|U)&=\sum_i I(X_i:Y_i|J,Z^{i-1})\le I(X^m:Y^m|J),\\
 m[I(Z':U)+D(R_{Z'}\Vert P)]&= I(Z^m:J)+D(R\Vert P^{\otimes m}).
\end{align}
In the first line, conditioning on both pasts reduces the two separate entropies while leaving the joint chain rule intact. In the second, both sides equal the cross entropy against $P^{\otimes m}$ minus $H(Z^m|J)$.

If the fidelity were not exponentially small, some subsequence would have $-\log F=o(m)$. Along it $R_{Z'}\to P$, $I(Z':U)\le T+o(1)$ and $I(X':Y'|U)\le m^{-1}\log M+o(1)$. Reduce the alphabet using Eq.~\eqref{eq:relaxed} and pass to a convergent subsequence. The limiting auxiliary is feasible in Eq.~\eqref{eq:common}, contradicting any strictly lower rate.

\subsection{One broadcast without revealing the common word}
For $T>0$ take an auxiliary with $I(XY:U)<T$. Boundary auxiliaries can be replaced with arbitrarily small probability by a tagged constant independent of $XY$, reducing their information continuously when it is positive. For $T=0$ use Theorem~\ref{th:network}. Classical soft covering (the commuting case of Ref.~\cite{cg}) gives a deterministic list $u^m(j)$ of size $2^L$ such that
\[
 2^{-L}\sum_j\bigotimes_i P_{XY|u_i(j)}
\]
approaches $P^{\otimes m}$ in total variation. For fixed small $\delta>0$ require each word to contain at least $n_u=\lfloor m[P_U(u)-\delta]_+\rfloor$ occurrences of each $u$. In an independent random list the expected fraction of exceptions tends to zero. Choose a list good for both criteria and replace the exceptions with admissible words. This changes the average by vanishing total variation.

The three laboratories now hold the index $j$ coherently in their common GHZ states. Reading this index would cost the coherence of the desired purification. The following procedure keeps all communication before the final receiver reports independent of the index in distribution.

\begin{enumerate}
\item For each $u$ prepare $n_u$ copies of a purification of $P_{XY|u}$ by Theorem~\ref{th:network} on independent Bell links. These blocks are identical for all list entries. Their total cost is at most $\sum_u n_u[I(X:Y)_{P_{XY|u}}+\epsilon]$ bits up to rounding, for arbitrary positive slack $\epsilon$ and sufficiently large $m$. The finitely many nonempty blocks grow linearly.
\item At most $r=m-\sum_u n_u\le|\mathcal U|(m\delta+1)$ positions remain. Charlie prepares the corresponding purifications locally under coherent control of $j$, ordered by the unused positions in the word. He teleports their receiver systems over fresh independent Bell pairs at cost at most $2r(\lceil\log|\mathcal X|\rceil+\lceil\log|\mathcal Y|\rceil)$ bits. Teleportation preserves entanglement with the index. Its outcomes and all block indices from the first step form one broadcast, since the two preparations act on disjoint resources and all final corrections can wait.
\item After corrections each laboratory coherently permutes its systems into list order controlled by its copy of $j$. Work registers for these permutations are uncomputed. Alice and Bob Fourier measure their index registers and send the outcomes freely to Charlie, who removes the resulting phase locally. His own index remains coherent.
\end{enumerate}

With ideal fixed blocks the final state before Charlie's last isometry is $2^{-L/2}\sum_j\ket j_C\bigotimes_i\ket{\psi_{P_{XY|u_i(j)}}}$. Its receiver marginal is exactly the list average. Uhlmann's theorem allows Charlie alone to align the purification. Replacing the fixed blocks by their actual unconditional outputs incurs vanishing trace distance by contractivity, since they were prepared independently of the index. Taking $\delta,\epsilon$ arbitrarily small proves achievability.

For $T>C_{\mathrm{W}}(P)$ choose conditionally independent $X,Y$. Each laboratory can then prepare its conditional factors with Charlie using only Bell links and free reports. Specifically, on a uniform Bell label of size $D$ padded to fit the alphabet, the receiver uses the cyclic instrument with entries $\sqrt{P(x+a|u_i(j))}$ controlled by $j$. Each outcome $a$ has probability $1/D$ independently of $j$. Both holders shift by $a$ after the receiver reports it. This directly prepares all positions without teleportation or any message from Charlie.

\subsection{The range of one-bit savings}
Form a bipartite graph on the positive-probability letters of $X$ and $Y$ with edges where $P(x,y)>0$. Let $J$ index the component containing the observed edge. Either endpoint determines $J$. Every function shared without error by $X$ and $Y$ must be constant along each path. Thus $H(J)$ is the G\'acs--K\"orner common information~\cite{gk}.

\begin{prop}[Unit saving and allocation across components]\label{pr:unit}
For the purified classical target of Theorem~\ref{th:classical}, write $I=I(X:Y)$ and $P_j=P_{XY|J=j}$ with weights $w_j=P(J=j)>0$. The saving from the added GHZ supply satisfies
\begin{equation}
 I-f_P(T)=T\quad\Longleftrightarrow\quad 0\le T\le H(J).
 \label{eq:unit}
\end{equation}
For $T\ge H(J)$ one may first allocate $H(J)$ to the common component and distribute the remaining supply among conditional laws,
\begin{equation}
 f_P(T)=\min_{\substack{t_j\ge0\\ \sum_j w_j t_j\le T-H(J)}}\ \sum_j w_j f_{P_j}(t_j).
 \label{eq:alloc}
\end{equation}
The protocol preserves coherence across the component labels.
\end{prop}
\begin{proof}
For any auxiliary,
\[
 I(X:Y|U)=I(X:Y)-I(XY:U)+I(X:U|Y)+I(Y:U|X).
\]
Thus saving $T$ requires $I(XY:U)=T$ and $P(u|x,y)=P(u|x)=P(u|y)$ on every supported pair. The conditional law is constant along paths, so $U$ depends on $XY$ only through $J$ and $T\le H(J)$. Conversely, for $0<T\le H(J)$ reveal $J$ with independent probability $T/H(J)$ and otherwise output an erasure. Both conditional mutual informations vanish. Use a constant for $T=0$. Compactness makes the inequality strict for $T>H(J)$.

For the allocation formula, revealing $J$ as part of the auxiliary and using a separate channel in each component attains the right side of Eq.~\eqref{eq:alloc}. To see why restricting to such auxiliaries loses nothing, start with any feasible $U$. Set $h=H(J|U)$, $v=I(XY:U|J)$ and $d=I(X:Y|J,U)$. Since each endpoint determines $J$,
\[
 I(XY:U)=H(J)-h+v,\qquad I(X:Y|U)=h+d .
\]
Appending $J$ costs $h$ and reduces the residual by $h$. If the new rate exceeds $T$, erase $U$ independently while retaining $J$, with probability $\lambda=[H(J)+v-T]_+/v$ (zero for $v=0$). Since $T\ge H(J)$, $0\le\lambda\le1$. The new rate is $H(J)+(1-\lambda)v\le T$. The residual is
\[
 d+\lambda[I(X:Y|J)-d]\le d+\lambda v\le d+h ,
\]
using the chain rule identity at the start of the proof conditional on $J$. Taking $t_j$ to be the conditional information spent in component $j$ proves the reverse inequality. Each $t_j$ can be capped at the entropy of $P_j$ and the finite auxiliary bounds ensure attainment.
\end{proof}

In particular $H(J)\le I(X:Y)\le C_{\rm W}(P)$. Since $I=H(J)+I(X:Y|J)$, equality on the left makes $J$ a feasible Wyner auxiliary of rate $I$. Conversely, equality on the right gives $f_P(I)=0$, so Eq.~\eqref{eq:unit} forces $H(J)=I$. A connected support gives no positive interval of unit saving, even when some pairs have zero probability.

\paragraph{Exact curve for two unbiased bits.}
Suppose $\Pr[X\ne Y]=p$ with $0<p<1/2$, and write $h_2$ for binary entropy. Put $a=(1-\sqrt{1-2p})/2$, $q_0=a^2/(1-p)$ and $z(q)=p/2+(1-p)q$. Inverting Proposition~1 of Ref.~\cite{yu} gives the following parametrization of Eq.~\eqref{eq:common} for $q_0\le q\le1/2$,
\begin{equation}
 T(q)=(1-p)[1-h_2(q)],\qquad f_P(T(q))=2h_2(z(q))-1-h_2(p)+T(q).
 \label{eq:binary}
\end{equation}
Indeed, $f_P(T)\le t$ if and only if the relaxed common information at tolerance $t$ is at most $T$. Time sharing with an independent flag makes $f_P$ convex and it decreases strictly until it reaches zero (a plateau before zero would contradict convexity). For an explicit auxiliary, mix the law $((1-p)(1-q),p/2,p/2,(1-p)q)$ and its simultaneous bit flip equally. Each conditional law has marginal entropies $h_2(z(q))$ and joint entropy $h_2(p)+p+(1-p)h_2(q)$. This gives both coordinates above. Optimality follows from the classical converse in Ref.~\cite{yu}. At $q=q_0$ the conditional laws factor, giving $C_{\rm W}=1+h_2(p)-2h_2(a)$. The cost stays zero thereafter.

Writing $q=1/2-u$ and using $1-h_2(1/2-u)=2u^2/\ln 2+O(u^4)$ gives
\[
 I(X:Y)-f_P(T)=(1-2p)T+O(T^2)\qquad(T\downarrow0).
\]
Thus even the first increment of GHZ supply saves less than its rate. At $p=0.1$ the three rates $H(J),I,C_{\rm W}$ are $0,0.531004\ldots,0.872760\ldots$. Solving $T(q)=I$ gives $f_P(I)=0.143559\ldots$. For the comparison curve in Fig.~\ref{fig:savings}(c), choose identical biased bits of entropy $I$. Equation~\eqref{eq:unit} gives $[I-T]_+$. The script \texttt{check\_binary.py} evaluates Eq.~\eqref{eq:binary} and checks the plotted coordinates.

\paragraph{Both regimes in one target.}
Let the receivers hold $(J,X)$ and $(J,Y)$, where $J$ is a fair bit independent of the unbiased pair above. Charlie retains a purification of both records. The two components have the same conditional law $P$. For the resulting law $P'$ the cost is
\[
 f_{P'}(T)=
 \begin{cases}
  1+I(X:Y)-T,&0\le T\le1,\\
  f_P(T-1),& T\ge1.
 \end{cases}
\]
Indeed Eq.~\eqref{eq:alloc} and convexity make the equal allocation optimal. At $T=1$ the marginal saving falls from one to $1-2p$ bits per GHZ state. This change occurs for a fixed pure target and the same two Bell links throughout.
\paragraph{Computable bounds.}
Let $G_N(t)$ be the linear program minimizing $\sum_q w_q I_q(X:Y)$ over probability weights on all types $q$ of denominator $N$, with $\sum_q w_q q=P$ and $\sum_q w_q H(q)\ge H(P)-t$. Set $\delta_N=\log(1+(d-1)/N)$. For $T>0$,
\begin{equation}
 G_N(T+\delta_N)-\delta_N\le f_P(T)\le
 \frac{T G_N(T+\delta_N)+\delta_N I_P(X:Y)}{T+\delta_N}.
 \label{eq:typegrid}
\end{equation}
To prove the lower bound replace each conditional law $q$ by the random type $\widehat q$ of $N$ independent draws. The mean is unchanged and
\[
 H(q)-\mathbb E H(\widehat q)=\mathbb E D(\widehat q\Vert q)
 \le\log\mathbb E\sum_{z:q(z)>0}\widehat q(z)^2/q(z)\le\delta_N
\]
by Jensen and the binomial second moment. The marginal entropies cannot increase on average. Thus the conditional mutual information increases by at most $\delta_N$. For the upper bound mix the grid optimizer with the single law $P$ with probability $\delta_N/(T+\delta_N)$, tagging the choice. The bracket shrinks to zero for fixed $T>0$.

\paragraph{Independent check of the binary example.}
Take $P=(0.45,0.05,0.05,0.45)$ in lexicographic order and $T=I(X:Y)=1-h_2(0.1)$. At $N=128$ every type obeys
\[
 I_q(X:Y)\ge 0.60H(q)-0.064-3.56(q_{01}+q_{10}).
\]
To verify the bound, enumerate $0\le i\le j\le k\le128$ and set $128q=(i,j-i,k-j,128-k)$. The left side exceeds the right side by more than $0.00064$ in all $366145$ cases. To enclose each entropy summand use $1/q_z=2^a v$, $1\le v<2$, and sum $2\sum_{l=0}^{19}w^{2l+1}/(2l+1)$ with $w=(v-1)/(v+1)$. The remaining error in $\ln v$ is between zero and $2w^{41}/[41(1-w^2)]$. Use the same bounds for $\ln2$ at $v=2$ and omit zeros. Substitution in Eq.~\eqref{eq:typegrid} gives $f_P(T)\ge0.60[2h_2(0.1)-\delta_{128}]-0.420-\delta_{128}>0.089$.

For an upper bound use equal weights on $(0.824,0.05,0.05,0.076)$ and its simultaneous bit flip. Their common entropy exceeds $2h_2(0.1)$ and the mutual information is below $0.148$. The qualitative strict separation above does not depend on this numerical certificate.

\section{Exact graph-state formation}\label{app:graph}
\begin{proof}[Proof of Theorem~\ref{th:graph}]
\emph{Expansion on the cover.}
Let $U$ be the specified cover and $W=V\setminus U$. There are no edges within $W$. For a binary assignment $u$ on $U$, write $q(u)=\sum_{\{i,j\}\in E,\ i,j\in U}u_i u_j$ modulo two. With $N(v)$ denoting the neighbors of $v$, the graph-state expansion~\cite{hein,schatzki} is
\begin{equation}
 \ket G=2^{-r/2}\sum_{u\in\mathbb F_2^U}(-1)^{q(u)}
 \ket u_U\bigotimes_{v\in W}Z^{\sum_{i\in N(v)}u_i}\ket+_v .
 \label{eq:cover}
\end{equation}
The terms are orthogonal on the cover registers. A cover of size $h$ therefore bounds every Schmidt rank by $2^h$.

For a cut, remove gates internal to either side by unitaries local to that cut. For the remaining adjacency matrix $\Gamma$ the coefficient matrix is proportional to $((-1)^{a^{\mathsf T}\Gamma b})_{a,b}$. Its rows are characters indexed by $\Gamma^{\mathsf T}a$. At rank $r$ there are $2^r$ different, mutually orthogonal rows, each repeated equally often. The $m$-copy Schmidt weights are therefore $1/D$, where $D=2^{mr}$. The same calculation on the sender cut gives marginal rank $d=2^{ms}$. The specified cover is minimum and contains no isolated vertex.

Refining all local operations, including discarded environments, into Kraus branches yields a convex mixture of pure outputs of Schmidt rank at most $K$ on the first cut. Projection onto a local support of dimension at most $K$ bounds each squared overlap by $K/D$. For a product vector $\ket v$ on the receivers,
\[
 \langle v|\rho^{\otimes m}|v\rangle
 =\max_{\|a\|=1}|\langle a,v|G^{\otimes m}\rangle|^2\le1/D .
\]
This extends by convexity to every fully separable receiver state $\xi$. Applying $\|X\|_1^2\le\op{rank}(X)\|X\|_2^2$ with $X=\sqrt{\rho^{\otimes m}}\sqrt{\xi}$ proves the silent bound $d/D$. Transcript guessing gives $Md/D$.

\emph{Selecting the terms.}
Charlie's factor is indexed by $z=u_C$ if $C\in U$ and $z=\sum_{i\in N(C)}u_i$ otherwise. If $C$ is isolated, take $z$ constant and $x=u$, including the empty string when $r=0$. In every other case it is a nonzero linear functional and can be completed to an invertible relabeling $u\leftrightarrow(z,x)$ by retaining all but one of the original coordinates, dropping a coordinate that enters $z$. Over all copies there are $d$ values of $z$ and $D/d$ of $x$.

Select $L=\min(D,K,dM)$ labels by filling successive $x$ columns with at most $d$ different $z$ values each. There are $h=\lceil L/d\rceil\le M$ occupied columns. A cyclic measurement by a receiver as in Sec.~\ref{sec:general} converts the source to a uniform common label on these $L$ terms, including a possibly incomplete last column.

\emph{Erasing the column index.}
Each receiver keeps its label and writes the corresponding factor of Eq.~\eqref{eq:cover} into a fresh register. One receiver applies the product of the signs $(-1)^{q(u)}$ over copies to the label. Charlie maps his label isometrically on the occupied subspace to his physical factor and the column index $a(x)\in\{0,\ldots,h-1\}$. He Fourier measures the latter in dimension $h$. Every label acquires a phase $\exp(2\pi i\,j a(x)/h)$ for outcome $j$ in a fixed convention. He broadcasts $j$. A receiver cancels that phase with its intact label, even if the column index is a nonlinear function of the cover bits. The map is isometric because the pairs $(z,a(x))$ are distinct. The intact receiver labels make different terms orthogonal, so every Fourier outcome has probability $1/h$ even for an incomplete column.

\emph{Erasing the receiver labels.}
Each receiver converts its retained label isometrically back to the original $mr$ cover bits on the occupied subspace, padding locally. Each measures these bits in the $X$ basis. The product of the signs is $(-1)^{t\cdot u}$, where $u$ now denotes the concatenated assignment and $t$ the freely communicated sum of the outcomes modulo two. The cover vertices apply the corresponding $Z$ corrections to their computational qubits, including at Charlie if necessary.

Each corrected branch is the normalized restriction of the target to the selected terms. Its squared overlap is $L/D$. Charlie's only outgoing message was the Fourier outcome $j$ at a prescribed stage. Thus the broadcast protocol attains the interactive upper bound even at fixed $K,M$. At $R=r$ and $c=r-s$ all integer budgets are exact powers of two and the fidelity is one. For $c<r-s$ it vanishes by the message bound.

\emph{Forests and even cycles.}
For a forest, take a maximum matching of size $r$. By K\H{o}nig's theorem a cover of size $r$ exists. Between the two color classes the submatrix on matched endpoints has determinant one over $\mathbb F_2$ because another perfect matching would give an alternating cycle. The cover bounds the rank from above. This includes isolated vertices and the empty matching.

For a cycle of length $2t$ with $t\ge2$, alternate vertices form a cover of size $t$. Fix the matching $(1,2),(3,4),\ldots,(2t-1,2t)$. Starting with the alternating coloring, switch the colors of both endpoints of $(1,2)$. All matched edges still cross the cut. Exactly two edges, $(2,3)$ and $(2t,1)$, cease to cross. The crossing graph is now a forest with a perfect matching, necessarily unique. Its $t\times t$ cut matrix has binary determinant one. By contrast, each vertex of an odd cycle covers just two edges, so no cover can be as small as the smaller side of any cut.

\end{proof}

\paragraph{Four-site implementation.}
Consider the path $1$--$2$--$3$--$4$ with Charlie at vertex 2. The cover $\{2,3\}$ and the cut $\{1,3\}:\{2,4\}$ give $r=2$ and $s=1$. Equation~\eqref{eq:graph} reduces to $F_1(K,M)=\min\{1,K/4,M/2\}$. At $K=2$ sending a bit cannot improve the fidelity $1/2$. At $K=3$ the same bit raises it to $3/4$, and at $K=4$ it gives perfect preparation. The following protocol realizes the last case.

Prepare the path graph by controlled-$Z$ gates on neighboring qubits initialized to $\ket+$. Expanding vertex 2 gives
\begin{equation}\label{eq:path}
 2^{-1/2}\sum_{z=0}^1\ket z_2\,(Z^z\ket+)_1\, Z_3^z\,\mathrm{CZ}_{34}\ket{++}_{34}.
\end{equation}
The last two qubits are locally equivalent to a Bell pair. Measuring vertex 1 in the $X$ basis lets the receivers recover this pair after tracing out vertex 2, giving the lower bound by monotonicity and the pure-state formula~\cite{vp}. For achievability use two four-party GHZ states. On the first, vertex 4 measures in the $X$ basis and reports freely, leaving a GHZ label $z$ at $1,2,3$ after phase correction. On the second, $1,2$ measure in the $X$ basis, charging just the bit from 2. Correct the resulting pair on $3,4$ and rotate it by a Hadamard on 4 to the two-qubit graph state. Vertex 3 applies $Z^z$ locally under coherent control of its first label. It erases this label by an $X$ measurement and reports freely for a phase correction at 2. A Hadamard on 1 completes the state.

\section{Spectral bounds on full gain}\label{app:spectrum}
For the graph states in Eq.~\eqref{eq:graph}, each bit doubles the optimal squared fidelity until it reaches one, given sufficient GHZ states. For a general pure target the guessing argument gives the upper bound $F_m(K,M)\le M F_m(\infty,1)$. We call asymptotic saturation of this bound \emph{full gain}.

For the symmetric $W$ state the receivers see the vacuum with probability $1/3$. Yet the main contribution to the optimal silent fidelity comes from blocks with vacuum fraction near $1/\sqrt5$. This difference between typical counts for the target and for the overlap limits the range of full gain.

For a pure target let $c_0$ be the supremum of rates $c$ at which some fixed finite $R$ achieves
\begin{equation}
 \frac{F_m(K_m,M_m)}{M_m F_m(\infty,1)}\longrightarrow1.
 \label{eq:gain}
\end{equation}
For $W$ the threshold for this full gain is $c_0\simeq0.15625$ bits per copy. Extrapolating the doubling law predicts that the fidelity stops decaying exponentially at $0.19648$ bits per copy. There the actual decay exponent is still $0.01165$. The reliable communication threshold is $c_{\mathrm{rel}}\simeq0.25163$ bits per copy. More generally, for superpositions coupling Charlie to two adjacent Dicke sectors, interaction and one broadcast give the same optimal fidelity exponent at every rate when the supply is unrestricted (Theorem~\ref{th:many} and Fig.~\ref{fig:rates}).

Equation~\eqref{eq:allrates} determines the exponent for all targets. To resolve the prefactor for pure targets we compare the target distribution with the weights that contribute to the silent overlap. When the marginal and its optimal reference do not commute, the derivative of root fidelity selects a common measurement. For a single copy with marginal $\rho$, let $\sigma$ maximize $Z^2=F(\rho,\sigma)$ over separable states~\cite{streltsov}. On the support of $\rho$ define the operator $Q_\rho$ and the witness $W_1$ by
\begin{equation}
 Q_\rho=(\sqrt\rho\,\sigma\sqrt\rho)^{1/2},\qquad W_1=Z^{-1}\sqrt\rho\,Q_\rho^{-1}\sqrt\rho .
 \label{eq:normal}
\end{equation}
Extend $Q_\rho^{-1}$ and $W_1$ by zero off that support, leaving $\sigma$ unchanged. The compression $Q_\rho$ is invertible there. Otherwise mixing $\sigma$ with a fraction $\epsilon$ of the maximally mixed state gains order $\sqrt\epsilon$ on missing directions while the old eigenvalues of $Q_\rho$ shrink by a factor at worst $\sqrt{1-\epsilon}$. The one-sided derivative of $\tr Q_\rho$ toward any separable $\xi$ satisfies
\[
 0\ge \tfrac12\tr[Q_\rho^{-1}\sqrt\rho(\xi-\sigma)\sqrt\rho]
   =\tfrac Z2(\tr(W_1\xi)-1).
\]

In particular $W_1\sigma W_1=\rho/Z^2$.
For $m$ copies write $Z_m^2=F_m(\infty,1)$ and $e_m=-m^{-1}\log Z_m^2$. Since $M_m=1$ at $c=0$, Eq.~\eqref{eq:allrates} gives the silent exponent $E_{\rm s}=E_\infty(0)=\lim_m e_m$. Rate zero in Eq.~\eqref{eq:gain} is feasible at finite supply. For joint receiver dimension $d_A$ per copy, Carath\'eodory's theorem gives a decomposition into at most $d_A^{2m}$ pure products for any optimal separable reference. For each $m$, choose an optimal separable $\sigma_m$ and form $W_m$ from $\rho_m,\sigma_m$ by Eq.~\eqref{eq:normal}. For each distinct positive eigenvalue $w$ with projector $\Pi_w$, set
\begin{equation}
 \specP_m(w)=\tr(\rho_m\Pi_w),\qquad \specG_m(w)=w\tr(\sigma_m\Pi_w).
 \label{eq:gaplaws}
\end{equation}
These are the laws of the same measurement on the target marginal and on the normalized overlap $\sqrt{W_m}\sigma_m\sqrt{W_m}$. Both give zero probability to the kernel.

\begin{boxtheorem}[Separation of full gain and reliable preparation]\label{th:gap}
For a pure target $\Psi_{\Rec C}$, let $c_0$ be the supremum of rates saturating the fidelity bound in Eq.~\eqref{eq:gain} asymptotically at some finite GHZ rate. Let $c_{\mathrm{rel}}$ be the infimum reliable rate and $E_{\rm s}=E_\infty(0)$ the decay exponent with Charlie silent. For any sequence of optimal separable references $\sigma_m$ in Eq.~\eqref{eq:silent}, use the same measurement to obtain the target and overlap laws $\specP_m,\specG_m$ of Eq.~\eqref{eq:gaplaws}. Without any multiplicativity assumption,
\begin{equation}
 c_0\le E_{\rm s}-\limsup_m\frac{D(\specG_m\Vert \specP_m)}m,\qquad
 c_{\mathrm{rel}}\ge E_{\rm s}+\limsup_m\frac{D(\specP_m\Vert \specG_m)}m .
 \label{eq:blockgap}
\end{equation}
A positive divergence rate in either direction implies $c_0<c_{\mathrm{rel}}$. If the silent fidelity is multiplicative, $F_m(\infty,1)=F_1(\infty,1)^m$, the one-copy laws $P=\specP_1,G=\specG_1$ suffice and
\begin{equation}
 c_0\ \le\ E_{\rm s}-D(G\Vert P)\ \le\ E_{\rm s}\ \le\
 E_{\rm s}+D(P\Vert G)\ \le\ c_{\mathrm{rel}}.
 \label{eq:gapchain}
\end{equation}
Under this multiplicativity assumption, if the chosen one-copy optimizer commutes with $\rho$, then
\[
 c_0=E_{\rm s}-D(G\Vert P),\qquad c_{\mathrm{rel}}\le E_{\rm s}+2D(P\Vert G).
\]
In this case $c_0=c_{\mathrm{rel}}$ if and only if $P=G$.
\end{boxtheorem}
\begin{proof}
Either positive divergence rate in Eq.~\eqref{eq:blockgap} separates the thresholds, as illustrated by the $W$ state in the Letter. We prove both bounds using the same measurement. The identity $\rho_m=Z_m^2 W_m\sigma_m W_m$ gives $\specP_m(w)=Z_m^2w\specG_m(w)$. For $V=\log w$,
\[
 \EE_{\specG_m} V=me_m-D(\specG_m\Vert \specP_m),\qquad
 \EE_{\specP_m} V=me_m+D(\specP_m\Vert \specG_m).
\]

Measure the output marginal in the witness eigenspaces, obtaining a law $\mu$ with $\sum w\mu(w)\le M_m$ by \eqref{eq:dom}. Split the classical overlap at $w=M_m2^{-d}$. On the low side $\specP_m$ has mass at most $Z_m^2 M_m2^{-d}$. On the high side apply Cauchy--Schwarz to $\sqrt{\specG_m(w)}\sqrt{w\mu(w)}$. Thus
\[
 \sqrt{F_m(\infty,M_m)/(M_m Z_m^2)}
 \le 2^{-d/2}+\sqrt{\specG_m\{V\ge\log M_m-d\}} .
\]
Suppose a rate $c$ attains full gain. Taking $d=\sqrt m$ gives $\specG_m\{V\ge\log M_m-\sqrt m\}\to1$. The negative tail cannot offset this gain in the mean. Indeed $\EE_{\specG_m}2^{-V}=\sum_w\tr(\sigma_m\Pi_w)\le1$, so
\[
 \EE_{\specG_m}(-V)_+\le\int_0^\infty 2^{-t}\,dt=1/\ln2 .
\]
Hence $\liminf_m m^{-1}\EE_{\specG_m}V\ge c$. Take the supremum over such rates. If no positive rate saturates, Jensen's inequality gives $\EE_{\specG_m}V\ge0$ directly.

For any separable $\xi$ let $\mu$ be its spectral law including the kernel. Data processing and Jensen's inequality give
\[
 D(\rho_m\Vert\xi)\ge D(\specP_m\Vert\mu)
 \ge\EE_{\specP_m}V-\log\tr(W_m\xi)\ge\EE_{\specP_m}V .
\]
Minimize over $\xi$, divide by $m$ and use Theorem~\ref{th:general}. If the silent optimum is multiplicative, the product optimizer gives $W_m=W_1^{\otimes m}$. The measured log eigenvalue is then a sum of independent copies under either law, so both means scale exactly with $m$. This proves \eqref{eq:gapchain}.

If, in addition to multiplicativity, $[\rho,\sigma]=0$, then $\gamma=W_1\sigma$ and $\mathbb E_G\log w=D(\gamma\Vert\sigma)$. The packing argument below reaches every smaller nonnegative rate. On the target support $\rho=Z^2 W_1^2\sigma$, so the same reference gives
\[
 c_{\mathrm{rel}}\le D(\rho\Vert\sigma)=-E_{\rm s}+2\mathbb E_P\log w=E_{\rm s}+2D(P\Vert G). \qedhere
\]
\end{proof}
\subsection{Full gain for commuting target and reference states}\label{sec:pack}
Assume $[\sigma,\rho]=0$ and $\sigma^{\otimes m}$ maximizes the silent fidelity for every $m$. Invertibility of $Q_\rho$ then implies $\op{supp}\rho\subseteq\op{supp}\sigma$. In the common eigenbasis let $p,q$ be the target and reference laws, $Z=\sum_i\sqrt{p_iq_i}$ and $g_i=\sqrt{p_iq_i}/Z$. Thus $g_i/q_i$ is the witness eigenvalue on the reference support.

For $N=\lceil(1+b)m\rceil$, consider a binary channel with output law $g$ on marks and $q$ elsewhere. Use $M_m$ codewords of weight $m$ and denote the corresponding output laws by $D_j$. For every
\[
 c<(1+b)H((g+bq)/(1+b))-H(g)-bH(q)
\]
there exist lists whose average decoding success tends to one. Indeed draw independent uniform masks of that weight. Decode by a unique jointly typical mask and output word. The sent mask passes with probability tending to one by concentration separately on marks and blanks. For a fixed typical output, each joint type has at most $2^{NH(X|Y)}$ compatible masks out of at least $2^{NH(X)}/(N+1)$, using its empirical input $X$ and output $Y$. A union bound over polynomially many types and all competitors proves the assertion with a sufficiently small typicality tolerance. In particular, for a deterministic list with vanishing average error, $\sum_v\max_j D_j(v)=M_m[1-o(1)]$. This identity is what converts decoding success into a relative fidelity guarantee.

Prepare $\sigma^{\otimes N}$ silently using a product decomposition of the reference of length $L$ and $L^N$ labels. Compare to a uniform mixture of masks bearing the target on marks and the reference elsewhere. Charlie aligns purifications and announces the mask as in Sec.~\ref{app:cover}. Let $U_j(v)$ be the word probability for mask $j$ with law $p$ on marks and $q$ elsewhere. Then $\sqrt{q^{\otimes N}(v)U_j(v)}=Z^m D_j(v)$ termwise. Hence the root fidelity of the two marginals is
\[
 \frac{Z^m}{\sqrt{M_m}}\sum_v\sqrt{\sum_j D_j(v)^2}
 \ \ge\ \frac{Z^m}{\sqrt{M_m}}\sum_v\max_j D_j(v).
\]
Write $P_{\rm dec}=M_m^{-1}\sum_v\max_j D_j(v)$ for the optimal decoding success. After Charlie aligns the purifications, selection maps every ideal branch to the same pure target. Squaring the last bound, using fidelity monotonicity for selection and transcript guessing for the upper bound gives
\[
 P_{\rm dec}^2\le \frac{F_m^{\mathrm{bc}}(L^N,M_m)}{M_m Z^{2m}}\le
 \frac{F_m(\infty,M_m)}{M_m Z^{2m}}\le1 .
\]
 Decoding is used only in the estimate. No receiver measures the common eigenbasis. For $q_b=(g+bq)/(1+b)$ the rate bound equals $D(g\Vert q)- (1+b)D(q_b\Vert q)$. The correction is $O(1/b)$ since $g$ is supported on the support of $q$. Thus each strictly smaller rate uses a fixed finite $b$, and the limiting bound is $D(g\Vert q)$, equal to the mean log witness under $G$.

Any $R>(1+b)\log L$ accommodates $L^N$ labels. We avoid entropy compression since additive error alone need not control Eq.~\eqref{eq:gain} for exponentially small silent fidelity.

\section{A witness for adjacent Dicke sectors}\label{app:many}
The vacuum and single-excitation sectors of the $W$ state are the simplest pair of adjacent Dicke sectors. For any adjacent pair we can compute both the fidelity exponent and the threshold for full gain.
Let $\ket{D_n^j}$ be the uniform superposition of all ways to place $j$ excitations on $n$ qubits. Consider
\begin{equation}
 \ket{\Psi_{k,p}}_{\Rec C}=\sqrt p\,\ket{D^{k-1}_n}_{\Rec}\ket1_C+
                   \sqrt{1-p}\,\ket{D^k_n}_{\Rec}\ket0_C .
 \label{eq:dicke}
\end{equation}
Write $P_y=(y,1-y)$ on counts $k-1,k$. The target law is $P_p$. Compare $P_y$ with independent excitations of the same mean, $Q_y=\mathrm{Bin}(n,s_y)$ with $s_y=(k-y)/n$. Set $A(y)=D(P_y\Vert Q_y)$.

\begin{boxtheorem}[Fidelity decay for adjacent Dicke sectors]\label{th:many}
Consider $\ket{\Psi_{k,p}}$ in Eq.~\eqref{eq:dicke}, with $n\ge2$, $1\le k\le n$ and $0<p<1$. For a frequency $y$ of the lower excitation count $k-1$, write $D(y\Vert p)$ for binary relative entropy and $A(y)$ for the divergence of the two-count law from the binomial law of equal mean. Let $x$ be the unique minimizer of $D(y\Vert p)+A(y)$ on $[0,1]$. The threshold $c_0$ for asymptotic saturation of Eq.~\eqref{eq:gain} and the infimum reliable rate $c_{\mathrm{rel}}$ are
\begin{equation}
 c_0=A(x),\qquad c_{\mathrm{rel}}=A(p).
 \label{eq:tworates}
\end{equation}
They coincide exactly when $P_p=Q_p(\cdot\mid\{k-1,k\})$. With unrestricted GHZ supply, interaction and one broadcast have the same optimal squared-fidelity exponent at every $c\ge0$. For either $\nu\in\{\mathrm{int},\mathrm{bc}\}$,
\begin{align}
 E_\infty(c)&=\lim_{m\to\infty}-m^{-1}\log F_m^\nu(\infty,M_m)\nonumber\\
 &=\min_{0\le y\le1}\{D(y\Vert p)+[A(y)-c]_+\}.
 \label{eq:expo}
\end{align}
\end{boxtheorem}

Without a message, the dominant frequency $x$ balances the rarity of a count against its preparation cost. Reliable preparation must instead cover the typical frequency $p$. In Eq.~\eqref{eq:expo}, the first term is the cost of a fluctuation and the second is the communication shortfall for that fluctuation. When $x\ne p$, $c_0<E_{\rm s}=D(x\Vert p)+A(x)<c_{\mathrm{rel}}$.

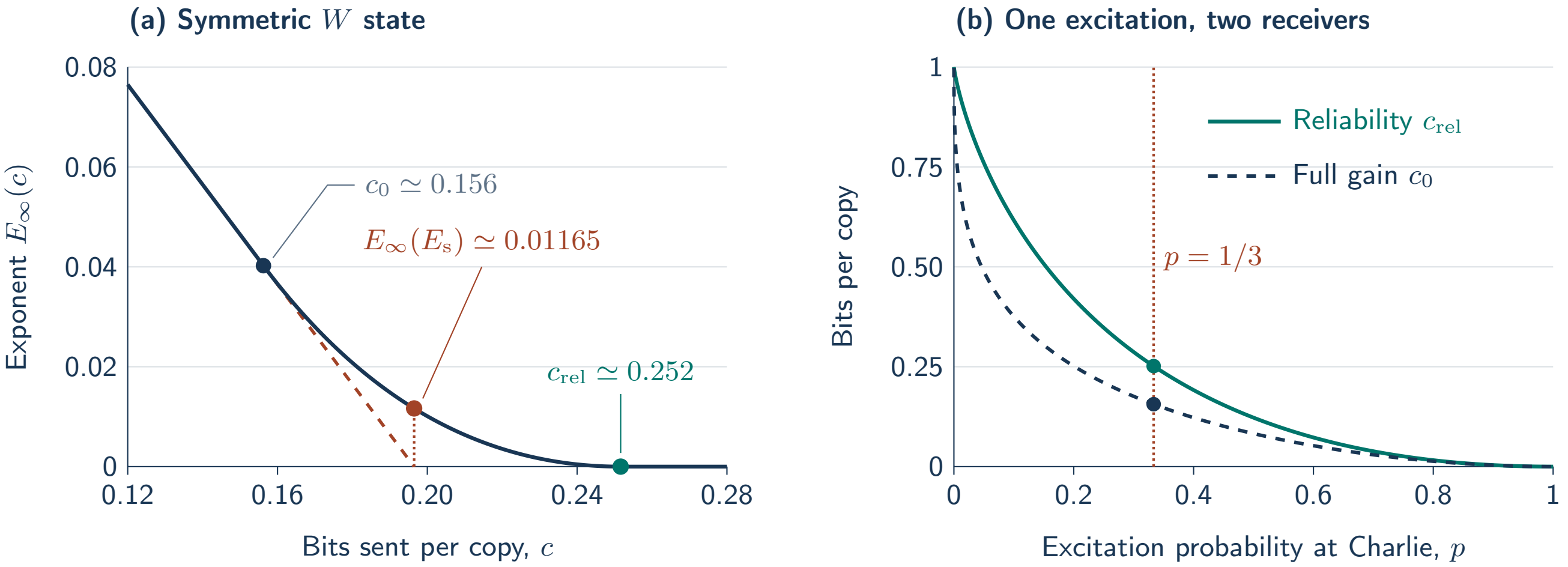
\begin{figure*}[htbp]
\centering
\begin{tikzpicture}[x=1mm,y=1mm,font=\small\sffamily,text=ink,line join=round]
\foreach \u/\t in {0/{(a) Symmetric $W$ state},91/{(b) One excitation, two receivers}}{
\begin{scope}[xshift=\u mm]
\node[anchor=west,font=\sffamily\bfseries\small] at (-1,49) {\t};
\foreach \y in {11,22,33,44}{\draw[ink!15] (0,\y)--(66,\y);}
\draw[ink] (0,44)--(0,0)--(66,0);
\end{scope}}
\foreach \y/\v in {0/0,11/0.02,22/0.04,33/0.06,44/0.08}{\node[left] at (0,\y) {\v};}
\foreach \y/\v in {0/0,11/0.25,22/0.50,33/0.75,44/1}{\node[left] at (91,\y) {\v};}
\foreach \x/\v in {0/0.12,16.5/0.16,33/0.20,49.5/0.24,66/0.28,91/0,104.2/0.2,117.4/0.4,130.6/0.6,143.8/0.8,157/1}{\draw[ink] (\x,0)--++(0,-.9) node[below] {\v};}
\node[rotate=90] at (-12,22) {Exponent $E_\infty(c)$};
\node[rotate=90] at (79,22) {Bits per copy};
\node at (33,-9) {Bits sent per copy, $c$};
\node at (124,-9) {Excitation probability at Charlie, $p$};
\draw[rust,dashed,line width=1pt] (14.952181,22.127029)--%
(31.547453,0.000000);
\draw[ink,line width=1.2pt] (0.000000,42.063270)--%
(0.412500,41.513270)--%
(0.825000,40.963270)--%
(1.237500,40.413270)--%
(1.650000,39.863270)--%
(2.062500,39.313270)--%
(2.475000,38.763270)--%
(2.887500,38.213270)--%
(3.300000,37.663270)--%
(3.712500,37.113270)--%
(4.125000,36.563270)--%
(4.537500,36.013270)--%
(4.950000,35.463270)--%
(5.362500,34.913270)--%
(5.775000,34.363270)--%
(6.187500,33.813270)--%
(6.600000,33.263270)--%
(7.012500,32.713270)--%
(7.425000,32.163270)--%
(7.837500,31.613270)--%
(8.250000,31.063270)--%
(8.662500,30.513270)--%
(9.075000,29.963270)--%
(9.487500,29.413270)--%
(9.900000,28.863270)--%
(10.312500,28.313270)--%
(10.725000,27.763270)--%
(11.137500,27.213270)--%
(11.550000,26.663270)--%
(11.962500,26.113270)--%
(12.375000,25.563270)--%
(12.787500,25.013270)--%
(13.200000,24.463270)--%
(13.612500,23.913270)--%
(14.025000,23.363270)--%
(14.437500,22.813270)--%
(14.850000,22.263270)--%
(15.262500,21.715867)--%
(15.675000,21.177299)--%
(16.087500,20.647741)--%
(16.500000,20.127082)--%
(16.912500,19.615217)--%
(17.325000,19.112041)--%
(17.737500,18.617451)--%
(18.150000,18.131346)--%
(18.562500,17.653626)--%
(18.975000,17.184194)--%
(19.387500,16.722954)--%
(19.800000,16.269810)--%
(20.212500,15.824670)--%
(20.625000,15.387443)--%
(21.037500,14.958038)--%
(21.450000,14.536368)--%
(21.862500,14.122345)--%
(22.275000,13.715883)--%
(22.687500,13.316899)--%
(23.100000,12.925309)--%
(23.512500,12.541033)--%
(23.925000,12.163989)--%
(24.337500,11.794098)--%
(24.750000,11.431284)--%
(25.162500,11.075469)--%
(25.575000,10.726577)--%
(25.987500,10.384536)--%
(26.400000,10.049271)--%
(26.812500,9.720711)--%
(27.225000,9.398784)--%
(27.637500,9.083421)--%
(28.050000,8.774554)--%
(28.462500,8.472114)--%
(28.875000,8.176034)--%
(29.287500,7.886250)--%
(29.700000,7.602696)--%
(30.112500,7.325308)--%
(30.525000,7.054024)--%
(30.937500,6.788781)--%
(31.350000,6.529518)--%
(31.762500,6.276176)--%
(32.175000,6.028694)--%
(32.587500,5.787014)--%
(33.000000,5.551079)--%
(33.412500,5.320832)--%
(33.825000,5.096216)--%
(34.237500,4.877177)--%
(34.650000,4.663660)--%
(35.062500,4.455610)--%
(35.475000,4.252975)--%
(35.887500,4.055703)--%
(36.300000,3.863742)--%
(36.712500,3.677041)--%
(37.125000,3.495551)--%
(37.537500,3.319220)--%
(37.950000,3.148001)--%
(38.362500,2.981845)--%
(38.775000,2.820705)--%
(39.187500,2.664534)--%
(39.600000,2.513285)--%
(40.012500,2.366913)--%
(40.425000,2.225373)--%
(40.837500,2.088619)--%
(41.250000,1.956608)--%
(41.662500,1.829297)--%
(42.075000,1.706643)--%
(42.487500,1.588604)--%
(42.900000,1.475137)--%
(43.312500,1.366201)--%
(43.725000,1.261756)--%
(44.137500,1.161762)--%
(44.550000,1.066178)--%
(44.962500,0.974967)--%
(45.375000,0.888088)--%
(45.787500,0.805503)--%
(46.200000,0.727176)--%
(46.612500,0.653068)--%
(47.025000,0.583143)--%
(47.437500,0.517364)--%
(47.850000,0.455695)--%
(48.262500,0.398101)--%
(48.675000,0.344547)--%
(49.087500,0.294997)--%
(49.500000,0.249419)--%
(49.912500,0.207777)--%
(50.325000,0.170038)--%
(50.737500,0.136170)--%
(51.150000,0.106139)--%
(51.562500,0.079914)--%
(51.975000,0.057462)--%
(52.387500,0.038751)--%
(52.800000,0.023751)--%
(53.212500,0.012431)--%
(53.625000,0.004760)--%
(54.037500,0.000708)--%
(54.450000,0.000000)--%
(54.862500,0.000000)--%
(55.275000,0.000000)--%
(55.687500,0.000000)--%
(56.100000,0.000000)--%
(56.512500,0.000000)--%
(56.925000,0.000000)--%
(57.337500,0.000000)--%
(57.750000,0.000000)--%
(58.162500,0.000000)--%
(58.575000,0.000000)--%
(58.987500,0.000000)--%
(59.400000,0.000000)--%
(59.812500,0.000000)--%
(60.225000,0.000000)--%
(60.637500,0.000000)--%
(61.050000,0.000000)--%
(61.462500,0.000000)--%
(61.875000,0.000000)--%
(62.287500,0.000000)--%
(62.700000,0.000000)--%
(63.112500,0.000000)--%
(63.525000,0.000000)--%
(63.937500,0.000000)--%
(64.350000,0.000000)--%
(64.762500,0.000000)--%
(65.175000,0.000000)--%
(65.587500,0.000000)--%
(66.000000,0.000000);
\draw[teal,line width=1.2pt] (91.000002,43.999959)--%
(91.000020,43.999712)--%
(91.000066,43.999104)--%
(91.000156,43.998005)--%
(91.000306,43.996300)--%
(91.000528,43.993884)--%
(91.000838,43.990661)--%
(91.001252,43.986542)--%
(91.001782,43.981444)--%
(91.002444,43.975289)--%
(91.003254,43.968005)--%
(91.004224,43.959522)--%
(91.005370,43.949776)--%
(91.006708,43.938706)--%
(91.008250,43.926253)--%
(91.010012,43.912363)--%
(91.012010,43.896983)--%
(91.014256,43.880064)--%
(91.016766,43.861559)--%
(91.019556,43.841423)--%
(91.022638,43.819614)--%
(91.026028,43.796091)--%
(91.029742,43.770816)--%
(91.033792,43.743752)--%
(91.038194,43.714866)--%
(91.042964,43.684123)--%
(91.048114,43.651494)--%
(91.053660,43.616948)--%
(91.059618,43.580457)--%
(91.066000,43.541995)--%
(91.072822,43.501537)--%
(91.080100,43.459060)--%
(91.087846,43.414540)--%
(91.096076,43.367957)--%
(91.104806,43.319292)--%
(91.114048,43.268525)--%
(91.123818,43.215640)--%
(91.134132,43.160620)--%
(91.145002,43.103450)--%
(91.156444,43.044117)--%
(91.168474,42.982607)--%
(91.181104,42.918909)--%
(91.194350,42.853011)--%
(91.208228,42.784905)--%
(91.222750,42.714580)--%
(91.237932,42.642030)--%
(91.253790,42.567247)--%
(91.270336,42.490225)--%
(91.287586,42.410958)--%
(91.305556,42.329443)--%
(91.324258,42.245675)--%
(91.343708,42.159652)--%
(91.363922,42.071371)--%
(91.384912,41.980832)--%
(91.406694,41.888034)--%
(91.429284,41.792977)--%
(91.452694,41.695662)--%
(91.476940,41.596090)--%
(91.502038,41.494265)--%
(91.528000,41.390189)--%
(91.554842,41.283866)--%
(91.582580,41.175301)--%
(91.611226,41.064497)--%
(91.640796,40.951461)--%
(91.671306,40.836200)--%
(91.702768,40.718719)--%
(91.735198,40.599026)--%
(91.768612,40.477130)--%
(91.803022,40.353039)--%
(91.838444,40.226761)--%
(91.874894,40.098307)--%
(91.912384,39.967687)--%
(91.950930,39.834911)--%
(91.990548,39.699991)--%
(92.031250,39.562938)--%
(92.073052,39.423765)--%
(92.115970,39.282484)--%
(92.160016,39.139108)--%
(92.205206,38.993651)--%
(92.251556,38.846128)--%
(92.299078,38.696551)--%
(92.347788,38.544937)--%
(92.397702,38.391301)--%
(92.448832,38.235658)--%
(92.501194,38.078025)--%
(92.554804,37.918419)--%
(92.609674,37.756855)--%
(92.665820,37.593353)--%
(92.723258,37.427928)--%
(92.782000,37.260600)--%
(92.842062,37.091387)--%
(92.903460,36.920308)--%
(92.966206,36.747382)--%
(93.030316,36.572628)--%
(93.095806,36.396066)--%
(93.162688,36.217716)--%
(93.230978,36.037599)--%
(93.300692,35.855736)--%
(93.371842,35.672148)--%
(93.444444,35.486855)--%
(93.518514,35.299880)--%
(93.594064,35.111245)--%
(93.671110,34.920971)--%
(93.749668,34.729082)--%
(93.829750,34.535600)--%
(93.911372,34.340548)--%
(93.994550,34.143949)--%
(94.079296,33.945827)--%
(94.165626,33.746205)--%
(94.253556,33.545108)--%
(94.343098,33.342560)--%
(94.434268,33.138584)--%
(94.527082,32.933207)--%
(94.621552,32.726451)--%
(94.717694,32.518343)--%
(94.815524,32.308908)--%
(94.915054,32.098171)--%
(95.016300,31.886158)--%
(95.119278,31.672894)--%
(95.224000,31.458406)--%
(95.330482,31.242719)--%
(95.438740,31.025860)--%
(95.548786,30.807856)--%
(95.660636,30.588732)--%
(95.774306,30.368516)--%
(95.889808,30.147234)--%
(96.007158,29.924914)--%
(96.126372,29.701582)--%
(96.247462,29.477267)--%
(96.370444,29.251994)--%
(96.495334,29.025793)--%
(96.622144,28.798690)--%
(96.750890,28.570713)--%
(96.881588,28.341890)--%
(97.014250,28.112249)--%
(97.148892,27.881818)--%
(97.285530,27.650625)--%
(97.424176,27.418698)--%
(97.564846,27.186066)--%
(97.707556,26.952757)--%
(97.852318,26.718799)--%
(97.999148,26.484222)--%
(98.148062,26.249052)--%
(98.299072,26.013320)--%
(98.452194,25.777053)--%
(98.607444,25.540281)--%
(98.764834,25.303032)--%
(98.924380,25.065335)--%
(99.086098,24.827219)--%
(99.250000,24.588712)--%
(99.416102,24.349845)--%
(99.584420,24.110645)--%
(99.754966,23.871142)--%
(99.927756,23.631364)--%
(100.102806,23.391341)--%
(100.280128,23.151102)--%
(100.459738,22.910675)--%
(100.641652,22.670090)--%
(100.825882,22.429376)--%
(101.012444,22.188562)--%
(101.201354,21.947677)--%
(101.392624,21.706750)--%
(101.586270,21.465809)--%
(101.782308,21.224885)--%
(101.980750,20.984006)--%
(102.181612,20.743200)--%
(102.384910,20.502498)--%
(102.590656,20.261927)--%
(102.798866,20.021517)--%
(103.009556,19.781297)--%
(103.222738,19.541295)--%
(103.438428,19.301540)--%
(103.656642,19.062061)--%
(103.877392,18.822887)--%
(104.100694,18.584047)--%
(104.326564,18.345568)--%
(104.555014,18.107480)--%
(104.786060,17.869812)--%
(105.019718,17.632591)--%
(105.256000,17.395846)--%
(105.494922,17.159605)--%
(105.736500,16.923897)--%
(105.980746,16.688750)--%
(106.227676,16.454192)--%
(106.477306,16.220252)--%
(106.729648,15.986956)--%
(106.984718,15.754334)--%
(107.242532,15.522413)--%
(107.503102,15.291221)--%
(107.766444,15.060786)--%
(108.032574,14.831135)--%
(108.301504,14.602296)--%
(108.573250,14.374296)--%
(108.847828,14.147163)--%
(109.125250,13.920924)--%
(109.405532,13.695607)--%
(109.688690,13.471238)--%
(109.974736,13.247845)--%
(110.263686,13.025454)--%
(110.555556,12.804093)--%
(110.850358,12.583788)--%
(111.148108,12.364566)--%
(111.448822,12.146453)--%
(111.752512,11.929477)--%
(112.059194,11.713662)--%
(112.368884,11.499037)--%
(112.681594,11.285626)--%
(112.997340,11.073457)--%
(113.316138,10.862554)--%
(113.638000,10.652944)--%
(113.962942,10.444652)--%
(114.290980,10.237705)--%
(114.622126,10.032128)--%
(114.956396,9.827946)--%
(115.293806,9.625184)--%
(115.634368,9.423869)--%
(115.978098,9.224024)--%
(116.325012,9.025675)--%
(116.675122,8.828847)--%
(117.028444,8.633565)--%
(117.384994,8.439853)--%
(117.744784,8.247736)--%
(118.107830,8.057238)--%
(118.474148,7.868384)--%
(118.843750,7.681197)--%
(119.216652,7.495703)--%
(119.592870,7.311924)--%
(119.972416,7.129885)--%
(120.355306,6.949610)--%
(120.741556,6.771121)--%
(121.131178,6.594444)--%
(121.524188,6.419600)--%
(121.920602,6.246614)--%
(122.320432,6.075508)--%
(122.723694,5.906306)--%
(123.130404,5.739030)--%
(123.540574,5.573703)--%
(123.954220,5.410348)--%
(124.371358,5.248988)--%
(124.792000,5.089645)--%
(125.216162,4.932340)--%
(125.643860,4.777098)--%
(126.075106,4.623939)--%
(126.509916,4.472885)--%
(126.948306,4.323959)--%
(127.390288,4.177182)--%
(127.835878,4.032575)--%
(128.285092,3.890161)--%
(128.737942,3.749961)--%
(129.194444,3.611995)--%
(129.654614,3.476286)--%
(130.118464,3.342853)--%
(130.586010,3.211718)--%
(131.057268,3.082903)--%
(131.532250,2.956426)--%
(132.010972,2.832310)--%
(132.493450,2.710574)--%
(132.979696,2.591240)--%
(133.469726,2.474326)--%
(133.963556,2.359853)--%
(134.461198,2.247841)--%
(134.962668,2.138311)--%
(135.467982,2.031281)--%
(135.977152,1.926772)--%
(136.490194,1.824803)--%
(137.007124,1.725393)--%
(137.527954,1.628562)--%
(138.052700,1.534329)--%
(138.581378,1.442713)--%
(139.114000,1.353733)--%
(139.650582,1.267408)--%
(140.191140,1.183757)--%
(140.735686,1.102798)--%
(141.284236,1.024550)--%
(141.836806,0.949032)--%
(142.393408,0.876261)--%
(142.954058,0.806256)--%
(143.518772,0.739036)--%
(144.087562,0.674617)--%
(144.660444,0.613019)--%
(145.237434,0.554259)--%
(145.818544,0.498354)--%
(146.403790,0.445323)--%
(146.993188,0.395182)--%
(147.586750,0.347950)--%
(148.184492,0.303643)--%
(148.786430,0.262279)--%
(149.392576,0.223875)--%
(150.002946,0.188448)--%
(150.617556,0.156014)--%
(151.236418,0.126592)--%
(151.859548,0.100196)--%
(152.486962,0.076845)--%
(153.118672,0.056555)--%
(153.754694,0.039341)--%
(154.395044,0.025221)--%
(155.039734,0.014211)--%
(155.688780,0.006327)--%
(156.342198,0.001584)--%
(157.000000,0.000000);
\draw[ink,dashed,line width=1.1pt] (91.000002,43.920448)--%
(91.000020,43.800394)--%
(91.000066,43.660592)--%
(91.000156,43.507255)--%
(91.000306,43.343673)--%
(91.000528,43.171926)--%
(91.000838,42.993457)--%
(91.001252,42.809335)--%
(91.001782,42.620383)--%
(91.002444,42.427257)--%
(91.003254,42.230490)--%
(91.004224,42.030527)--%
(91.005370,41.827745)--%
(91.006708,41.622464)--%
(91.008250,41.414962)--%
(91.010012,41.205483)--%
(91.012010,40.994240)--%
(91.014256,40.781424)--%
(91.016766,40.567205)--%
(91.019556,40.351734)--%
(91.022638,40.135149)--%
(91.026028,39.917574)--%
(91.029742,39.699123)--%
(91.033792,39.479899)--%
(91.038194,39.259996)--%
(91.042964,39.039502)--%
(91.048114,38.818498)--%
(91.053660,38.597056)--%
(91.059618,38.375245)--%
(91.066000,38.153130)--%
(91.072822,37.930768)--%
(91.080100,37.708216)--%
(91.087846,37.485524)--%
(91.096076,37.262741)--%
(91.104806,37.039911)--%
(91.114048,36.817076)--%
(91.123818,36.594275)--%
(91.134132,36.371546)--%
(91.145002,36.148924)--%
(91.156444,35.926440)--%
(91.168474,35.704127)--%
(91.181104,35.482011)--%
(91.194350,35.260123)--%
(91.208228,35.038485)--%
(91.222750,34.817125)--%
(91.237932,34.596063)--%
(91.253790,34.375323)--%
(91.270336,34.154924)--%
(91.287586,33.934886)--%
(91.305556,33.715228)--%
(91.324258,33.495968)--%
(91.343708,33.277120)--%
(91.363922,33.058702)--%
(91.384912,32.840729)--%
(91.406694,32.623214)--%
(91.429284,32.406170)--%
(91.452694,32.189611)--%
(91.476940,31.973548)--%
(91.502038,31.757993)--%
(91.528000,31.542957)--%
(91.554842,31.328449)--%
(91.582580,31.114481)--%
(91.611226,30.901060)--%
(91.640796,30.688196)--%
(91.671306,30.475896)--%
(91.702768,30.264170)--%
(91.735198,30.053024)--%
(91.768612,29.842465)--%
(91.803022,29.632500)--%
(91.838444,29.423136)--%
(91.874894,29.214378)--%
(91.912384,29.006233)--%
(91.950930,28.798704)--%
(91.990548,28.591798)--%
(92.031250,28.385520)--%
(92.073052,28.179873)--%
(92.115970,27.974862)--%
(92.160016,27.770491)--%
(92.205206,27.566764)--%
(92.251556,27.363685)--%
(92.299078,27.161256)--%
(92.347788,26.959481)--%
(92.397702,26.758363)--%
(92.448832,26.557904)--%
(92.501194,26.358107)--%
(92.554804,26.158974)--%
(92.609674,25.960508)--%
(92.665820,25.762711)--%
(92.723258,25.565584)--%
(92.782000,25.369130)--%
(92.842062,25.173349)--%
(92.903460,24.978244)--%
(92.966206,24.783815)--%
(93.030316,24.590064)--%
(93.095806,24.396992)--%
(93.162688,24.204600)--%
(93.230978,24.012889)--%
(93.300692,23.821859)--%
(93.371842,23.631511)--%
(93.444444,23.441847)--%
(93.518514,23.252865)--%
(93.594064,23.064568)--%
(93.671110,22.876954)--%
(93.749668,22.690024)--%
(93.829750,22.503779)--%
(93.911372,22.318218)--%
(93.994550,22.133342)--%
(94.079296,21.949150)--%
(94.165626,21.765642)--%
(94.253556,21.582819)--%
(94.343098,21.400679)--%
(94.434268,21.219222)--%
(94.527082,21.038449)--%
(94.621552,20.858359)--%
(94.717694,20.678951)--%
(94.815524,20.500224)--%
(94.915054,20.322179)--%
(95.016300,20.144815)--%
(95.119278,19.968131)--%
(95.224000,19.792126)--%
(95.330482,19.616800)--%
(95.438740,19.442152)--%
(95.548786,19.268181)--%
(95.660636,19.094887)--%
(95.774306,18.922269)--%
(95.889808,18.750326)--%
(96.007158,18.579056)--%
(96.126372,18.408460)--%
(96.247462,18.238537)--%
(96.370444,18.069285)--%
(96.495334,17.900703)--%
(96.622144,17.732791)--%
(96.750890,17.565548)--%
(96.881588,17.398973)--%
(97.014250,17.233064)--%
(97.148892,17.067822)--%
(97.285530,16.903244)--%
(97.424176,16.739331)--%
(97.564846,16.576080)--%
(97.707556,16.413491)--%
(97.852318,16.251564)--%
(97.999148,16.090296)--%
(98.148062,15.929688)--%
(98.299072,15.769738)--%
(98.452194,15.610445)--%
(98.607444,15.451808)--%
(98.764834,15.293827)--%
(98.924380,15.136501)--%
(99.086098,14.979828)--%
(99.250000,14.823807)--%
(99.416102,14.668438)--%
(99.584420,14.513721)--%
(99.754966,14.359653)--%
(99.927756,14.206234)--%
(100.102806,14.053464)--%
(100.280128,13.901342)--%
(100.459738,13.749866)--%
(100.641652,13.599037)--%
(100.825882,13.448852)--%
(101.012444,13.299313)--%
(101.201354,13.150417)--%
(101.392624,13.002165)--%
(101.586270,12.854556)--%
(101.782308,12.707589)--%
(101.980750,12.561263)--%
(102.181612,12.415578)--%
(102.384910,12.270534)--%
(102.590656,12.126131)--%
(102.798866,11.982367)--%
(103.009556,11.839242)--%
(103.222738,11.696756)--%
(103.438428,11.554910)--%
(103.656642,11.413701)--%
(103.877392,11.273131)--%
(104.100694,11.133200)--%
(104.326564,10.993906)--%
(104.555014,10.855250)--%
(104.786060,10.717232)--%
(105.019718,10.579852)--%
(105.256000,10.443111)--%
(105.494922,10.307007)--%
(105.736500,10.171543)--%
(105.980746,10.036717)--%
(106.227676,9.902530)--%
(106.477306,9.768982)--%
(106.729648,9.636074)--%
(106.984718,9.503807)--%
(107.242532,9.372181)--%
(107.503102,9.241197)--%
(107.766444,9.110855)--%
(108.032574,8.981157)--%
(108.301504,8.852102)--%
(108.573250,8.723693)--%
(108.847828,8.595930)--%
(109.125250,8.468814)--%
(109.405532,8.342347)--%
(109.688690,8.216529)--%
(109.974736,8.091363)--%
(110.263686,7.966849)--%
(110.555556,7.842990)--%
(110.850358,7.719786)--%
(111.148108,7.597240)--%
(111.448822,7.475354)--%
(111.752512,7.354129)--%
(112.059194,7.233568)--%
(112.368884,7.113673)--%
(112.681594,6.994446)--%
(112.997340,6.875890)--%
(113.316138,6.758007)--%
(113.638000,6.640800)--%
(113.962942,6.524272)--%
(114.290980,6.408426)--%
(114.622126,6.293264)--%
(114.956396,6.178791)--%
(115.293806,6.065009)--%
(115.634368,5.951922)--%
(115.978098,5.839534)--%
(116.325012,5.727848)--%
(116.675122,5.616869)--%
(117.028444,5.506601)--%
(117.384994,5.397048)--%
(117.744784,5.288215)--%
(118.107830,5.180107)--%
(118.474148,5.072728)--%
(118.843750,4.966084)--%
(119.216652,4.860180)--%
(119.592870,4.755021)--%
(119.972416,4.650614)--%
(120.355306,4.546964)--%
(120.741556,4.444077)--%
(121.131178,4.341961)--%
(121.524188,4.240622)--%
(121.920602,4.140066)--%
(122.320432,4.040302)--%
(122.723694,3.941336)--%
(123.130404,3.843177)--%
(123.540574,3.745832)--%
(123.954220,3.649310)--%
(124.371358,3.553620)--%
(124.792000,3.458772)--%
(125.216162,3.364773)--%
(125.643860,3.271634)--%
(126.075106,3.179366)--%
(126.509916,3.087978)--%
(126.948306,2.997482)--%
(127.390288,2.907889)--%
(127.835878,2.819211)--%
(128.285092,2.731460)--%
(128.737942,2.644648)--%
(129.194444,2.558788)--%
(129.654614,2.473895)--%
(130.118464,2.389983)--%
(130.586010,2.307065)--%
(131.057268,2.225157)--%
(131.532250,2.144275)--%
(132.010972,2.064435)--%
(132.493450,1.985655)--%
(132.979696,1.907951)--%
(133.469726,1.831342)--%
(133.963556,1.755848)--%
(134.461198,1.681486)--%
(134.962668,1.608280)--%
(135.467982,1.536248)--%
(135.977152,1.465414)--%
(136.490194,1.395800)--%
(137.007124,1.327431)--%
(137.527954,1.260331)--%
(138.052700,1.194525)--%
(138.581378,1.130040)--%
(139.114000,1.066905)--%
(139.650582,1.005148)--%
(140.191140,0.944799)--%
(140.735686,0.885889)--%
(141.284236,0.828452)--%
(141.836806,0.772521)--%
(142.393408,0.718131)--%
(142.954058,0.665319)--%
(143.518772,0.614123)--%
(144.087562,0.564584)--%
(144.660444,0.516743)--%
(145.237434,0.470643)--%
(145.818544,0.426329)--%
(146.403790,0.383850)--%
(146.993188,0.343253)--%
(147.586750,0.304591)--%
(148.184492,0.267918)--%
(148.786430,0.233289)--%
(149.392576,0.200763)--%
(150.002946,0.170401)--%
(150.617556,0.142268)--%
(151.236418,0.116431)--%
(151.859548,0.092960)--%
(152.486962,0.071929)--%
(153.118672,0.053414)--%
(153.754694,0.037498)--%
(154.395044,0.024264)--%
(155.039734,0.013801)--%
(155.688780,0.006203)--%
(156.342198,0.001569)--%
(157.000000,0.000000);
\draw[rust,densely dotted,thick] (31.547,0)--(31.547,6.408);
\fill[ink] (14.952,22.126) circle (.85);
\draw[ink!70] (16,23)--(22,31)--(25,31) node[right] {$c_0\simeq0.156$};
\fill[rust] (31.547,6.408) circle (.9);
\draw[rust] (32.5,7.5)--(39,22) node[above,rust] {$E_\infty(E_{\rm s})\simeq0.01165$};
\fill[teal] (54.297,0) circle (.9);
\draw[teal] (54.297,1.5)--(54.297,8) node[above,teal] {$c_{\mathrm{rel}}\simeq0.252$};
\draw[rust,densely dotted,thick] (113,0)--(113,44);
\fill[ink] (113,6.875) circle (.8);
\fill[teal] (113,11.072) circle (.8);
\draw[teal,line width=1.2pt] (119,38)--(127,38) node[right] {Reliability $c_{\mathrm{rel}}$};
\draw[ink,dashed,line width=1.1pt] (119,32)--(127,32) node[right] {Full gain $c_0$};
\node[anchor=west,rust] at (113,23) {$p=1/3$};
\end{tikzpicture}
\caption{Fidelity exponent and communication thresholds for the $W$ family. (a) Detail of Eq.~\eqref{eq:expo} near the transition. The linear extrapolation $E_{\rm s}-c$ (dashed) reaches zero at $E_{\rm s}\simeq0.19648$. The optimal exponent (solid) remains positive until $c_{\mathrm{rel}}$. (b) For $n=2$, $k=1$, the two thresholds are $A(p)$ and $A(\sqrt{p/(2-p)})$. They differ throughout $0<p<1$. The dotted line selects the symmetric state in (a).}
\label{fig:rates}
\end{figure*}

For $W$, $n=2$, $k=1$ and $p=1/3$ but $x=1/\sqrt5$. Doubling stops at $0.15625$ bits per copy. Extrapolation predicts zero exponent at $0.19648$, where it is still $0.01165$. Reliability requires $0.25163$ bits per copy (rounded, Fig.~\ref{fig:rates}).

Tracing out $C$ removes coherence between counts. Phase averaging yields a separable reference with count law $Q_y$~\cite{wei}. The operator with entries $P_y/Q_y$ on the two Dicke vectors and zero elsewhere has product expectation at most one even for tensor powers with local correlations across copies~\cite{zch}. Thus Eq.~\eqref{eq:dommain} bounds the output weight on Dicke words with lower-count frequency $y$ by $\min(1,M_m2^{-mA(y)})$. Their target weight has exponent $D(y\Vert p)$. Preparing $\Psi_{k,y}$, dephasing Charlie's total count and guessing missing bits gives the positive part in Eq.~\eqref{eq:expo}.

For $n=2,k=1$, differentiating $D(y\Vert p)+A(y)$ gives $(2-p)x^2=p$ at the minimum, as used in Fig.~\ref{fig:rates}(b). The silent overlap weights the counts by $\sqrt{P_pQ_x}$, proportional to $P_x$. Below $A(x)$, masks are distinguishable under this law. The squared decoding success probability bounds the ratio in Eq.~\eqref{eq:gain} from below (Sec.~\ref{sec:pack}). Above $c_0$ the ratio decays exponentially.

For symmetric $\ket{D_{n+1}^k}$, $p=k/(n+1)$ gives $Q_p(k)=Q_p(k-1)$. The target gives equal odds only at half filling, $2k=n+1$.

\begin{proof}[Proof of Theorem~\ref{th:many}]
We bound the weight of each excitation frequency to obtain the exponent. Full gain also requires control of the prefactor.
\emph{A separable reference and its witness.}
Average $(\sqrt{1-s_y}\ket0+z\sqrt{s_y}\ket1)^{\otimes n}$ over the $(n+1)$st roots of unity $z$, mixing projectors. This removes coherences between counts and gives the Dicke-diagonal reference of law $Q_y$. For $0<y<1$ define $B_y$ with entries $P_y(j)/Q_y(j)$ on the two occupied Dicke vectors and zero elsewhere.

Taking absolute values of the local amplitudes can only increase the product expectation. Write each local vector as $(\cos\theta_i,\sin\theta_i)$ in the first quadrant. At fixed remaining factors, either Dicke amplitude is a nonnegative combination of
$\cos\theta_i\cos\theta_j$, $\sin\theta_i\sin\theta_j$ and $\sin(\theta_i+\theta_j)$. Averaging the angles weakly increases the first two products and preserves the last term. Repeating this for the largest and smallest angles converges to equal angles, since the sum of squared deviations drops by half the squared range at every step. At common excitation probability $v$, the product expectation is
\[
 \left(\frac v{s_y}\right)^{k-1}
 \left(\frac{1-v}{1-s_y}\right)^{n-k}
 \left[y\frac{1-v}{1-s_y}+(1-y)\frac v{s_y}\right].
\]
Its logarithm is concave and its derivative vanishes at $v=s_y$ by the mean constraint $ns_y=k-y$. The maximum is one.

To extend the bound to locally correlated copies, purify $B_y$ with orthogonal count flags. This vector has nonnegative entries. Explicitly, for $\ket{\beta_y}=\sum_{j=k-1}^k\sqrt{P_y(j)/Q_y(j)}\ket{D_n^j}\ket j$, maximizing the squared product overlap over the flag vector gives the product expectation of $B_y$.

For $m$ copies, write each local unit vector, including the flag vector, as $\sum_i\ket i\ket{a_i}$ across its first copy and the rest. The contraction on the remaining copies is bounded inductively by the product of slice norms. The triangle inequality leaves a first-copy contraction with local vectors $(\|a_i\|)_i$, each of norm one. Nonnegativity of $\ket{\beta_y}$ and the one-copy bound give at most one. Maximizing the flag vector last therefore gives $\tr(B_y^{\otimes m}\xi)\le1$ for every fully separable $\xi$ across the receivers~\cite{zch}.

If $\rho_y$ denotes the marginal of \eqref{eq:dicke} at $p=y$, measuring in the word basis and using Jensen as in Sec.~\ref{app:spectrum} with $B_y$ gives
$D(\rho_y^{\otimes m}\Vert\xi)\ge \tr(\rho_y^{\otimes m}\log B_y^{\otimes m})=mA(y)$, with the logarithm restricted to the occupied sectors. The tensor power of the phase average attains equality. Hence $E_{\mathrm{R}}(\rho_y^{\otimes m})=mA(y)$. Theorem~\ref{th:general} now gives $c_{\mathrm{rel}}=A(p)$.

\emph{Locating the overlap.}
Differentiating the binomial cross entropy, the derivative through $s_y$ cancels by the mean constraint. Thus
\[
 A'(y)=\log\frac{yQ_y(k)}{(1-y)Q_y(k-1)},\qquad
 (\ln2) A''(y)=\frac1{y(1-y)}-\frac1{n s_y(1-s_y)}>0.
\]
Indeed $n s_y(1-s_y)$ is concave in $k$ and exceeds $y(1-y)$ at both $k=1,n$. Convexity keeps $A^\prime$ bounded above near zero and below near one. The binary divergence has derivative tending to opposite infinities at the endpoints, so the minimizer $x$ is interior and unique. Stationarity is equivalent to
\[
 \sqrt{P_p(j)Q_x(j)}=Z P_x(j),\qquad
 Z=\sum_j\sqrt{P_p(j)Q_x(j)}.
\]
Consequently $D(x\Vert p)+A(x)=-2\log Z$. Measuring in the tensor product of the Dicke basis completed by an orthonormal complement, Cauchy--Schwarz with the tensor witness $B_x^{\otimes m}$ bounds the squared fidelity by
\[
 \left(\sum_{j=k-1}^k P_p(j)Q_x(j)/P_x(j)\right)^m=Z^{2m}.
\]
The product reference attains it. In the count basis the normalized overlap law is $P_x$. The spectral law groups counts with equal eigenvalues. By stationarity, $B_x$ is the one-copy witness $W_1$ of Eq.~\eqref{eq:normal}, with entries $P_x(j)/Q_x(j)$ on the occupied sectors. The commuting construction in Sec.~\ref{sec:pack} attains full gain at every rate below $A(x)$. Equality $A(x)=A(p)$ forces $x=p$ by minimality, equivalently $A'(p)=0$. This is exactly the conditional-law criterion.

\emph{Exponent and converse.}
On words with fraction $y$ of the lower count, the tensor witness $B_y^{\otimes m}$ has eigenvalue $2^{mA(y)}$, where the sector projector sums only words in the two specified Dicke vectors. At $y=0,1$ keep only the occupied projector with its limiting coefficient. This preserves the product bound by positivity and continuity of that coefficient, even if the other binomial probability vanishes. The complement of the union of these word sectors has zero target weight. The witness may depend on the sector because Eq.~\eqref{eq:dom} holds simultaneously for all positive operators. By \eqref{eq:dom}, the probability of that sector is at most $\min(1,M_m2^{-mA(y)})$. The target probability of this sector is at most $2^{-mD(y\Vert p)}$. The classical root fidelity after the sector measurement is thus at most
\[
 (m+1)\,2^{-\frac m2\min_y\{D(y\Vert p)+[A(y)-c]_+\}} .
\]
This proves the lower bound on the exponent. For $c>A(x)$ the minimum strictly exceeds $-2\log Z-c$, since equality would require both $y=x$ and $A(y)\ge c$.

For the reverse bound fix any interior $y$ and prepare $\Psi_{k,y}$ at rate $A(y)+\epsilon$ with exponentially small error by Theorem~\ref{th:general}. Dephase Charlie's total excitation count. In the sector nearest to $my$ the normalized target and auxiliary vectors coincide. Its auxiliary probability is of order $m^{-1/2}$ and its target probability is $2^{-mD(y\Vert p)-o(m)}$.

More explicitly, let $\ket{v_j}$ be the normalized component of the target with $j$ lower counts and $\pi_p(j)$ its binomial weight. For an auxiliary output $\Omega$, dephasing the total count at $C$ gives fidelity $\sum_j\pi_p(j)\langle v_j|\Omega|v_j\rangle$. Retain just the summand nearest $my$ in this lower bound. No party performs this projection. The matrix element differs from the ideal auxiliary probability by at most the trace distance, exponentially small at fixed slack.

Use the single broadcast in Theorem~\ref{th:general}, pad its alphabet to a power of two and have the receivers guess a uniformly random suffix, independent of all prior records. Matching histories cost at most $[A(y)+\epsilon-c]_+$ in the exponent, up to rounding. Send $\epsilon$ to zero and use continuity to include the endpoints. This argument uses just one outgoing message, the transmitted prefix. The receivers can agree on the guessed suffix for free.

Thus the lower bound on fidelity already holds for $F_m^{\mathrm{bc}}(\infty,M_m)$, and the upper bound allowed every interactive protocol. The exponent in Eq.~\eqref{eq:expo} is common to both classes. The packing protocol of Sec.~\ref{sec:pack} likewise needs only one broadcast, so the full-gain thresholds also agree.
\end{proof}

\paragraph{Converse bounds at the two thresholds.}
Assume $c_0<c_{\mathrm{rel}}$ throughout this paragraph. For $y\in\{x,p\}$ define
\[
 \ell_y(j)=\log\frac{P_y(j)}{Q_y(j)},\qquad
 S_{m,y}=\sum_{i=1}^m\ell_y(J_i),\quad J_i\stackrel{\rm iid}{\sim}P_y,\qquad
 V_y=y(1-y)[A'(y)]^2.
\]
The one-copy mean and variance are $A(y)$ and $V_y$, since $\ell_y(k-1)-\ell_y(k)=A'(y)$. Either variance vanishing would force $x=p$ by stationarity and strict convexity, contrary to the assumed gap. Write
\[
 G_m(M)=\frac{F_m(\infty,M)}{M F_m(\infty,1)}.
\]
For every integer $M\ge1$ and $d>0$ we have
\begin{align}
 \sqrt{G_m(M)} &\le 2^{-d/2}+\sqrt{\Pr\{S_{m,x}\ge\log M-d\}},\nonumber\\
 \sqrt{F_m(\infty,M)} &\le 2^{-d/2}+\sqrt{\Pr\{S_{m,p}\le\log M+d\}} .
 \label{eq:tails}
\end{align}
The first bound uses the overlap law of $B_x^{\otimes m}$ in the proof of Theorem~\ref{th:gap}. For the second, the expectation of $B_p^{\otimes m}$ on the output marginal is at most $M$ by Eq.~\eqref{eq:dom}. The projector onto eigenvalues above $M2^d$ therefore has output probability at most $2^{-d}$. On the target, the complementary event has the probability in the second line. Apply fidelity monotonicity under this binary measurement.

Let $\Phi$ be the standard normal distribution function. For $a\in\{0,{\mathrm{rel}}\}$ take positive integers $M_m^{(a)}$ satisfying $\log M_m^{(a)}=mc_a+t_a\sqrt m+o(\sqrt m)$ with fixed $t_a\in\mathbb R$. Set $d=m^{1/4}$ in Eq.~\eqref{eq:tails}. The central limit theorem and squaring give
\begin{equation}
 \limsup_m G_m(M_m^{(0)})\le\Phi(-t_0/\sqrt{V_x}),\qquad
 \limsup_m F_m(\infty,M_m^{({\mathrm{rel}})})\le\Phi(t_{\mathrm{rel}}/\sqrt{V_p}).
 \label{eq:endpoints}
\end{equation}
For $\log M=\lfloor mc_a\rfloor$ the corresponding upper bound is $1/2$. More generally, for arbitrary budgets $M_m$, full gain requires $(\log M_m-mc_0)/\sqrt m\to-\infty$, whereas reliability requires $(\log M_m-mc_{\mathrm{rel}})/\sqrt m\to+\infty$. Otherwise a subsequence is bounded below in the first case or above in the second. Monotonicity of the respective tail probabilities in Eq.~\eqref{eq:tails} then gives a bound strictly below one along that subsequence. These are necessary conditions only. No Gaussian conclusion is asserted for zero variance.

\paragraph{The three-qubit $W$ family.}
With $n=2,k=1$, the reference probabilities on $00,\psi^+,11$ are $(u_y^2,2u_y(1-u_y),(1-u_y)^2)$ with $u_y=(1+y)/2$. Since $2(1-u_y)=1-y$, we have $A(y)=D(P_y\Vert Q_y)=y\log y-(1+y)\log u_y$. The stationarity condition gives $x=x_p=\sqrt{p/(2-p)}$ and $Z^2=f_p=(1+\sqrt{p(2-p)})/2$. Thus $F_m(\infty,1)=f_p^m$.

The minimizer in Theorem~\ref{th:many} for the exponent is $x_p$ up to $A(x_p)$, the root of $A(y)=c$ in $[p,x_p]$ until $A(p)$, and then $p$, by monotonicity of $A$ and strict convexity of the objective before truncation.
\paragraph{A separation with nonmultiplicative silent fidelity.}
For the antisymmetric example in Sec.~\ref{sec:general}, both spectral laws are point masses, even at two copies. To test the block bounds on a nontrivial spectral distribution, let the same three laboratories prepare that purification \emph{and} a W state at each use. Local operations may couple the two tasks. Put $\Pi_-=(I-S)/2$ for the antisymmetric projector, where $S$ swaps the two receivers, and set
\[
 \alpha_m=\max_{\xi\in{\rm SEP}}\tr(\Pi_-^{\otimes m}\xi),\qquad
 e_-=\lim_m -m^{-1}\log\alpha_m .
\]
The limit exists by supermultiplicativity. For the combined target,
\begin{equation}
 F_m(\infty,1)=\alpha_m f_{1/3}^m,\qquad
 c_0\le e_-+A(x_{1/3})<e_-+A(1/3)=c_{\mathrm{rel}}.
 \label{eq:nonmult}
\end{equation}
Thus the gap is at least the W gap even though $\alpha_2>\alpha_1^2$. Neither the exact value of $e_-$ nor multiplicativity is needed. The proof in Sec.~\ref{app:nonmult} uses the W witness on systems that can be entangled locally with an arbitrary auxiliary block.

\subsection{Adding a nonmultiplicative factor}\label{app:nonmult}
\begin{proof}[Proof of \eqref{eq:nonmult}]
Twirling a maximizing product for $\alpha_m$ independently with $U\otimes U$ on each copy makes its restriction to $\Pi_-^{\otimes m}$ uniform of mass $\alpha_m$, with no coherences to other sectors. Denote this separable reference by $\xi_m$. The target marginal on the antisymmetric factors is uniform on that sector. Measuring the sector gives the converse, so the silent fidelity is $\alpha_m$, the minimum relative entropy is $-\log\alpha_m$, and the witness $C_m=\Pi_-^{\otimes m}/\alpha_m$ has a single positive eigenvalue. This proves the assertion about the two spectral laws.

For the W factors use $B_y$ from Sec.~\ref{app:many}. The operator $C_m\otimes B_y^{\otimes m}$ still has product expectation at most one across the two laboratories. Indeed, slice Alice's and Bob's vectors by their computational strings on the W registers, obtaining vectors $a_i,b_j$ on the auxiliary block. Positivity and the product bound imply
\[
 |\langle a_i b_j|C_m|a_{i'} b_{j'}\rangle|
 \le\|a_i\|\,\|b_j\|\,\|a_{i'}\|\,\|b_{j'}\|.
\]
All entries of $B_y^{\otimes m}$ are nonnegative. Summing leaves its expectation on the two unit vectors of slice norms. This is the nonnegative tensor argument of Ref.~\cite{zch} applied with an auxiliary operator.

At $y=x_{1/3}$ the product of $\xi_m$ and the W overlap reference saturates the witness bound by Cauchy--Schwarz, giving the first identity in \eqref{eq:nonmult}. Equation~\eqref{eq:normal} gives the block witness $W_m=C_m\otimes B_y^{\otimes m}$. The factor $1/\alpha_m$ shifts all log eigenvalues equally. Since $\specP_m(w)=Z_m^2w\specG_m(w)$, we have $D(\specG_m\Vert \specP_m)=-\log Z_m^2+\log\alpha_m-m A(x_{1/3})$. This gives the bound on $c_0$ by \eqref{eq:blockgap}. At $y=1/3$ the same product test is the likelihood ratio of the target against $\xi_m$ times the W reliability reference. Data processing and Jensen give minimum relative entropy $-\log\alpha_m+m A(1/3)$, attained by this product reference. Theorem~\ref{th:general} completes the proof.
\end{proof}

\section{Finite protocols and noisy GHZ sources}\label{app:finite}
\subsection{Optimal silent preparation at limited supply}\label{sec:exceptional}
Specialize Eq.~\eqref{eq:dicke} to $n=2$ and $k=1$. In the order $ABC$,
\[
 \ket{W_p}_{ABC}=\sqrt p\,\ket{00}_{AB}\ket1_C+\sqrt{1-p}\,\ket{\psi^+}_{AB}\ket0_C .
\]
At $p=2/5$ the same protocol attains the silent and product bounds.
\begin{boxtheorem}[Exact fidelity independent of the message budget]\label{th:exceptional}
For $m\ge1$ copies of $\ket{W_{2/5}}_{ABC}$ with sender $C$, suppose the sole shared resource is $\GHZ_K$. If $1\le K\le 2^m$, the best squared fidelity with Charlie silent matches the interactive optimum for every transcript budget $M\ge1$,
\begin{equation}
 F_m(K,M)=F_m(K,1)=K(9/20)^m.
 \label{eq:exceptional}
\end{equation}
For $K\ge2^m$ the silent optimum is $F_m(K,1)=(9/10)^m$.
\end{boxtheorem}
For $2K\le2^m$, doubling $K$ doubles the optimum, whereas increasing $M$ has no effect. For $K>2^m$ only the silent optimum is specified.
\begin{proof}
Write $\rho=\tfrac25\prj{00}+\tfrac35\prj{\psi^+}$. The tensor witness $B=B_{1/2}$ of Sec.~\ref{app:many} has weights $8/9$ and $4/3$. Thus $\rho=(9/20)B$ and the maximum product expectation of $\rho^{\otimes m}$ is $(9/20)^m$. Let $\delta_K$ be the uniform mixture of the $K$ common-label projectors. Since $K\delta_K$ projects onto their span, $\GHZ_K\le K\delta_K$. Every LOCC channel preserves this order and maps $\delta_K$ to a fully separable state. Maximizing over Charlie's factor leaves precisely the product expectation on the receivers, proving the upper bound for any transcript.

For the reverse inequality take $v_\pm=\sqrt{3/4}\ket0\pm\sqrt{1/4}\ket1$ and $w_\pm=v_\pm^{\otimes2}$. The two vectors $\sqrt\rho\,w_\pm$ have equal component magnitudes and opposite relative signs in the target basis. In particular
\[
 \langle w_s|\rho|w_t\rangle=\tfrac9{40}(1+st)
     =\tfrac9{20}\,\delta_{st}\qquad(s,t\in\{+1,-1\}).
\]
Choose any $K$ distinct binary sign strings of length $m$. The uniform mixture $\xi$ of their product vectors $w_{s_1}\otimes\cdots\otimes w_{s_m}$ has a silent purification using $K$ labels. The operator $\sqrt{\rho^{\otimes m}}\xi\sqrt{\rho^{\otimes m}}$ has $K$ equal positive eigenvalues $(9/20)^m/K$. The squared fidelity $F(\rho^{\otimes m},\xi)$ is $K(9/20)^m$. Aligning purifications attains this value. Taking all strings attains the unrestricted silent optimum derived in Sec.~\ref{app:many}.
\end{proof}
\subsection{One bit for two copies of the symmetric W state}
For comparison with the finite protocol below, the asymptotic construction in Sec.~\ref{app:many} uses $Q_{1/3}=(4,4,1)/9$ on counts $0,1,2$. Substitution in Eq.~\eqref{eq:blank} with $b=4$ gives the blank law $(17,14,5)/36$. These laws yield $C_4\simeq0.29602$ and $5S(\sigma)\simeq6.96074$.

Return to the symmetric three-party W state. Write $x=1/\sqrt5$, $u=(1+x)/2$, $f=f_{1/3}$ and
\[
 g=(x,1-x,0),\qquad q=(u^2,2u(1-u),(1-u)^2)
\]
in the basis $00,\psi^+,11$. Here $q$ is the optimal silent reference used in Sec.~\ref{app:many} and $g$ is the normalized overlap law.
\paragraph{Five GHZ states and one bit.}
For two copies of the W state, a single bit already improves on the best silent fidelity. Alice uses the cyclic measurement of Sec.~\ref{sec:general} with $27$ equal weights and five zeros. Every outcome converts the $32$ common labels to $27$ after relabeling. The parties silently purify three copies of the phase ensemble of Sec.~\ref{app:many}. Charlie rotates his purification to the word basis with law $q^{\otimes3}$. On word $(i,j,t)$ apply a two-outcome diagonal instrument with amplitudes
\[
 \frac{(r_i,r_t)}{\sqrt{r_i^2+r_t^2}},\qquad r_i=g_i/q_i,
\]
using equal amplitudes if both vanish. Charlie broadcasts the outcome. Everyone keeps positions $\{1,2\}$ or $\{2,3\}$, respectively. For each retained qutrit Charlie maps labels $1,2,3$ to $\ket{10},\ket{00},\ket{01}$ on an output qubit and a local ancilla, respectively. The third label lies outside the target receiver support. Tracing out the ancillas and the unused position and adding both branches gives
\begin{equation}
 F_{\rm out}=2 f^2\sum_{t=1}^3 q_t
 \left(\sum_{i=1}^2 g_i\frac{r_i}{\sqrt{r_i^2+r_t^2}}\right)^2
 =0.8483820990\ldots,\qquad f^2=0.761566\ldots .
 \label{eq:onebit}
\end{equation}
In Eq.~\eqref{eq:onebit}, $f^2$ bounds every silent protocol even with unlimited GHZ supply. Suppose each input triple is independently replaced by the maximally mixed triple with probability $\epsilon$, with ideal subsequent operations. The receiver marginal remains separable. For any trace-preserving extension off the ideal support, the branch with no replacements alone certifies a strict advantage when
\[
 (1-\epsilon)^5 F_{\rm out}> f^2,\qquad
 \epsilon<1-(f^2/F_{\rm out})^{1/5}=0.021359\ldots .
\]

\paragraph{Silent correction of independent phase flips.}
Independent trace-preserving local noise leaves the receiver marginal separable, so the communication converse still holds. Consider independent phase flips of probability $0\le\eta<1/2$ on Charlie's qubits with ideal local operations. A phase-only version of multipartite hashing~\cite{maneva} can be run with Charlie silent. From $L$ noisy GHZ states it recovers any rate below $1-h_2(\eta)$ of clean states with vanishing error.

Indeed the phase-error string $e$ multiplies the common label $z$ by $(-1)^{e\cdot z}$. Applying the same invertible binary map $T$ to all labels transforms the phase vector to $T^{-\mathsf T}e$. Use the first $r$ rows of $T^{-\mathsf T}$ as linearly independent parity checks. For a uniformly random invertible map, two different strings collide on these checks with probability at most $2^{-r}$. A nonzero difference maps uniformly to a nonzero string, giving $(2^{L-r}-1)/(2^L-1)$.

The typical error set has size at most $2^{L(h_2(\eta)+\delta)}$. Thus $r=\lceil L(h_2(\eta)+2\delta)\rceil<L$ checks suffice for small fixed $\delta>0$ and large $L$. Charlie decodes to the unique typical string with that syndrome, defaulting to zero otherwise. For each typical error, a union bound over its typical competitors gives collision probability at most $2^{-L\delta}$. Thus some fixed map has error at most the atypical mass plus $2^{-L\delta}$.

All nodes measure the first $r$ GHZ states in the $X$ basis. The receivers report their outcomes to Charlie, who takes the parity including his own outcome, decodes $e$ and corrects the remaining phases locally. The decoding failure probability bounds the trace distance from the ideal resource.

Let $P_{\rm err}=\Pr\{\widehat e\ne e\}$. For fixed $e$ the transformed resource is a product of phase-shifted GHZ states. The parity checks consume only the first $r$ factors. Charlie applies the phase correction specified by the last $L-r$ entries of $T^{-\mathsf T}\widehat e$. On correct decoding the retained factors are exactly clean. After discarding all classical records, the recovered state is therefore
\[
 \tau_L=(1-P_{\rm err})\GHZ_2^{\otimes(L-r)}+P_{\rm err}\zeta_L
\]
for some state $\zeta_L$. The parties have no flag identifying the component of this mixture. Applying the same subsequent channel on every branch gives $\Omega'\ge(1-P_{\rm err})\Omega$ for its noisy and ideal outputs. Sandwich by the square root of the target and use operator monotonicity of the square root to obtain
\[
 F(\Omega',\Psi^{\otimes m})\ge(1-P_{\rm err})F(\Omega,\Psi^{\otimes m}).
\]

Fix a clean rate $R>0$. With $L=\lfloor mR_{\rm noisy}\rfloor$ and $R_{\rm noisy}>R/[1-h_2(\eta)]$, choose fixed $\delta>0$ so that $R_{\rm noisy}[1-h_2(\eta)-2\delta]>R$. Then $L-r\ge\lfloor mR\rfloor$ eventually. Discarding excess GHZ states preserves the guarantee. Thus the loss is at most a vanishing fraction of the ideal fidelity even when that fidelity is exponentially small.

For fixed $m,M$, any finite clean protocol can be approximated arbitrarily well by taking $L\to\infty$ first. Conversely local phase flips simulate the noisy input from a clean one. Hence the unrestricted-supply suprema agree, in particular for $M=1$. Combining this equality with the multiplicative bound transfers full gain at the stated overhead.

\end{document}